\documentclass[twocolumn]{aastex7}

\usepackage{multirow}
\usepackage[]{physics}

\usepackage{CJK}

\usepackage{amsmath}
\usepackage{mathrsfs}

\usepackage{xcolor}

\newcommand{\PaperI}{Paper~\hyperlink{cite.georgeTwoRestframeWavelength2024}{I}}
\newcommand{\PaperII}{Paper~\hyperlink{cite.georgeEffectsEnvironmentSize2025}{II}}
\newcommand{\PapersIII}{Papers~\hyperlink{cite.georgeTwoRestframeWavelength2024}{I} \& \hyperlink{cite.georgeEffectsEnvironmentSize2025}{II}}

\begin{document}

%\begin{CJK*}{UTF8}{gbsn}
\begin{CJK*}{UTF8}{bsmi}

\title{Bulge+Disk Morphology in Rest-frame UV and Optical: Size--Mass Relations Reveal Distinct Growth Paths for Star-forming and Quiescent Galaxies}

\author[orcid=0009-0009-2742-7702,gname=Angelo,sname=George]{Angelo George (喬安哲)}
\affiliation{Institute for Astronomy and Astrophysics, Academia Sinica, No.1, Sec. 4, Roosevelt Rd, Taipei 106319, Taiwan}
\affiliation{Institute for Computational Astrophysics and Department of Astronomy \& Physics,
Saint Mary's University,
923 Robie Street,
Halifax, Nova Scotia, B3H 3C3, Canada}
\email[show]{angelogeorget@gmail.com}

\author[orcid=0000-0003-4797-5246,gname=Ivana, sname=Damjanov]{Ivana Damjanov}
\altaffiliation{Canada Research Chair}
\affiliation{Institute for Computational Astrophysics and Department of Astronomy \& Physics,
Saint Mary's University,
923 Robie Street,
Halifax, Nova Scotia, B3H 3C3, Canada}
\email{ivana.damjanov@smu.ca}

\author[orcid=0000-0002-7712-7857,gname=Marcin,sname=Sawicki]{Marcin Sawicki}
\affiliation{Institute for Computational Astrophysics and Department of Astronomy \& Physics,
Saint Mary's University,
923 Robie Street,
Halifax, Nova Scotia, B3H 3C3, Canada}
\email{marcin.sawicki@smu.ca}

\author[0009-0008-8053-2512]{St\'ephane Arnouts}
\affiliation{Aix Marseille Universit\'e, CNRS, CNES, LAM,
38 rue Fr\'ed\'eric Joliot-Curie, Marseille 13388 cedex 13, France}
\email{stephane.arnouts@lam.fr}

\author{Lingjian Chen}
\affiliation{Institute for Computational Astrophysics and Department of Astronomy \& Physics,
Saint Mary's University,
923 Robie Street,
Halifax, Nova Scotia, B3H 3C3, Canada}
\email{lingjian.chen@smu.ca}

\author[0000-0001-8325-1742]{Guillaume Desprez}
\affiliation{Institute for Computational Astrophysics and Department of Astronomy \& Physics,
Saint Mary's University,
923 Robie Street,
Halifax, Nova Scotia, B3H 3C3, Canada}
\email{desprez@astro.rug.nl}

\author[0000-0001-8221-8406]{Stephen Gwyn}
\affiliation{NRC Herzberg Astronomy and Astrophysics, 5071 West Saanich Road, Victoria, British Columbia,  V9E 2E7, Canada}
\email{stephen.gwyn@nrc-cnrc.gc.ca}

\author[0000-0002-3305-9901]{Thibaud Moutard}
\affiliation{European Space Astronomy Centre (ESAC), Camino Bajo del Castillo s/n, 28692 Villanueva de la
Ca\~nada, Madrid, Spain}
\email{thibaud.moutard@lam.fr}

\author[0000-0003-0981-330X]{Michele Pizzardo}
\affiliation{Institute for Astronomy and Astrophysics, Academia Sinica, No.1, Sec. 4, Roosevelt Rd, Taipei 106319, Taiwan}
\email{mpizzardo@asiaa.sinica.edu.tw}

\author[0000-0002-1917-1200]{Anna Sajina}
\affiliation{Department of Physics and Astronomy, Tufts University, Medford, MA 02155, USA}
\email{annie.sajina@gmail.com}

\author[0009-0002-1526-0086]{Devin J. Williams}
\affiliation{Institute for Computational Astrophysics and Department of Astronomy \& Physics,
Saint Mary's University,
923 Robie Street,
Halifax, Nova Scotia, B3H 3C3, Canada}
\email{devin.williams@smu.ca}

\begin{abstract}

We characterize the structural evolution of a mass-complete sample of 115,840 star-forming galaxies (SFGs) and 46,507 quiescent galaxies (QGs) at $0.1<z<0.85$, drawn from bulge+disk decompositions of 593,019 galaxies with $i\leq23$~mag across the four CFHT CLAUDS and Subaru HSC-SSP Deep/UltraDeep fields ($18.6$~deg$^2$). We model both components in the rest-frame UV ($3000$~\AA) and optical ($5000$~\AA), the first statistical dual-wavelength analysis of the component size--mass relation, with sizes calibrated on mock galaxies injected into the survey images. At a fiducial mass of $M_{\star}=5\times 10^{10}~M_{\odot}$, disks are larger than the bulges by factors of $2.0-2.7$ in SFGs and $3.0-4.6$ in QGs, and both components are larger in SFGs than in QGs, more so for the bulges ($78-138\%$) than the disks ($20-35\%$). Measuring the size evolution as $R_{e}\propto (1+z)^{\beta}$, SFG bulges grow roughly twice as fast as their disks at both wavelengths, and QG optical bulges about three times as fast, whereas the two QG components evolve at comparable rates in the rest-UV. As a cross-check, the global half-light radii recovered from our decompositions reproduce the single-S\'ersic size evolution of our earlier work. These measurements locate the growth that global sizes could only infer. In SFGs the bulges and disks grow concurrently, and the faster bulge growth sets the global trend. In QGs the size growth is carried by the bulges rather than the disks, and we attribute it to minor mergers and accretion of predominantly old/metal-rich stars together with the influx of recently quenched `newcomers'. We release the two-wavelength structural catalog along with this work.

\end{abstract}

\keywords{\uat{Galaxies}{573} --- \uat{Galaxy evolution}{594} --- \uat{Ultraviolet astronomy}{1736} --- \uat{Optical astronomy}{1776} }

%%%%%%%%%%%%%%%%%%%#######+++#######%%%%%%%%%%%%%%%%%%%

\section{Introduction}
\label{sec:intro}

Galaxies assemble their stellar mass through star formation, mergers, gas accretion, and feedback. These processes leave observable signatures in the morphologies of galaxies over cosmic time, in measures such as their sizes and their surface brightness profiles. Quantifying these structural properties and tracing their evolution therefore provides a direct observational route to constraining the physical mechanisms that govern galaxy formation and evolution \citep[e.g.,][]{butaGalaxyMorphology2013, conseliceEvolutionGalaxyStructure2014}.

A long-established and widely adopted approach to characterizing galaxy structure is to decompose the light profile of a galaxy into two primary components, a centrally concentrated bulge and an extended disk \citep[][among many others]{allenMillenniumGalaxyCatalogue2006, simardCatalogBulge+diskDecompositions2011, lacknerAstrophysicallyMotivatedBulgedisc2012, mendelCatalogBulgeDisk2014, vikaMegaMorphMultiwavelengthMeasurement2014, kennedyGalaxyMassAssembly2016, langeGalaxyMassAssembly2016, dimauroCatalogPolychromaticBulgedisc2018, bottrellBulgeDiscSersic2019, hausslerGALAPAGOS2GALFITMGAMA2022, casuraGalaxyMassAssembly2022, quilleyAgingGalaxiesMorphological2022, quilleyTailoringGalaxiesSize2023, merlinEuclidPreparationXXV2023, bretonniereEuclidPreparationXXVI2023, jegatheesanBUDDIMaNGAIIIMassassembly2024, quilleyColorDichotomyGradients2026, quilleyEuclidGalaxyMorphology2026}. Empirically, disks are on average larger in size and well described by exponential light profiles, while bulges are more compact and centrally concentrated \citep{freemanDisksSpiralS01970, kormendyBrightnessDistributionsCompact1977a, carolloSpiralGalaxiesWFPC2INuclear1997, langBulgeGrowthQuenching2014, mendez-abreuOriginBulgesDiscs2021, robothamProFusePhysicalMultiband2022, lima-diasBulgeDiscDecomposition2024}. Beyond their distinct spatial distributions, bulges and disks also differ systematically in stellar population properties such as age, star formation activity, and chemical enrichment. Hence, they trace different modes of mass assembly \citep[e.g.,][]{kormendySecularEvolutionFormation2004, khochfarOriginStarsBulges2006, fisherDemographicsBulgeTypes2011, toniniGrowthDiscsBulges2016, clauwensThreePhasesGalaxy2018, zhangDiversePhysicalOrigins2025}.

The size--mass relation (SMR) links structural growth to mass growth and hence probes the physical processes that shape galaxies over cosmic time, such as mergers, tidal interactions, the emergence of bulges, and the fading of disks. It is well established that the sizes of galaxies scale with their stellar mass, and that star-forming galaxies (SFGs) and quiescent galaxies (QGs) form two distinct relations in the size--mass plane \citep[e.g.,][]{shenSizeDistributionGalaxies2003, trujilloLuminositySizeMassSizeRelations2004, guoStructuralPropertiesCentral2009, williamsEvolvingRelationsSize2010, newmanCanMinorMerging2012,  vanderwel3DHST+CANDELSEvolutionGalaxy2014, langeGalaxyMassAssembly2015,  faisstConstraintsQuenching22017, royEvolutionGalaxySizestellar2018, mowlaCOSMOSDASHEvolutionGalaxy2019, matharuHSTWFC3Grism2019, matharuHSTWFC3Grism2020, damjanovQuiescentGalaxySize2019, damjanovSizeSpectroscopicEvolution2023, kawinwanichakijHyperSuprimeCamSubaru2021, cutlerDiagnosingDASHCatalog2022,
georgeTwoRestframeWavelength2024, georgeEffectsEnvironmentSize2025, itoSizeStellarMass2024, martoranoSizeMassRelation2024,  wardEvolutionSizeMass2024,  ormerodEPOCHSVISize2024, chenGalaxyClustersDESI2024, quilleyEuclidQuickData2026, chenBendingSizeMass2026}.

Deep, high-resolution imaging extends this analysis to individual structural components. Bulges and disks of SFGs and QGs follow their own SMRs, which share a similar linear functional form in logarithmic space but differ in slope and normalization \citep[][among others]{bruceDecomposedBulgeDisc2014, dimauroStructuralPropertiesClassical2019, hashemizadehEvolutionStellarMasssize2022, honSizemassOtherStructural2023, nedkovaBulge+discDecompositionHFF2024, cookDeepExtragalacticVIsible2025}. Hence, the SMRs measured from the global light profiles of SFGs and QGs largely reflect the combined contributions of their bulges and disks, and component-resolved SMRs constrain directly how stellar mass is assembled spatially within galaxies and how different physical processes shape bulges and disks across cosmic time.

However, existing studies of bulge and disk SMRs remain limited by sample size, survey area, and redshift coverage. These are in general based on $10^{2}$--$10^{4}$ galaxies, typically drawn from deep but narrow fields ($\lesssim2$~deg$^2$), which makes them susceptible to cosmic variance and limits their statistical power \citep[e.g.,][]{bruceDecomposedBulgeDisc2014, dimauroStructuralPropertiesClassical2019, mendez-abreuOriginBulgesDiscs2021, hashemizadehEvolutionStellarMasssize2022, honSizemassOtherStructural2023, nedkovaBulge+discDecompositionHFF2024}. Moreover, many probe only a narrow redshift interval or a single epoch and therefore cannot trace the evolution of bulges and disks directly \citep[e.g.,][]{mendez-abreuOriginBulgesDiscs2021, robothamProFusePhysicalMultiband2022, honSizemassOtherStructural2023}. These limitations motivate wide-area surveys that enable component-resolved structural measurements for large, representative samples out to intermediate redshifts. For example, wide-area single-S\'ersic morphologies now exist for $\sim1.3\times10^{6}$ galaxies with $I_{\rm E}<23$ over 63~deg$^2$ from the Euclid Q1 release, of which $\sim0.8\times10^{6}$ have redshifts up to $z\simeq1.3$ \citep{quilleyEuclidQuickData2026}. Despite this progress, no existing survey combines the area, the depth and the resolution that a bulge+disk decomposition requires in the rest-frame UV at these redshifts, and a ground-based $U$-band depth comparable to CFHT CLAUDS \citep{sawickiCFHTLargeArea2019} has no counterpart in any wide-area bulge+disk catalog.

Previous works have primarily examined the SMR of bulges and disks in a single rest-frame wavelength, whereas multi-wavelength SMRs \citep[e.g.,][]{nedkovaUVCANDELSRoleDust2024,georgeTwoRestframeWavelength2024,georgeEffectsEnvironmentSize2025} and multi-wavelength size catalogs \citep{zhangEverythingEveryBand2026, merchantCANUCSTechnicolorData2026} are single-S\'ersic fits to the global light profiles of galaxies. In those studies, the preferred choice for the components has been the optical/near-IR regime, because the light at these wavelengths is dominated by the evolved stars of the old populations that hold most of the stellar mass in galaxies \citep{bruzualStellarPopulationSynthesis2003, conroyModelingPanchromaticSpectral2013}. However, in our pilot study \citep[][hereafter Paper I]{georgeTwoRestframeWavelength2024}, we show that the rest-frame UV is also vital, because it traces the distribution of young and/or low-metallicity stars, and that the contrast between rest-UV and rest-optical structure identifies the physical processes that drive galaxy evolution. For example, inside-out quenching driven by the growth of bulges should make galaxy sizes smaller in the longer wavelength \citep{georgeSizeMassRelation2026}. Similarly, influx of quenched newcomers (progenitor bias) should increase the average galaxy size of the quiescent population more in rest-optical than in rest-UV. In \PaperI{} and in \citet[][hereafter Paper II]{georgeEffectsEnvironmentSize2025}, we used such process-dependent wavelength contrasts to interpret the observed evolution of SFG SMRs in the field and QG SMRs in the field and cluster environments in these two rest-frame wavelengths. \citet{georgeSizeMassRelation2026} review the impacts of various physical processes on the evolution of the SMR in rest-frame UV and optical wavelengths.

Therefore, in this work we extend to higher redshifts the wide-area bulge+disk decompositions that have until now been available only at $z\sim0$ \citep{simardCatalogBulge+diskDecompositions2011, mendelCatalogBulgeDisk2014}. For the first time, we analyze the morphologies and the redshift evolution of the SMR for bulges and disks of SFGs and QGs in two rest-frame wavelengths (UV and optical) over $\sim6$ billion years ($0.1<z<0.85$). Specifically, we utilize the deep multi-wavelength dataset from the CFHT CLAUDS \citep{sawickiCFHTLargeArea2019} and Subaru HSC-SSP \citep{aiharaHyperSuprimeCamSSP2018, aiharaThirdDataRelease2022} surveys that cover a sky area of $18.6$~deg$^2$.

In addition, quantifying the structural evolution of bulges and disks requires a choice of mass anchor. Some studies compute component SMRs using bulge and disk stellar masses \citep[e.g.,][]{bruceDecomposedBulgeDisc2014, dimauroStructuralPropertiesClassical2019, hashemizadehEvolutionStellarMasssize2022, robothamProFusePhysicalMultiband2022, nedkovaBulge+discDecompositionHFF2024, cookDeepExtragalacticVIsible2025}, whereas others relate component sizes to the total stellar mass of the host galaxy \citep[e.g.,][]{langBulgeGrowthQuenching2014, mendez-abreuOriginBulgesDiscs2021}. To consistently compare structural components across this large and diverse sample, we adopt the total stellar mass (Section~\ref{sec:smr}). Since stellar mass is a fundamental property closely linked to various galaxy characteristics \citep{bellOpticalNearInfraredProperties2003, panterMassFunctionStellar2004, baldryGalaxyBimodalityStellar2006, pengMassEnvironmentDrivers2010, zibettiStellarMassGlocal2022}, this choice allows us to compare the characteristic sizes of bulges and disks in galaxies of similar stellar mass and hence similar global properties.

This paper is organized as follows. We provide an overview of the dataset used in Section~\ref{sec:data}. Section~\ref{sec:methodology} describes the bulge+disk decomposition and Section~\ref{sec:two-wave-BD} discusses the component sizes in two rest-frame wavelengths. We then analyze the SMR for bulges and disks in Section~\ref{sec:smr} and the evolution of the characteristic sizes (SMR zero points) for these structural components in Section~\ref{sec:size-evolve}. Section~\ref{sec:discussion} provides the interpretation of the results for SFGs (Section~\ref{sec:sfgs}) and QGs (Section~\ref{sec:qgs}). We address potential caveats and methodological limitations in Section~\ref{sec:caveats}. Finally, we summarize our major findings in Section~\ref{sec:conclusions}. Appendix~\ref{app:sim} describes the image simulations, the size calibration and the uncertainty estimation, and Appendix~\ref{app:neighbors} quantifies the residual contamination from faint neighbors. Appendix~\ref{app:r50} presents an independent cross-check of our decompositions against the single-S\'ersic size evolution of \PaperI{} using global half-light radii, and Appendix~\ref{app:catalog} describes the released catalog.

\par
Throughout this work, we use $M$ to denote the stellar mass $M_\star$ in units of M$_\odot$ unless otherwise stated. Additionally, we use the AB magnitude system and adopt a standard cosmology with $\Omega_M=0.3$, $\Omega_\Lambda=0.7$ and $H_0=70$~km/s/Mpc.

%%%%%%%%%%%%%%%%%%%#######+++#######%%%%%%%%%%%%%%%%%%%

\section{Data} \label{sec:data}

%%%%%%%%%%%####+####%%%%%%%%%%%

\subsection{Dataset Overview and Galaxy Classification}
\label{sec:clauds} \label{sec:nuvrk-classification}

For this work, we utilize the same data images and ancillary data as in
\PaperII{}. In short, we use the Deep and UltraDeep multi-band ($U+griz$) imaging data from the CFHT Large Area $U$-band Deep Survey\footnote{\url{https://www.clauds.net/}} \citep[CLAUDS;][]{sawickiCFHTLargeArea2019} and the Hyper Suprime-Cam Subaru Strategic Program\footnote{\url{https://hsc.mtk.nao.ac.jp/ssp/}} \citep[HSC-SSP;][]{aiharaHyperSuprimeCamSSP2018, aiharaThirdDataRelease2022} covering $18.6$~deg$^2$ across four survey fields (E-COSMOS, DEEP2-3, ELAIS N1 and XMM-LSS). We also have complementary imaging from the SHIRAZ Survey \citep[][IRAC 3.6 and 4.5~$\mu$m]{annunziatellaSpitzerCoverageHSCDeep2023} in the E-COSMOS, DEEP2-3 and ELAIS N1 fields, and the VIRCAM near-IR wavelength coverage (\textit{Y}, \textit{J}, \textit{H}, and \textit{K$_s$} bands) from the VIDEO \citep{jarvisVISTADeepExtragalactic2013} and UltraVISTA \citep{mccrackenUltraVISTANewUltradeep2012} surveys over a combined 5.5 deg$^2$ across the E-COSMOS and XMM-LSS fields.

Similar to \PaperII{}, we rely on the CLAUDS+HSC photometric catalog by \citet{desprezCombiningCLAUDSHSCSSP2023} made with the HSC Pipeline \citep[hscPipe;][]{boschHyperSuprimeCamSoftware2018} to select our galaxy sample. Photometric redshift estimates are based on \textit{Ugrizy} or \textit{Ugrizy}+\textit{JHK$_s$} (where VISTA \textit{JHK$_s$} bands are available) and calculated using Phosphoros\footnote{\url{https://anaconda.org/astrorama/phosphoros}}, a Bayesian template-fitting code tested in the Euclid photo-$z$ challenge (\citealt{desprezEuclidPreparationEuclid2020}; Paltani et al.\ in preparation). These photo-$z$ measurements reach a precision of $\sigma_{\rm NMAD}\lesssim0.04$ down to $i\sim25$, with an outlier fraction $\lesssim10\%$ from the \textit{Ugrizy} bands alone and $\lesssim6\%$ where near-IR data are available \citep{desprezCombiningCLAUDSHSCSSP2023}.

We estimate the other galaxy properties that we use (stellar masses and rest-frame colors) from the \textit{Ugrizy} photometry together with VISTA \textit{JHK$_s$} (in the XMM-LSS field) or IRAC Ch1 and Ch2 (in the other three fields) using the LePhare \citep{ilbertAccuratePhotometricRedshifts2006} template-fitting code. We fix the redshifts of galaxies to the photometric redshift values from \citet{desprezCombiningCLAUDSHSCSSP2023} and assume the Chabrier initial mass function \citep[IMF;][]{chabrierGalacticStellarSubstellar2003} and an exponentially decaying star formation history. Following the approach of \citet{moutardVIPERSMultiLambdaSurvey2016}, we model dust attenuation with three laws, namely the \citet{prevotTypicalInterstellarExtinction1984} curve, the \citet{calzettiDustContentOpacity2000} curve, and a modified Calzetti curve that incorporates a bump at 2175~\AA. The detailed procedure for these estimations is presented in \citet{chenGalaxyEvolution022025}.

As in \PaperII{}, we adopt a modified variant of the \textit{NUVrK} color-color selection \citep{arnoutsEncodingInfraredExcess2013, moutardFastQuenchingYoung2018, moutardSlowQuenchingGalaxies2020} to classify our galaxies into star-forming and quiescent \citep{chenGalaxyEvolution022025}.
In short, to smoothly account for redshift and mass dependence, we adopt an \textit{NUVrK} selection method based on the distribution of galaxies in a four-dimensional parameter space defined by \textit{NUV-r}, \textit{r-K}, redshift and stellar mass. Our selection criteria for QGs are
\begin{equation}
\begin{split}
    NUV-r &> (c_1 z + c_2 \log{M} + c_3) [(r-K) + c_4], \\
    NUV-r &> c_5,
\end{split}
\label{eq:qg-selection}
\end{equation}
where the empirically calibrated values for the constants $c_1$ to $c_5$ are $-0.145$, 0.03, 1.004, 2.393 and 3.859, respectively.

\begin{figure*}
    \centering
    \includegraphics[width=0.45\linewidth]{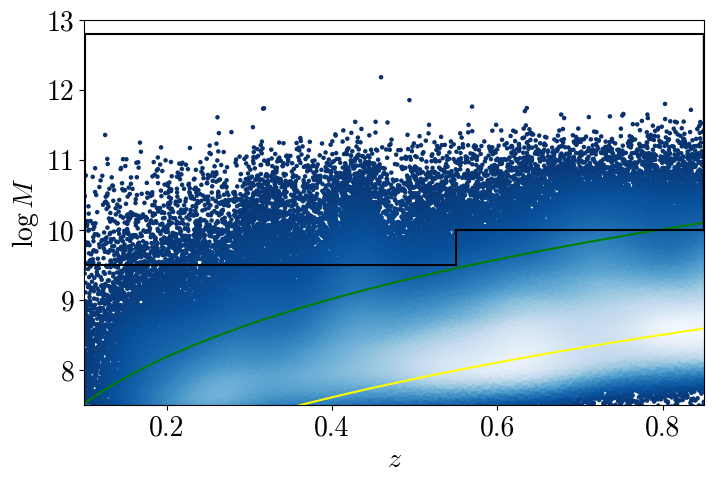}
    \includegraphics[width=0.45\linewidth]{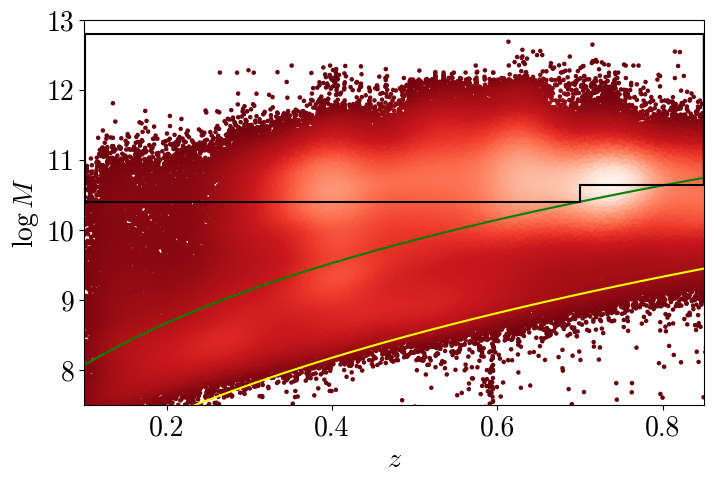}
    \caption{Left: Selection of mass complete sample for SFGs based on the magnitude cut ($i\leq23$~mag) adopted in this work. The distribution of the SFGs from the parent catalog in the stellar mass-redshift space is shown in blue heatmap, and the yellow curve shows the $85\%$ mass completeness limit for these SFGs. The $85\%$ mass completeness limit after applying the magnitude cut is shown in green. The selected mass complete sample is shown within a black boxed region.
    Right: Selection of mass complete sample for similarly bright QGs, with mass completeness limit for QGs shown in green. The distribution of the QGs from the parent catalog is shown in red heatmap. Similar to the left panel, the selected QG sample is shown within the boxed region. }
    \label{fig:mass-complete}
\end{figure*}

%%%%%%%%%%%####+####%%%%%%%%%%%

\subsection{Sample Mass Completeness} \label{sec:mass-complete}

We estimate the stellar mass completeness using the method of \citet{pozzettiZCOSMOS10kbrightSpectroscopic2010}, which assigns each galaxy the stellar mass it would have at the survey flux limit, obtained by scaling its measured mass by the ratio of the limiting flux to its own at a fixed mass-to-light ratio. Taken over the faintest galaxies in a redshift bin, the limiting mass is the value below which $85\%$ of these rescaled masses fall.  The parent catalog is flux-limited to $i < 26$, which ensures reliable photometric redshifts and stellar mass estimates. At this limit, the catalog is mass-complete down to $\log M \gtrsim 8.5$ for SFGs and $\log M \gtrsim 9$ for QGs at $z \leq 0.85$ (yellow curves in Figure~\ref{fig:mass-complete}).

However, bulge+disk decomposition is not feasible for all galaxies in the parent catalog. We perform the structural fits on galaxies with $i\leq 23$~mag (Section~\ref{sec:selection}). The recovery of component sizes in our simulations (Appendix~\ref{app:sim}) degrades smoothly with apparent magnitude, and the fraction of component sizes recovered within $0.3$~dex of the input value falls from $93\%$ at $i\simeq21$ to $84\%$ (bulges) and $88\%$ (disks) in the faintest magnitude bin at this limit. This additional magnitude limit also shifts the $85\%$ stellar mass completeness threshold to $\log M \gtrsim 10.0$ for SFGs and $\log M \gtrsim 10.65$ for QGs in the highest redshift bin (green curves in Figure~\ref{fig:mass-complete}).

The completeness limit rises smoothly with redshift (green curves in Figure~\ref{fig:mass-complete}), whereas our analysis proceeds in redshift bins. A single mass limit across the full range would impose the highest of these thresholds in every bin and severely reduce the sample. We therefore replace the curve with a step function, constant within each of the redshift bins used for the SMR analysis here and in \PaperII{} and chosen to lie above the completeness curve throughout that bin. For SFGs, the adopted mass limits are $\log M > 9.5$ ($0.1 < z < 0.55$) and $> 10.0$ ($0.55 < z < 0.85$). For QGs, the $85\%$ completeness limit lies below $\log M=10.4$ at $z<0.7$ and rises to $\log M=10.65$ at $0.7<z<0.85$. Because we analyze the QG SMR above its pivot point ($\log M\sim 10.4$, \PapersIII{}), we impose a floor of $\log M>10.4$, hence the QG limits are $\log M > 10.4$ ($0.1 < z < 0.7$) and $> 10.65$ ($0.7 < z < 0.85$). We thus obtain a mass-complete sample of 115,840 SFGs and 46,507 QGs (boxed regions in Figure~\ref{fig:mass-complete}). Table~\ref{table:data_selection_summary} summarizes the sample at every stage, from the parent photometric catalog through the mass-complete sample to the numbers of bulges and disks analyzed at each rest-frame wavelength.

\begin{table}
\centering
		\begin{tabular}{|l|c|}
                \hline

                \hline
			 \textbf{Category} & \textbf{Number} \\
			\hline
                All objects ($i<26$) & 7,493,735 \\
                Galaxies with reliable mass measurements & 5,239,677 \\
                Structural-fitting input list ($i\leq23$) & 923,419 \\
                \qquad $0.1<z<1$, usable mass & 540,444 \\
                Science selection (Eqs.~\ref{eq:sel1}--\ref{eq:sel2}) & 493,752 \\
                \qquad SFGs & 398,769 \\
                \qquad QGs & 94,983 \\
                $0.1<z<0.85$ & 438,232 \\
                Mass-complete sample: & \\
                \qquad SFGs & 115,840 \\
                \qquad QGs & 46,507 \\
	        Reliable SE++ fits in UV: & \\
                \qquad SFGs & 106,598 \\
                \qquad\qquad SFG Bulges$^\dagger$ & 43,576 \\
                \qquad\qquad SFG Disks$^\ddagger$ & 105,080 \\
                \qquad QGs & 42,203 \\
                \qquad\qquad QG Bulges$^\dagger$ & 33,833 \\
                \qquad\qquad QG Disks$^\ddagger$ & 41,389 \\
	        Reliable SE++ fits in Optical: & \\
                \qquad SFGs & 108,746 \\
                \qquad\qquad SFG Bulges$^\dagger$ & 55,350 \\
                \qquad\qquad SFG Disks$^\ddagger$ & 105,218 \\
                \qquad QGs & 44,164 \\
                \qquad\qquad QG Bulges$^\dagger$ & 40,439 \\
                \qquad\qquad QG Disks$^\ddagger$ & 36,928 \\
            Reliable SE++ fits in UV \& Optical: & \\
                \qquad SFGs & 104,564 \\
                \qquad QGs & 41,373 \\

                \hline

                \hline
		\end{tabular}
    \caption{Sample selection from the CLAUDS+HSC data. The ``Reliable SE++ fits'' blocks are counted within the mass-complete sample.\\ $^\dagger$Number of bulges with $B/T\geq0.2$, used for SMR fits.\\ 
    $^\ddagger$Number of disks with $B/T\leq0.8$, used for SMR fits.}
	\label{table:data_selection_summary}
\end{table}

The floor at $\log M=10.4$ is not a completeness requirement, but follows from the shape of the quiescent SMR itself. The relation is not a single power law across the full mass range, but is shallow at lower masses and steepens above $\log M\sim10.4$ \citep[e.g.,][]{vanderwel3DHST+CANDELSEvolutionGalaxy2014, kawinwanichakijHyperSuprimeCamSubaru2021, georgeTwoRestframeWavelength2024, georgeEffectsEnvironmentSize2025}. A single relation fitted across that transition would average the two regimes, and its slope would depend on how the sample happens to be distributed in mass rather than on the physics of either branch. We therefore cut at the pivot even at $z<0.7$, where our data reach below it. Every QG result in this work accordingly refers to the massive branch of the relation, and we make no statement about QGs below the pivot. The SFG relation shows no comparable break over the masses we probe, and its limits follow the completeness limit alone.

%%%%%%%%%%%%%%%%%%%#######+++#######%%%%%%%%%%%%%%%%%%%

\section{Methodology} \label{sec:methodology}

To investigate the evolution of galaxy structural components separately, we perform two-component bulge+disk decompositions using \textsc{SourceXtractor++}\footnote{\url{https://ascl.net/2212.018}} (SE++; \citealt{bertinSourceXtractorSoftware2020}), a modern extension of \textsc{Source Extractor}\footnote{\url{https://ascl.net/1010.064}} \citep[\textsc{SExtractor};][]{bertinSExtractorSoftwareSource1996, bertinAutomatedMorphometrySExtractor2011}. SE++ enables simultaneous multi-component, multi-band structural fitting. We model each galaxy with a S\'ersic profile with free index $n$ for the bulge and an exponential profile ($n=1$) for the disk. These bulge+disk fits are performed separately in the $Ugriz$ bands of the CLAUDS+HSC imaging. This approach parallels our single-S\'ersic analyses (\PapersIII{}), but isolates the sizes, S\'ersic indices and light fractions of bulges and disks, and their distinct contributions to the structural evolution of galaxies.

SE++ first detects and segments sources with a threshold-based scheme inherited from \textsc{SExtractor}, and then fits each source with a parametric model convolved with the local PSF. We generate the PSF models for every position in the CLAUDS+HSC images  using the Point Spread Function Extractor\footnote{\url{http://ascl.net/1301.001}} \citep[\textsc{PSFEx};][]{bertinAutomatedMorphometrySExtractor2011, bertinPSFExPointSpread2013} and \textsc{SExtractor}. The fitting process minimizes a modified least-squares cost function weighted by pixel-level uncertainties, with one modification. Residuals larger than $1.5$ times the pixel noise contribute progressively less to the cost than they would in ordinary least squares. Cosmic rays, unmodeled companions and clumpy substructure thus have far less influence on the fitted model. We adopt the SE++ default value of modified $\chi^2$ scale = $1.5$ for this transition. Furthermore, we use the iterative model-fitting mode with at most 250 iterations and 5 meta-iterations to ensure stable convergence.

Our detection settings and model parametrization generally follow the SE++ methodology of the Euclid Collaboration \citep{merlinEuclidPreparationXXV2023, quilleyEuclidGalaxyMorphology2026}, whereas the priors are tuned to the CLAUDS+HSC data as described below. We adopt a detection threshold of $5\sigma$ above the local background, estimated on a grid with \texttt{background-cell-size = 256} pixels to balance accuracy in crowded fields. The fitting model shares a single centroid (\texttt{x, y}) between the two components and parametrizes the fluxes through the total flux and the bulge-to-total fraction, so that the bulge and disk fluxes are $B/T \times F_{\rm tot}$ and $(1-B/T)\times F_{\rm tot}$. Each component carries its own effective radius (\texttt{R$_{e,B}$}, \texttt{R$_{e,D}$}, measured along the semi-major axis), axis ratio (\texttt{q$_B$}, \texttt{q$_D$}) and position angle (\texttt{pa$_B$}, \texttt{pa$_D$}); the bulge additionally carries a free S\'ersic index \texttt{n$_B$}. In total, there are eleven free parameters per galaxy. We use initial parameters derived from built-in functions for isophotal centroid, flux, size and position angle. Table~\ref{tab:sepp-setup} summarizes the full configuration.

We apply no threshold on the reduced $\chi^2$ of the fits. Because SE++ down-weights large residuals, the value it reports is the down-weighted cost per degree of freedom rather than a standard $\chi^2$, and it cannot be read as a goodness-of-fit probability. In practice, it tracks the brightness and the substructure of a galaxy rather than the quality of the fit. In our simulations (Appendix~\ref{app:sim}), the corrected size errors are the same for fits with reduced $\chi^2$ below $1$ and above $3$. What we do check is convergence: only $402$ of the $2.2$ million per-band fits behind the main catalog ($0.02\%$) terminate at the iteration limit. The reduced $\chi^2$, the source flags and the solver stop reason of every fit are released with the catalog (Appendix~\ref{app:catalog}).

SE++ also offers priors that stabilize multi-component fits. The priors adopted here were selected through a controlled campaign of prior variants scored on the recovery of planted galaxies in the simulations (Appendix~\ref{app:sim}). Table~\ref{tab:sepp-setup} also lists the full set of the adopted priors.

These priors play mainly two roles. First, the bulge S\'ersic index carries a weakly informative Gaussian prior with mean $2.5$ and standard deviation $1.5$, $n_B\sim\mathcal{N}(2.5,\,1.5)$, identical in all five bands and supplemented by two one-sided exponential penalties. We place its center between the disk-like bulges that dominate a magnitude-limited sample at these redshifts ($n\simeq1-2$) and the classical de Vaucouleurs value ($n=4$), with a width that reaches both within $1\sigma$ ($n\in[1.0,\,4.0]$), so that a genuine classical bulge remains inexpensive to reach. A soft cap, a prior on \(\exp(n_B-n_0)\) with \(n_0=6\), penalizes unphysically high concentrations while remaining uninformative for lower indices, and a floor penalizes $n_B\lesssim0.3$, below the range occupied by real bulge profiles. We note that this cap is more restrictive than the high-$n$ caps of previous single-S\'ersic studies \citep{georgeTwoRestframeWavelength2024, georgeEffectsEnvironmentSize2025, pizzardoStructuralEvolutionQuiescent2026, kummelcollaborationEuclidDataRelease2026}. Second, the axis ratios of both components and the $B/T$ fraction are bounded by pairs of one-sided exponential `guard walls' anchored outside the physically occupied range ($q\lesssim0.05$ and $q\gtrsim1$, and $B/T\lesssim0.01$ and $B/T\gtrsim0.99$), which suppress divergent solutions while leaving the interior of the parameter space untouched. Radii and axis ratios are fitted with exponential ranges to avoid degenerate solutions.

\begin{deluxetable}{llccl}
\tabletypesize{\footnotesize}
\tablewidth{0pt}
\tablecaption{SE++ configuration, model parameters and priors of the production fits. \label{tab:sepp-setup}}
\tablehead{\colhead{} & \colhead{Parameter} & \colhead{Range} & \colhead{Initial} & \colhead{Prior}}
\startdata
\cutinhead{\textbf{Detection, association and solver}}
& detection threshold & \multicolumn{3}{l}{$5\sigma$ above local background} \\
& background cell size & \multicolumn{3}{l}{256 px (median filter 3)} \\
& association & \multicolumn{3}{l}{nearest input-list object within 5 px; unmatched detections discarded} \\
& source grouping & \multicolumn{3}{l}{\texttt{SPLIT}, group-size limit 15 (Section~\ref{sec:deblend})} \\
& modified $\chi^2$ scale & \multicolumn{3}{l}{1.5} \\
& iterations & \multicolumn{3}{l}{$\leq250$ per meta-iteration; 5 meta-iterations} \\
\cutinhead{\textbf{Shared parameters}}
& \texttt{x, y} & \nodata & isophotal centroid & \nodata \\
& $F_{\rm tot}$ & \nodata & isophotal flux & \nodata \\
& $B/T$ & $(10^{-3},\,1)$, lin & 0.5 & walls at $0.01$, $0.99$\tablenotemark{a} \\
\cutinhead{\textbf{Disk (exponential, $n\equiv1$)}}
& \texttt{R$_{e,D}$} & $(0.05,\,10)\times r_{\rm iso}$, exp & $r_{\rm iso}$ & \nodata \\
& \texttt{q$_D$} & $(0.02,\,1)$, exp & 0.5 & walls at $0.05$, $1.0$\tablenotemark{a} \\
& \texttt{pa$_D$} & free & isophotal angle & \nodata \\
\cutinhead{\textbf{Bulge (S\'ersic, free $n$)}}
& \texttt{R$_{e,B}$} & $(0.05,\,3)\times r_{\rm iso}$, exp & $0.5\,r_{\rm iso}$ & \nodata \\
& \texttt{n$_B$} & $(0.1,\,10)$, lin & 2.0 & $\mathcal{N}(2.5,\,1.5)$; cap, floor\tablenotemark{b} \\
& \texttt{q$_B$} & $(0.02,\,1)$, exp & 0.7 & walls at $0.05$, $1.0$\tablenotemark{a} \\
& \texttt{pa$_B$} & free & isophotal angle & \nodata \\
\enddata
\tablecomments{$r_{\rm iso}$ is the isophotal radius of the detection; ``exp''/``lin'' denote exponential and linear range types. Both position angles start from the isophotal angle of the detection and are fitted independently.}
\tablenotetext{a}{Guard walls are Gaussian priors $\mathcal{N}(0,\,1/3)$ on $\exp[90\,(x_0-x)]$ (floor at $x_0$) and $\exp[90\,(x-x_1)]$ (wall at $x_1$): negligible inside the range, steep beyond it.}
\tablenotetext{b}{Cap: prior $\mathcal{N}(0,\,0.15)$ on $\exp(n_B-6)$. Floor: prior $\mathcal{N}(0,\,0.3)$ on $\exp[3\,(0.3-n_B)]$.}
\end{deluxetable}

\begin{figure*}
    \centering
    \includegraphics[width=\linewidth]{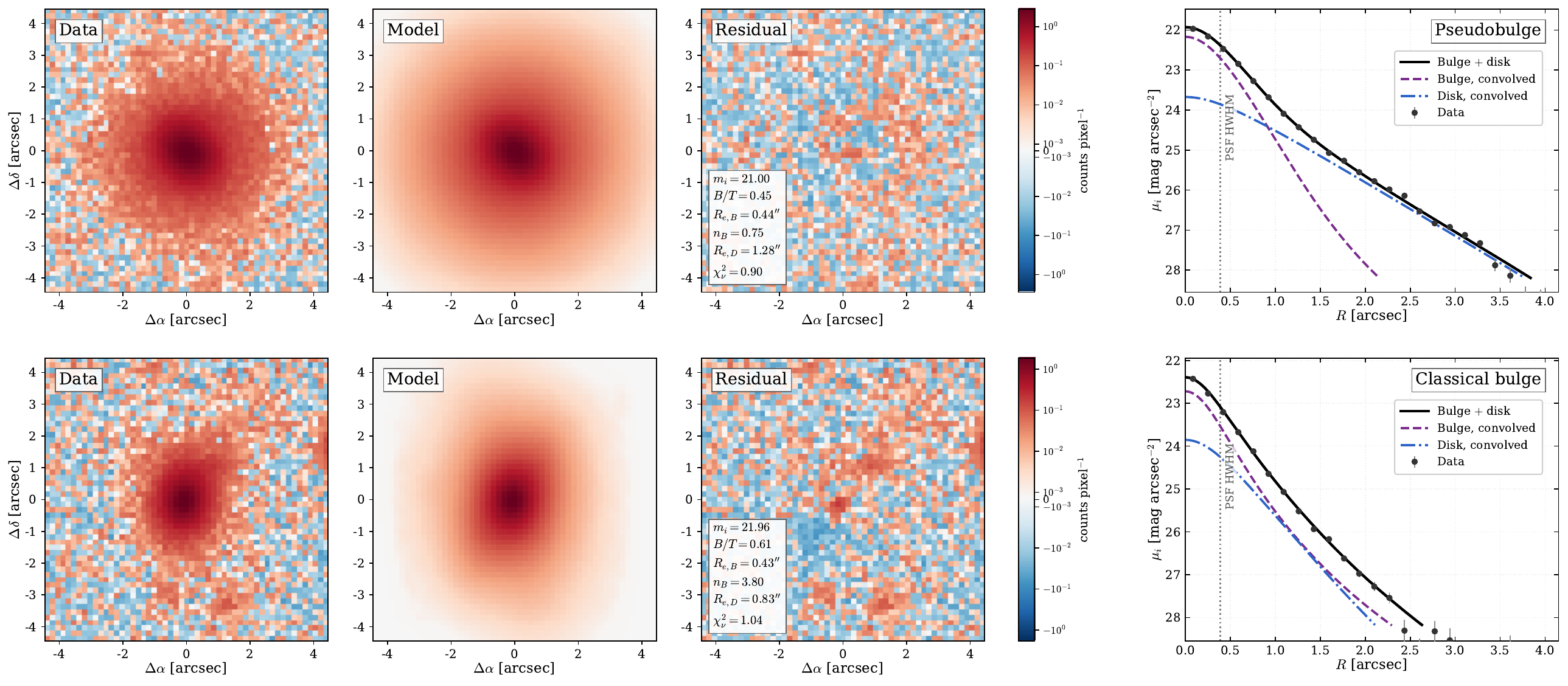}
    \caption{Example bulge+disk decompositions in the $i$ band, for a galaxy with a nearly exponential bulge (top, $n_B=0.75$) and one with a classical bulge (bottom, $n_B=3.80$). The first three panels in each row show the CLAUDS+HSC image cutout, the best-fitting SE++ model and the residual, respectively. The fitted parameters of each galaxy are given in its residual panel. The rightmost panel shows the azimuthally averaged surface-brightness profile of the data as black data points, together with the PSF-convolved bulge, disk and total model profiles in purple, blue and black colored curves, respectively. The dotted vertical line marks the half-width at half-maximum of the PSF ($0\farcs78$ FWHM). }
    \label{fig:fit-example}
\end{figure*}

Figure~\ref{fig:fit-example} shows what the fits look like in practice, and in particular that the adopted priors do not force a single kind of bulge. It presents two galaxies from the $i$-band imaging, one with a nearly exponential bulge ($n_B=0.75$) and one with a classical, de Vaucouleurs-like bulge ($n_B=3.80$). For each galaxy the panels show the image cutout, the best-fitting model convolved with the PSF model of its patch, the residual, and the azimuthally averaged surface-brightness profile with the two components plotted separately. The two bulges lie on either side of the prior center and are separated by about $2\sigma$ of the $n_B$-prior, which shows that the prior is wide enough for the data to select profiles on both sides of it.

Similar to \PapersIII{}, we test the robustness of the fitting methodology and estimate the uncertainties in the fit parameters obtained from SE++ through extensive simulations, in which mock bulge+disk galaxies are planted into the survey images and recovered with the identical SE++ configuration. The campaign comprises $\geq$100,000 planted galaxies per band in all five bands. We use the residuals between the input and recovered parameters both to correct the systematic biases in the measured sizes (using a gradient-boosted regression on the measured properties of each galaxy) and to assign every measurement a per-galaxy uncertainty. Throughout this work, we adopt these corrected sizes along with their simulation-driven uncertainties. We discuss the simulations, the correction and the uncertainty model in Appendix~\ref{app:sim}.

%%%%%%%%%%%####+####%%%%%%%%%%%

\subsection{Simultaneous Fitting of Blended Neighbors} 
\label{sec:deblend}

Light from blended neighbors is a well-documented hazard for parametric fits of deep imaging \citep[e.g.,][]{hausslerGEMSGalaxyFitting2007, hausslerGALAPAGOS2GALFITMGAMA2022}. Our analysis is subject to the same issue. In particular, the profile wings of a neighbor resemble an extended exponential envelope, and this inflates the disk sizes specifically in the bulge dominated galaxies, as we quantify in Appendix~\ref{app:neighbors}. Single-S\'ersic sizes are expected to be less sensitive to this effect, because a single profile has no separate low surface brightness component that can absorb the wings of a neighbor. 

We therefore enable SE++'s \texttt{SPLIT} source grouping, where we model the blended systems simultaneously rather than one source at a time. We run SE++ in association mode against a custom catalog that contains, in addition to the $i\leq23$ science targets, every companion from the parent photometric catalog that lies within $3.4\arcsec$ (20 pixels) of a target and within 2 magnitudes of the faintest target of its group. 

All structural parameters of all group members are optimized at once, and we cap the group size at 15 members for efficiency.\footnote{This cap is never reached in practice.} Across the four CLAUDS+HSC fields, $\sim8-15\%$ of the fitted sources (targets and companions) are grouped per band ($15.3\%$ in the deepest $i$ band). We also tested and rejected two alternatives. Masking the pixels of non-target neighbors does not measurably improve the fits, most likely because the mask footprint removes the neighbor's core while leaving the wings that contaminate the fit, and can encroach on the target's own light. Simply including the companions in the source list without fitting them simultaneously has no significant effect either. Hence, we adopt the custom group fitting which considerably improves the fitting results. 

The gain is substantial, and we can measure it directly. Without the joint fitting, galaxies with a cataloged neighbor within $3\arcsec$ carry $i$-band disk sizes larger by $0.15$~dex than isolated galaxies at matched magnitude and $B/T$, whereas their bulge sizes differ by less than $0.01$~dex. The joint fitting removes about half of this disk offset, and it changes fewer than $1\%$ of the bulge sizes by more than $0.3$~dex against $4\%$ of the disk sizes. However, we do not fit every cataloged source in the stamp. Because each companion adds its own free parameters to the group, and companions beyond the $2$~mag window are too faint for those parameters to be constrained, including them would add cost and degeneracy without improving the target. 

We note however that this procedure does not remove the neighbor contamination entirely, because we model only the brighter companions. Fainter companions are never modeled, and their light stays in the stamp. The exponential disk component absorbs the light from these unmodeled faint companions, especially when $B/T$ of the target galaxy is high. We detail the contamination from the neighboring sources in Appendix~\ref{app:neighbors}. The size correction of Appendix~\ref{app:sim} is calibrated on galaxies planted into the real images and therefore absorbs part of this bias, and we propagate the remainder into the systematic uncertainties.

%%%%%%%%%%%####+####%%%%%%%%%%%

\subsection{Science Sample} \label{sec:selection}

The SE++ association-mode input list is drawn from the \citet{desprezCombiningCLAUDSHSCSSP2023} photometric catalog with $i\leq 23$~mag, inside the HSC and CLAUDS footprints, outside the bright-star and artifact masks, and not flagged as compact or point-like. It contains 923,419 objects across the four fields. Of these, 540,444 have a photometric redshift in $0.1<z<1$ together with a usable stellar mass estimate, and these galaxies form the structural catalog used in this work.

For the science analysis we retain galaxies that satisfy two conditions (catalog flags from \citealt{chenGalaxyEvolution022025}). The first requires that a galaxy lie inside the region where all five bands are available and that its parent-catalog photometry is not flagged as failed or point-like, in which all of the following must hold, 
\begin{equation}
\begin{split}
   &\texttt{inside\_hsc}=1, \quad \texttt{isCompact}=0, \\
   &\texttt{i\_compact\_flag}=0, \quad \texttt{HIGH\_MASS\_FLAG}=0, \\
   &\texttt{cmodel\_fail\_flag}=0, \quad i\leq 23, \\
   &\text{and either } \texttt{inside\_u}=1 \text{ or } \texttt{inside\_uS}=1,
\end{split}
\label{eq:sel1}
\end{equation}
and the second is an extendedness condition that removes residual stellar contamination using the difference between the PSF and cModel magnitudes,
\begin{equation}
\begin{split}
    &\texttt{isOutsideMask}>0, \ \text{and either} \\
    &\quad i_{\rm cmod}>20 \ \text{ and } \ i_{\rm psf}-i_{\rm cmod}>0 \\
    &\text{or} \quad i_{\rm cmod}<20 \ \text{ and } \ i_{\rm psf}-i_{\rm cmod}>0.2.
\end{split}
\label{eq:sel2}
\end{equation}
Together they retain 493,752 of the 540,444 galaxies ($91.4\%$), of which 398,769 are classified as star-forming and 94,983 as quiescent using Eq.~\ref{eq:qg-selection}.

%%%%%%%%%%%%%%%%%%%#######+++#######%%%%%%%%%%%%%%%%%%%

\section{Bulges and Disks in Two Rest-frame Wavelengths} \label{sec:two-wave-BD}

Following \PapersIII{}, we estimate the structural parameters of bulge and disk components in two rest-frame wavelengths: $3000$\AA\ (UV) and $5000$\AA\ (optical).
A band of effective wavelength $\lambda_{\rm eff}$ samples the rest frame at $\lambda_{\rm eff}/(1+z)$, and to measure a galaxy at a fixed rest-frame wavelength $\lambda_0$ we interpolate between the two observed bands that bracket $\lambda_{\rm obs}=\lambda_0(1+z)$. We adopt the central wavelength of $3538$~\AA\ for the $U$ band\footnote{The XMM-LSS field carries only the older $u^{*}$ filter, whose central wavelength is $3743$~\AA\ \citep{sawickiCFHTLargeArea2019}, but we adopt $3538$~\AA\ for both $U$ filters. For the $30\%$ of the mass-complete sample in XMM-LSS, this choice shifts the $g$-band weight by at most $0.10$ (e.g., from $0.48$ to $0.58$ at $z=0.4$). Because the median $u$-to-$g$ size ratio of bulges is $0.07$~dex and that of disks is close to zero, the resulting change in the interpolated rest-UV sizes is below $0.01$~dex, and we neglect it.} \citep{sawickiCFHTLargeArea2019} and effective wavelengths of $4754$, $6175$, $7711$ and $8898$~\AA\ for the HSC $g$, $r$, $i$ and $z$ bands, respectively, and define the interpolation weights linearly in $\ln \lambda$,
\begin{equation}
    w_b = \frac{\ln \lambda_{\rm obs} - \ln \lambda_a}{\ln \lambda_b - \ln \lambda_a}, \qquad w_a = 1-w_b,
\label{eq:restframe-weights}
\end{equation}
where $a$ and $b$ label the bracketing bands. 

We interpolate the effective radii in the logarithm, $\log R_e(\lambda_0)=w_a\log R_{e,a}+w_b\log R_{e,b}$, because the wavelength dependence of galaxy sizes is well described by a power law, $R_e\propto\lambda^{\Gamma}$ \citep[e.g.,][]{vanderwel3DHST+CANDELSEvolutionGalaxy2014}. It is also the variable in which the SMR is fitted in log-log space (Section~\ref{sec:smr}). Hence, the sizes are interpolated in the space in which they are used, although the median difference between linear and logarithmic interpolation is below $1\%$. Because the S\'ersic index, the axis ratios and $B/T$ are not scale quantities, we treat them linearly instead.

Additionally, the size uncertainties are combined linearly rather than in quadrature, $\sigma(\lambda_0)=|w_a|\sigma_a+|w_b|\sigma_b$. Quadrature addition is appropriate only for independent errors. However, these uncertainties are dominated by the bulge/disk light-sharing degeneracy, a property of the galaxy and of its decomposition rather than a photon-noise term, and therefore common to both adjacent bands.

No bracketing pair exists where $\lambda_{\rm obs}$ lies beyond the effective wavelength of the bluest or the reddest band, which occurs at rest-frame $3000$\AA\ for $z\lesssim0.18$ and at rest-frame $5000$\AA\ for $z\gtrsim0.78$. In these cases $\lambda_{\rm obs}$ is within the passband of the $u$ or $z$ band, and yet we still extrapolate the sizes in $\ln\lambda$ from the two nearest bands rather than adopting the outermost band alone. This extrapolation weight reaches $1.27$ at $z=0.85$. Because the median size ratio between adjacent bands is small, the two choices differ by less than $0.01$~dex in the median sizes at $5000$\AA\ and $0.02$~dex at $3000$\AA, well below the per-galaxy uncertainties. The affected galaxies, $37\%$ (SFGs) and $47\%$ (QGs) of the rest-optical measurements in our highest redshift bin and $28\%$ and $48\%$ of the rest-UV measurements in our lowest bin, are flagged in the catalog (Appendix~\ref{app:catalog}). Where fit results exist in only one of the two bracketing bands, we adopt that band.

One consequence of the depth of the $U$-band imaging deserves explicit mention. Only $71\%$ of the galaxies in the structural catalog have a $U$-band fit. A small part of this loss reflects missing $u$ or $u^{*}$ coverage or poor PSF models, but most of the missing galaxies are too faint to model in the $U$ band, mainly QGs at $z>0.6$. For example, at $0.70<z<0.85$ the $U$ band probes $\sim2000$~\AA, where evolved stellar populations emit little light. At $0.10<z<0.585$, where the $U$ band contributes to the rest-frame UV measurement, more than $80\%$ of the galaxies have a $U$-fit. Where the $U$ band is the missing member of a bracketing pair, we use the single-band fallback described above. For the galaxies that have both bands we measure the size twice, once by interpolating the bracketing pair and once from the fallback band alone, and the difference between the two is the error the fallback introduces. For disks it is pure scatter with no bias. For bulges it is a bias, because the fallback measures the galaxy at the effective wavelength of the fallback band instead of at rest-frame $3000$\AA. The bias is therefore largest where that mismatch is largest. It is $+0.064$~dex at $0.10<z<0.25$, falls to $+0.013$~dex at $0.40<z<0.55$, and vanishes above $z\simeq0.55$, where rest-frame $3000$\AA\ has moved beyond the $g$ band and the fallback band is the correct band. Because the fallback to the $g$ band is rare at low redshift where it matters, the net effect on any median in this work is less than $+0.006$~dex, an order of magnitude below the per-galaxy uncertainties, and we do not correct for it.

However, we correct the bulge and disk sizes for other systematic biases identified in our image simulations with the gradient-boosted regression calibration of Appendix~\ref{app:sim}. 
The net effect of this correction depends on the component and the population. Over the galaxies that enter the SMR fits, i.e., after the mass-completeness cuts (Section~\ref{sec:mass-complete}) and the $B/T$ cuts described below, the median correction changes the bulge sizes by factors of $1.10$ in the rest-UV and $0.91$ in the rest-optical, and the disk sizes by $0.97$ and $0.99$. However, the per-galaxy corrections span a considerable range in both directions, with a $16$--$84$ percentile width of $0.24$~dex for bulges and $0.26$~dex for disks at rest-frame $3000$\AA. The catalog provides the uncorrected sizes alongside the corrected ones (Appendix~\ref{app:catalog}).

Our simulations (Appendix~\ref{app:sim}) also indicate that, although SE++ models the overall light profile well, the size of an individual component is reliable only when that component contributes at least 20\% of the total modeled flux. Therefore, we select bulges with $B/T\geq0.2$ and disks with $B/T\leq0.8$, applied to the rest-frame $B/T$ at the wavelength being analyzed, as in previous studies \citep[e.g.,][]{allenMillenniumGalaxyCatalogue2006, meertCatalogue2DPhotometric2015, dimauroCatalogPolychromaticBulgedisc2018,dimauroCoincidenceMorphologyStar2022, hausslerGALAPAGOS2GALFITMGAMA2022}. Table~\ref{table:data_selection_summary} lists the number of bulges and disks that meet these criteria.

These cuts act on the light fraction carried by a component and never on its measured size. They exclude $59\%$ ($49\%$) of the SFG bulges and $1\%$ ($3\%$) of the SFG disks in the rest-UV (rest-optical), and $20\%$ ($8\%$) of the QG bulges and $2\%$ ($16\%$) of the QG disks. The SFG bulge exclusion is by far the largest of these, and it follows from the bulge being the faintest component we fit in an SFG. The excluded bulges have median stellar masses within $0.07$~dex and median redshifts within $0.03$ of the ones we keep, which rules out a gross bias in mass or in epoch. Among the disks, the largest median offsets reach $0.15$~dex in mass, in the two cases where under $2\%$ of the sample is removed. We discuss what this exclusion does and does not permit us to conclude in Section~\ref{sec:caveats}.

The previous numbers count the components the cuts remove. However, they remove the unsuitable galaxies only partially, as the cuts act on the measured $B/T$. In the simulations, two thirds of the galaxies with true $B/T>0.8$ are measured at $B/T\leq0.8$ and thus enter the disk sample, where they make up $8\%$ of it. Their corrected disk sizes are biased low by $0.16$~dex, which moves the median disk size by $0.01$~dex. Likewise, $14\%$ of the bulge sample has true $B/T<0.2$, with a net effect of $0.005$~dex on the median bulge size. Both effects are an order of magnitude below the per-galaxy uncertainties.

We note that not every galaxy has a measurement at both rest-frame wavelengths (Table~\ref{table:data_selection_summary}). In summary, out of the mass-complete sample, we have structural parameters for 110,747 SFGs in rest-UV and 111,691 SFGs in rest-optical. Similarly, the corresponding numbers for QGs are 45,466 and 46,044, respectively. Out of these, 109,444 SFGs and 45,298 QGs have structural component fits in both rest-frame wavelengths. Thus, more than $94\%$ of the mass-complete sample have reliable fits in both rest-frame wavelengths. The galaxies without a measurement have median stellar masses and redshifts within $0.1$~dex and $0.07$ of those with one, although they are fainter by up to $0.5$~mag in $i$. Hence, we do not expect their exclusion to affect our analysis.

\begin{figure*}
    \centering
    \includegraphics[width=0.65\linewidth]{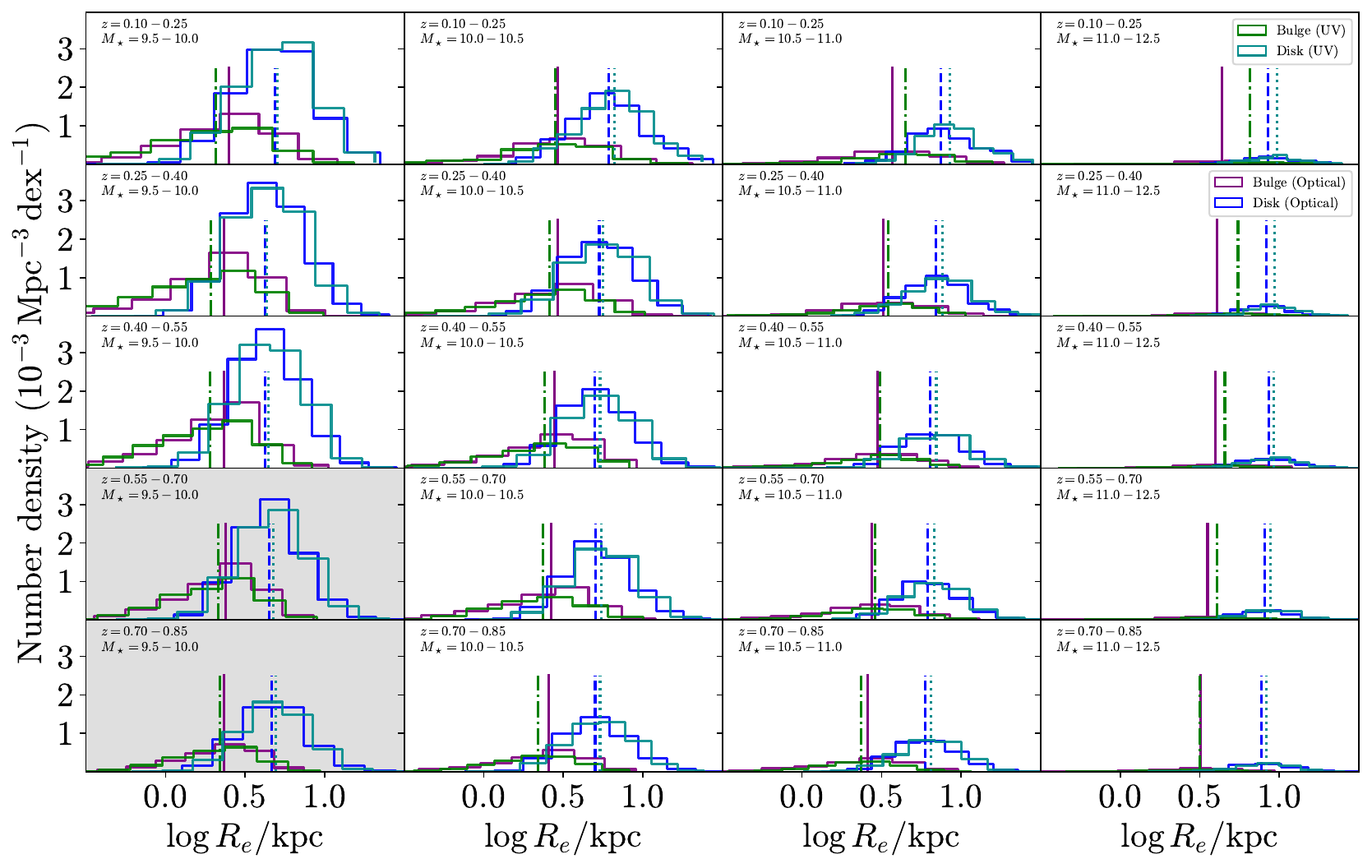}
    \includegraphics[width=0.65\linewidth]{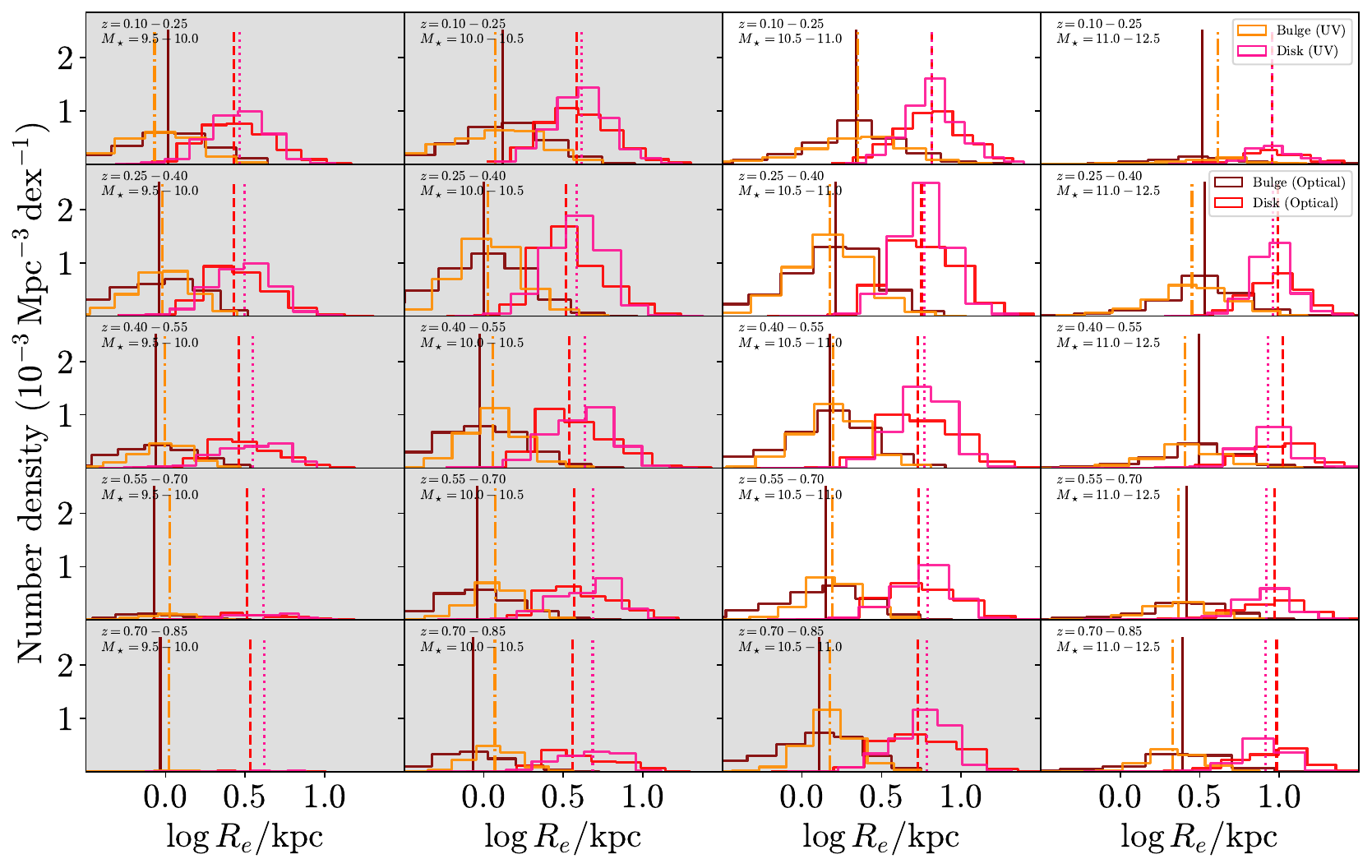}
    \caption{ Top panels: Distribution of the sizes of the structural components of SFGs in rest-frame UV and optical wavelengths. The green (purple) color denotes bulges in UV (optical), whereas the cyan (blue) shows the distribution for disks in UV (optical). As we move from left to right, the stellar masses of the galaxies increase. Similarly, we move from lower to higher redshift bins downward. The y-axis shows the number density in comoving volume. The median values of $\log (R_e/\text{kpc})$ for bulges and disks in UV and optical wavelengths in every panel are denoted by the vertical lines. We show the sizes of bulges only if the bulge-to-total ratio, $B/T\geq0.2$, and we show the sizes of disks only if $B/T\leq0.8$. The panels affected by sample mass incompleteness are shaded grey. 
    Bottom panels: Distribution of the sizes of the structural components of QGs. The orange (maroon) color represents bulges in UV (optical), while the pink (red) represents disks in UV (optical). Note: The plotted sizes include the size correction of Appendix~\ref{app:sim}.}
    \label{fig:re-dist}
\end{figure*}

Figure~\ref{fig:re-dist} presents the distribution of effective radii for these \textit{significant} bulge and disk components of SFGs (the top panels) and QGs (the bottom panels), measured in two rest-frame wavelengths. In this figure and throughout this work, we use cyan (UV) and blue (optical) colors for SFG disks and pink (UV) and red (optical) colors for QG disks. Likewise, we use green (UV) and purple (optical) colors for SFG bulges, and orange (UV) and maroon (optical) colors for QG bulges.

Bulges and disks have very different size distributions. Bulge size distributions are generally broader than those of disks, which is expected because the bulge S\'ersic index is free whereas the disks are fixed to $n=1$. In addition, disks are more extended than bulges for both populations and wavelengths in every stellar mass ($\log M > 9.5$) and redshift ($0.1 < z < 0.85$) bin, as the median sizes show (vertical lines in Figure~\ref{fig:re-dist}). Among the galaxies that enter both samples, the bulge is the larger component in $6\%$ ($8\%$) of the SFGs in the rest-UV (rest-optical) and in only $0.2\%$ ($0.4\%$) of the QGs.

In addition, the sizes of bulges and disks increase with stellar mass and decrease with redshift for both populations and at both wavelengths. This mass dependence is considerably steeper for QGs than for SFGs. These trends mirror those of the global sizes in \PaperI{}. 

The sizes of galaxy components also depend on the rest-frame wavelength, which we compare for the same galaxies within a fixed mass and redshift bin. Based on the median values in Figure~\ref{fig:re-dist}, the disks of both populations are more extended in the rest-UV than in the rest-optical, except for the most massive QG disks ($\log M>11$), which are smaller in the UV. Similar wavelength dependence has been recently reported by \citet{quilleyColorDichotomyGradients2026} between the $g$ and $i$ bands for the disks of spiral galaxies. On the other hand, bulges show a weaker and less uniform behavior. At lower masses $\log M<10.5$, SFG bulge sizes are more extended in optical than in UV, but the trend reverses at $\log M>10.5$. In contrast, QG bulges are generally smaller in the UV than in the optical at higher masses and show the opposite trend at lower masses. Furthermore, the wavelength-dependent trend of QG bulges is observed to change with redshift across the mass bins.

The plotted sizes include the correction of Appendix~\ref{app:bias correction}. We caution, however, that the plotted distributions do not account for uncertainties in the size measurements. While they effectively highlight overall trends, a more rigorous interpretation requires incorporating both measurement uncertainties and systematic effects. We address this by using size estimates derived from the SMR, which accounts for uncertainties in both mass and size measurements when estimating the characteristic sizes of galaxy components at a given stellar mass (Section~\ref{sec:smr}).

\begin{figure}
    \centering
    \includegraphics[width=1\linewidth]{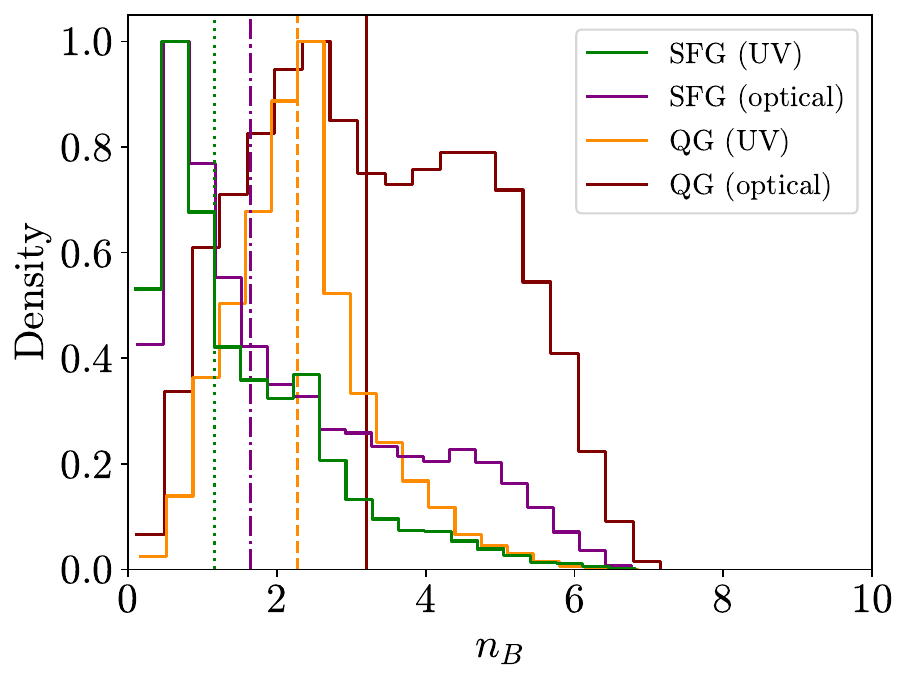} \includegraphics[width=1\linewidth]{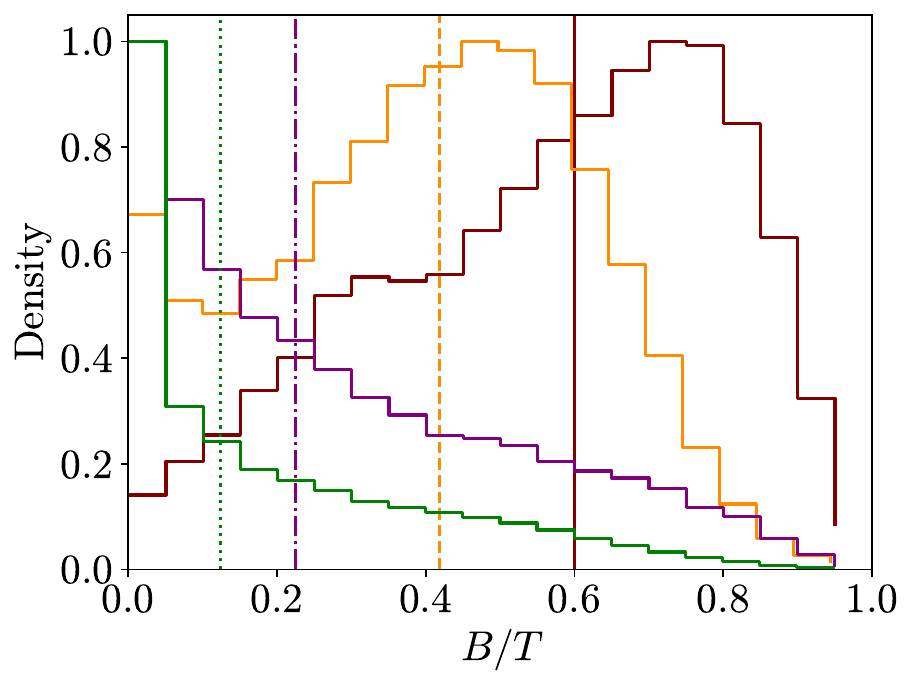}
    \caption{The top panel: Distribution of S\'ersic indices of bulges in $\log M>10.5$ galaxies with significant bulge component ($B/T\geq0.2$). The green (purple) represent the SFG bulges in UV (optical) while the orange (maroon) represent the QG bulges in UV (optical). In each histogram, the bins are normalized to the value of the most populated bin. The vertical lines represent the median values. The bottom panel: Distribution of bulge-to-total (B/T) ratios for SFGs and QGs with stellar masses $\log M>10.5$ in two rest-frame wavelengths. Rest of the details are same as in the top panel. Note: The S\'ersic indices and $B/T$ ratios are as measured, with no correction applied.}
    \label{fig:n-dist}
\end{figure}

The distribution of S\'ersic indices of bulges ($n_B$) clearly differs between SFGs and QGs (the top panel of Figure~\ref{fig:n-dist}). Among SFGs with a bulge bright enough to measure, the bulges have lower indices, typically $n_B<2$, and hence more disk-like, less centrally concentrated light profiles. In contrast, QG bulges typically have more centrally concentrated profiles with $n_B>2$.

The bulge S\'ersic index also rises with rest-frame wavelength in both populations. For $\log M>10.5$ bulges, the median $n_B$ increases from 1.2 in the rest-UV to 1.7 in the rest-optical for SFGs and from 2.3 to 3.3 for QGs. This trend is consistent with the single-S\'ersic $n$ of \PaperI{}, which is weighted by the brightest central pixels and hence follows $n_B$ for non-negligible bulges. It indicates that the older stellar populations traced by rest-optical light are more centrally concentrated in bulges than the younger stars that dominate the rest-UV emission. Nevertheless, both populations display a high-$n_B$ tail in the rest-UV, and some optical bulges have $n_B\sim1$, which points to structural diversity among bulges. However, we caution that S\'ersic indices are generally less robust than $R_e$ estimates, particularly in seeing-limited ground-based imaging \citep{davariHowRobustAre2014, dewsnapGALFITingAGNHost2023, georgeTwoRestframeWavelength2024}.

We note that only a few bulges reach the soft cap on the S\'ersic index in our fitting pipeline (Section~\ref{sec:methodology}). In the rest-optical, $3.6\%$ of the QG bulges and $1.0\%$ of the SFG bulges with $\log M>10.5$ and $B/T\geq0.2$ have $n_B>6$, and fewer than $0.2\%$ do in the rest-UV. Because the cap penalizes $n_B>6$, these values are lower limits. However, they are too few to affect our finding that QG bulges are more concentrated than SFG bulges at both wavelengths.

The $B/T$ distributions (the bottom panel of Figure~\ref{fig:n-dist}) follow the same pattern. As expected, QGs have higher $B/T$ than SFGs. For example, $46\%$ of SFGs with $\log M > 10.5$ have bulges contributing less than $20\%$ of the total rest-optical light, compared to $8\%$ among QGs. This is the same population that the $B/T$ threshold removes from the bulge samples, and the bottom panel therefore shows directly how large that exclusion is at the high-mass end. 

Moreover, both populations have higher $B/T$ in the rest-optical than in the rest-UV. The light of the older stellar populations, or of the more attenuated ones (Section~\ref{sec:caveats}), is therefore more concentrated toward the bulge than the UV-bright light. Between the rest-UV and rest-optical for $\log M > 10.5$ galaxies, the median $B/T$ rises from 0.12 to 0.23 in SFGs and from 0.42 to 0.60 in QGs, and the bulge-dominated fraction ($B/T > 0.5$) from 35\% to 63\% in QGs and from 12\% to 21\% in SFGs. As with $n_B$, we caution that $B/T$ is generally less robust than the $R_e$ of components that contribute significantly to the total light profile (Appendix~\ref{app:sim}).
%%%%%%%%%%%%%%%%%%%#######+++#######%%%%%%%%%%%%%%%%%%%

\section{Size--Mass Relations of Bulges and Disks} \label{sec:smr}

\begin{figure*}
    \centering
    \includegraphics[width=1\linewidth]{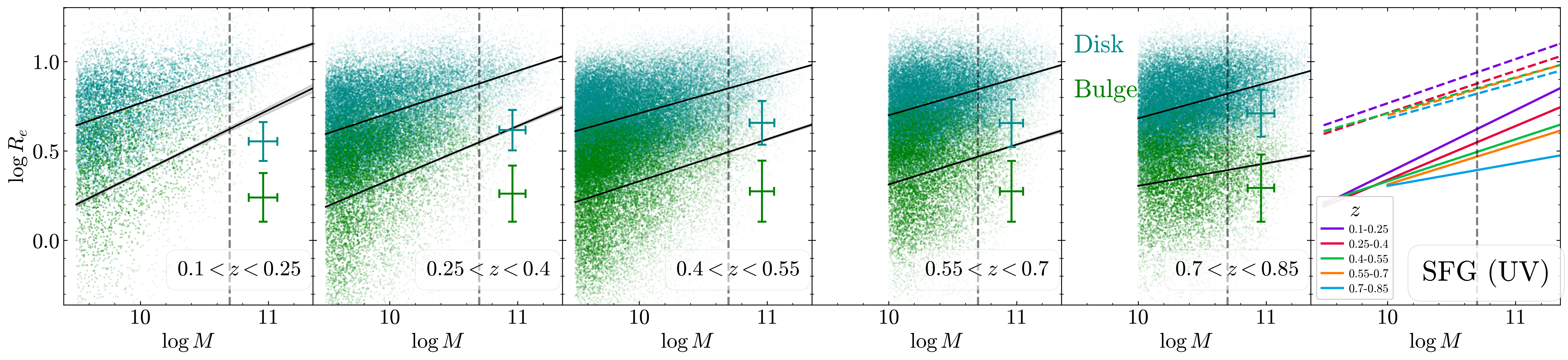}
    \includegraphics[width=1\linewidth]{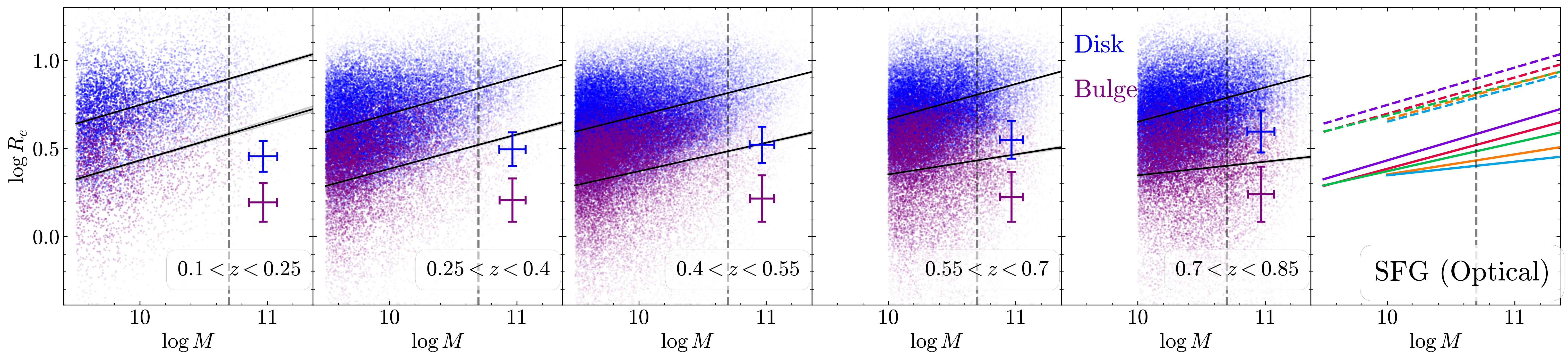}
    \includegraphics[width=1\linewidth]{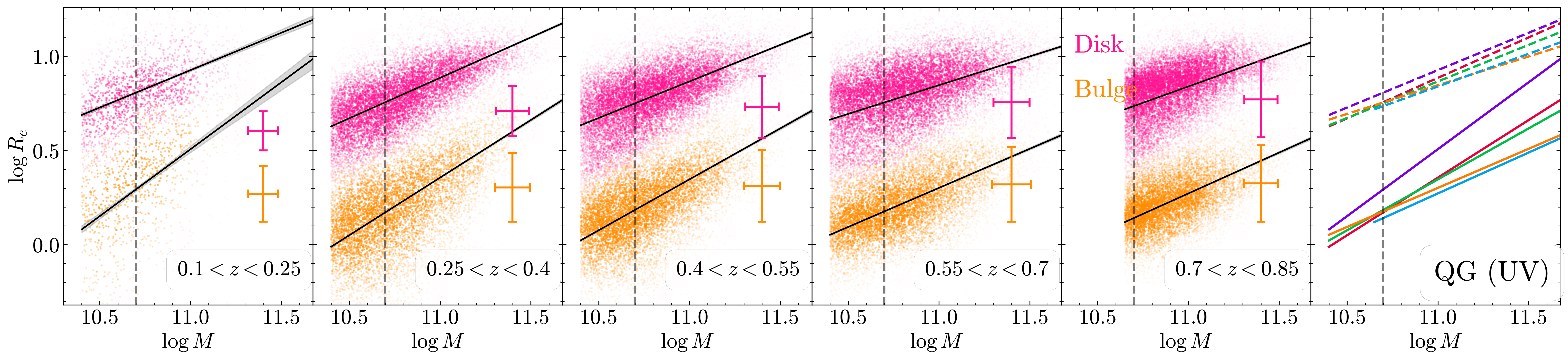}
    \includegraphics[width=1\linewidth]{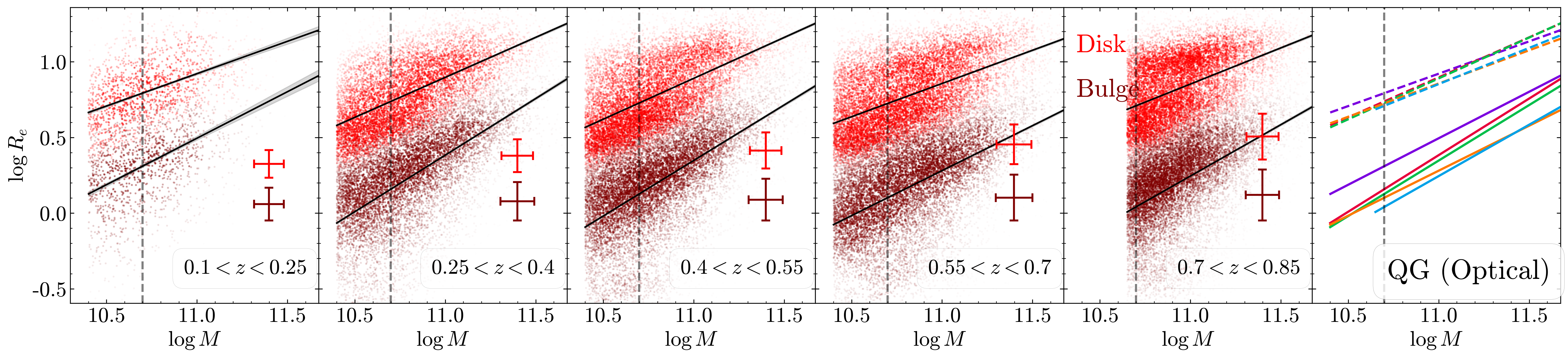}
        \caption{The SMRs for bulges and disks of SFGs (two rows on top) and QGs (two rows on the bottom). For SFGs and QGs, the first row shows the SMR in rest-UV and the second row shows the same in rest-optical. In each row, the first five panels show the SMRs in different redshift bins, with the best-fit SMRs for the components shown in black and their uncertainty as a gray band. In each redshift bin, the distribution of bulges and disks in the SMR plane is shown in separate colors as labeled in the image and we follow the same color pattern throughout this work. The final column illustrates the best-fit SMRs from all redshift bins together, colored by redshift bin (solid lines for bulges and dashed lines for disks), each drawn only over the mass range fitted in that bin. In every panel, the vertical dashed line denotes the fiducial mass $M_0 = 5\times10^{10}M_\odot$. The error cross in each redshift panel gives the median per-galaxy uncertainty in stellar mass and in half-light radius of the galaxies plotted in that panel, in the component's own color.}
    \label{fig:bd-smr}
\end{figure*}

\begin{deluxetable*}{|c|c|c|c|c|c|c|r|r|c|c|c|c|}
\tabletypesize{\scriptsize}
\tablewidth{0pt}
\tablecaption{Best-fit parameters of the SMR (Eq.~\ref{eq:smr}) and the size evolution (Eq.~\ref{eq:size-evolve}) of the bulge and disk components of SFGs and QGs in rest-frame UV and optical wavelengths. \label{tab:fitresults}}
\tablehead{
\colhead{Type} & \colhead{Comp.}& \colhead{$z$} & \colhead{$\log R_0$} & \colhead{$\alpha$} & \colhead{$\sigma_{\log R_e}$} & \colhead{$\log M_l$} & \colhead{$N_{t}$} & \colhead{$N_{s}$} & \colhead{$z_{med}$} & \colhead{$R_e^0$} & \colhead{$\beta$} & \colhead{$\sigma_{\rm int}$}
}
%\colnumbers
\startdata
%%%%%%%%%%%%%%%%%%%%%%%%%%%%
\multicolumn{13}{c}{$3000$\AA} \\
\hline
\multirow[c]{10}{*}{SFG} & \multirow[c]{5}{*}{Bulge} & $0.10-0.25$ & $ +0.62 \pm 0.01 $ & $ 0.35 \pm 0.02 $ & $ 0.32 $ & $9.50$ & 6792 & 2707 & $0.21$ & \multirow[c]{5}{*}{$5.17 \pm 0.52$} & \multirow[c]{5}{*}{$-1.26 \pm 0.24$} & \multirow[c]{5}{*}{$0.030$} \\
& & $0.25-0.40$ & $ +0.55 \pm 0.01 $ & $ 0.30 \pm 0.01 $ & $ 0.27 $ & $9.50$ & 20282 & 8583 & $0.32$ & & & \\
& & $0.40-0.55$ & $ +0.50 \pm 0.00 $ & $ 0.24 \pm 0.01 $ & $ 0.24 $ & $9.50$ & 34189 & 14763 & $0.45$ & & & \\
& & $0.55-0.70$ & $ +0.47 \pm 0.00 $ & $ 0.22 \pm 0.01 $ & $ 0.22 $ & $10.00$ & 22782 & 9098 & $0.64$ & & & \\
& & $0.70-0.85$ & $ +0.39 \pm 0.00 $ & $ 0.13 \pm 0.01 $ & $ 0.19 $ & $10.00$ & 22553 & 8425 & $0.76$ & & & \\
\cline{2-13}
& \multirow[c]{5}{*}{Disk} & $0.10-0.25$ & $ +0.94 \pm 0.01 $ & $ 0.25 \pm 0.01 $ & $ 0.20 $ & $9.50$ & 6792 & 6700 & $0.21$ & \multirow[c]{5}{*}{$9.17 \pm 0.61$} & \multirow[c]{5}{*}{$-0.59 \pm 0.17$} & \multirow[c]{5}{*}{$0.026$} \\
& & $0.25-0.40$ & $ +0.88 \pm 0.00 $ & $ 0.24 \pm 0.00 $ & $ 0.18 $ & $9.50$ & 20282 & 19987 & $0.32$ & & & \\
& & $0.40-0.55$ & $ +0.85 \pm 0.00 $ & $ 0.20 \pm 0.00 $ & $ 0.17 $ & $9.50$ & 34189 & 33644 & $0.45$ & & & \\
& & $0.55-0.70$ & $ +0.84 \pm 0.00 $ & $ 0.21 \pm 0.01 $ & $ 0.16 $ & $10.00$ & 22782 & 22430 & $0.64$ & & & \\
& & $0.70-0.85$ & $ +0.82 \pm 0.00 $ & $ 0.20 \pm 0.00 $ & $ 0.15 $ & $10.00$ & 22553 & 22319 & $0.76$ & & & \\
%%%%%%%%%%%%%%
\hline
%%%%%%%%%%%%%%
\multirow[c]{10}{*}{QG} & \multirow[c]{5}{*}{Bulge} & $0.10-0.25$ & $ +0.29 \pm 0.01 $ & $ 0.71 \pm 0.05 $ & $ 0.28 $ & $10.40$ & 1561 & 1032 & $0.18$ & \multirow[c]{5}{*}{$2.08 \pm 0.32$} & \multirow[c]{5}{*}{$-0.75 \pm 0.36$} & \multirow[c]{5}{*}{$0.048$} \\
& & $0.25-0.40$ & $ +0.17 \pm 0.00 $ & $ 0.61 \pm 0.01 $ & $ 0.15 $ & $10.40$ & 8691 & 7241 & $0.36$ & & & \\
& & $0.40-0.55$ & $ +0.18 \pm 0.00 $ & $ 0.54 \pm 0.01 $ & $ 0.10 $ & $10.40$ & 10677 & 8735 & $0.46$ & & & \\
& & $0.55-0.70$ & $ +0.18 \pm 0.00 $ & $ 0.41 \pm 0.01 $ & $ 0.07 $ & $10.40$ & 10781 & 8226 & $0.65$ & & & \\
& & $0.70-0.85$ & $ +0.14 \pm 0.00 $ & $ 0.43 \pm 0.01 $ & $ 0.02 $ & $10.65$ & 10493 & 8599 & $0.77$ & & & \\
\cline{2-13}
& \multirow[c]{5}{*}{Disk} & $0.10-0.25$ & $ +0.81 \pm 0.00 $ & $ 0.40 \pm 0.02 $ & $ 0.13 $ & $10.40$ & 1561 & 1538 & $0.18$ & \multirow[c]{5}{*}{$6.62 \pm 0.49$} & \multirow[c]{5}{*}{$-0.36 \pm 0.18$} & \multirow[c]{5}{*}{$0.023$} \\
& & $0.25-0.40$ & $ +0.76 \pm 0.00 $ & $ 0.43 \pm 0.01 $ & $ 0.10 $ & $10.40$ & 8691 & 8553 & $0.35$ & & & \\
& & $0.40-0.55$ & $ +0.75 \pm 0.00 $ & $ 0.39 \pm 0.01 $ & $ 0.12 $ & $10.40$ & 10677 & 10436 & $0.46$ & & & \\
& & $0.55-0.70$ & $ +0.76 \pm 0.00 $ & $ 0.30 \pm 0.01 $ & $ 0.14 $ & $10.40$ & 10781 & 10511 & $0.65$ & & & \\
& & $0.70-0.85$ & $ +0.73 \pm 0.00 $ & $ 0.35 \pm 0.01 $ & $ 0.09 $ & $10.65$ & 10493 & 10351 & $0.77$ & & & \\
%%%%%%%%%%%%%%
\hline
%%%%%%%%%%%%%%%%%%%%%%%%%%%%
\multicolumn{13}{c}{$5000$\AA} \\
\hline
\multirow[c]{10}{*}{SFG} & \multirow[c]{5}{*}{Bulge} & $0.10-0.25$ & $ +0.58 \pm 0.01 $ & $ 0.22 \pm 0.02 $ & $ 0.29 $ & $9.50$ & 6837 & 3209 & $0.21$ & \multirow[c]{5}{*}{$4.58 \pm 0.29$} & \multirow[c]{5}{*}{$-1.07 \pm 0.15$} & \multirow[c]{5}{*}{$0.016$} \\
& & $0.25-0.40$ & $ +0.52 \pm 0.01 $ & $ 0.19 \pm 0.01 $ & $ 0.27 $ & $9.50$ & 20454 & 10243 & $0.32$ & & & \\
& & $0.40-0.55$ & $ +0.49 \pm 0.00 $ & $ 0.16 \pm 0.01 $ & $ 0.25 $ & $9.50$ & 34984 & 18234 & $0.45$ & & & \\
& & $0.55-0.70$ & $ +0.43 \pm 0.00 $ & $ 0.11 \pm 0.01 $ & $ 0.26 $ & $10.00$ & 23263 & 12319 & $0.64$ & & & \\
& & $0.70-0.85$ & $ +0.40 \pm 0.00 $ & $ 0.08 \pm 0.01 $ & $ 0.24 $ & $10.00$ & 23208 & 11345 & $0.76$ & & & \\
\cline{2-13}
& \multirow[c]{5}{*}{Disk} & $0.10-0.25$ & $ +0.89 \pm 0.01 $ & $ 0.21 \pm 0.01 $ & $ 0.22 $ & $9.50$ & 6837 & 6617 & $0.21$ & \multirow[c]{5}{*}{$8.35 \pm 0.60$} & \multirow[c]{5}{*}{$-0.57 \pm 0.18$} & \multirow[c]{5}{*}{$0.023$} \\
& & $0.25-0.40$ & $ +0.84 \pm 0.00 $ & $ 0.21 \pm 0.00 $ & $ 0.19 $ & $9.50$ & 20454 & 19841 & $0.32$ & & & \\
& & $0.40-0.55$ & $ +0.81 \pm 0.00 $ & $ 0.18 \pm 0.00 $ & $ 0.17 $ & $9.50$ & 34984 & 33746 & $0.45$ & & & \\
& & $0.55-0.70$ & $ +0.80 \pm 0.00 $ & $ 0.20 \pm 0.00 $ & $ 0.16 $ & $10.00$ & 23263 & 22552 & $0.64$ & & & \\
& & $0.70-0.85$ & $ +0.79 \pm 0.00 $ & $ 0.19 \pm 0.00 $ & $ 0.16 $ & $10.00$ & 23208 & 22462 & $0.76$ & & & \\
%%%%%%%%%%%%%%
\hline
%%%%%%%%%%%%%%
\multirow[c]{10}{*}{QG} & \multirow[c]{5}{*}{Bulge} & $0.10-0.25$ & $ +0.31 \pm 0.01 $ & $ 0.61 \pm 0.04 $ & $ 0.27 $ & $10.40$ & 1581 & 1283 & $0.18$ & \multirow[c]{5}{*}{$2.40 \pm 0.32$} & \multirow[c]{5}{*}{$-1.39 \pm 0.32$} & \multirow[c]{5}{*}{$0.046$} \\
& & $0.25-0.40$ & $ +0.16 \pm 0.00 $ & $ 0.75 \pm 0.01 $ & $ 0.25 $ & $10.40$ & 8818 & 8102 & $0.36$ & & & \\
& & $0.40-0.55$ & $ +0.13 \pm 0.00 $ & $ 0.73 \pm 0.01 $ & $ 0.24 $ & $10.40$ & 11230 & 10285 & $0.46$ & & & \\
& & $0.55-0.70$ & $ +0.10 \pm 0.00 $ & $ 0.59 \pm 0.01 $ & $ 0.24 $ & $10.40$ & 11269 & 10247 & $0.65$ & & & \\
& & $0.70-0.85$ & $ +0.04 \pm 0.01 $ & $ 0.68 \pm 0.01 $ & $ 0.21 $ & $10.65$ & 11266 & 10522 & $0.77$ & & & \\
\cline{2-13}
& \multirow[c]{5}{*}{Disk} & $0.10-0.25$ & $ +0.79 \pm 0.00 $ & $ 0.42 \pm 0.03 $ & $ 0.17 $ & $10.40$ & 1581 & 1392 & $0.19$ & \multirow[c]{5}{*}{$6.49 \pm 0.45$} & \multirow[c]{5}{*}{$-0.44 \pm 0.17$} & \multirow[c]{5}{*}{$0.022$} \\
& & $0.25-0.40$ & $ +0.74 \pm 0.00 $ & $ 0.53 \pm 0.01 $ & $ 0.16 $ & $10.40$ & 8818 & 7101 & $0.35$ & & & \\
& & $0.40-0.55$ & $ +0.73 \pm 0.00 $ & $ 0.54 \pm 0.01 $ & $ 0.17 $ & $10.40$ & 11230 & 9293 & $0.47$ & & & \\
& & $0.55-0.70$ & $ +0.72 \pm 0.00 $ & $ 0.44 \pm 0.01 $ & $ 0.18 $ & $10.40$ & 11269 & 9608 & $0.65$ & & & \\
& & $0.70-0.85$ & $ +0.71 \pm 0.00 $ & $ 0.48 \pm 0.01 $ & $ 0.17 $ & $10.65$ & 11266 & 9534 & $0.78$ & & & \\
\enddata
\tablecomments{The column $\log M_l$ refers to the mass completeness cut in $\log M$. $N_t$ refers to the total number of galaxies in the mass-complete sample with successful SE++ fits in a given redshift bin, while $N_s$ is the number of galaxies used for the SMR fits ($B/T\geq0.2$ for bulges and $B/T\leq0.8$ for disks). The uncertainties below $0.005$ are simply shown as 0.00. The uncertainties in $z_{med}$ (median $z$) are all below $0.005$. The intrinsic scatter $\sigma_{\log R_e}$ is quoted as the square root of the posterior median of the variance and is reported without an uncertainty. $R_e^0$, $\beta$ and $\sigma_{\rm int}$ describe the size evolution (Eq.~\ref{eq:size-evolve}) fitted across all five redshift bins, and are therefore common to the five rows they span.}
\end{deluxetable*}

%%%%%%%%%%%%%

The SMR is well established for star-forming and quiescent galaxies \citep[e.g.,][]{shenSizeDistributionGalaxies2003, williamsEvolvingRelationsSize2010, vanderwel3DHST+CANDELSEvolutionGalaxy2014, mowlaCOSMOSDASHEvolutionGalaxy2019, kawinwanichakijHyperSuprimeCamSubaru2021, georgeTwoRestframeWavelength2024, georgeEffectsEnvironmentSize2025} and has now also been measured for their bulges and disks \citep[e.g.,][]{bruceDecomposedBulgeDisc2014, langeGalaxyMassAssembly2016, sofueRotationCurveDecomposition2016, dimauroStructuralPropertiesClassical2019, hashemizadehEvolutionStellarMasssize2022, honSizemassOtherStructural2023, nedkovaBulge+discDecompositionHFF2024, cookDeepExtragalacticVIsible2025}. Here, leveraging a statistically large and homogeneous sample over $0.1<z<0.85$, we extend these studies by providing a unified, multi-wavelength analysis of bulge and disk SMRs.

We describe the SMR as
\begin{equation}
    \log R_e = \log R_0 + \alpha \log \left(\frac{M}{M_0}\right),
    \label{eq:smr}
\end{equation}
where $\alpha$ is the slope and $R_0$ is the characteristic size at a fiducial stellar mass $M_0$. We denote by $\sigma_{\log R_e}$ the intrinsic scatter of $\log R_e$ about this relation. 

We construct the SMR from the effective radius ($R_e$) of each component and the total stellar mass ($M$) of the galaxy, and, as in our previous works, we adopt $M_0=5\times 10^{10}$~M$_\odot$. We use the total mass rather than component masses because the IR data that constrain the masses have up to three times coarser resolution than the CLAUDS+HSC imaging, and because structural parameters vary with wavelength (Section~\ref{sec:two-wave-BD}). Hence, we avoid assigning the optical decomposition to the unresolved IR components of the spectral energy distribution (SED) fitting, and we compare the components of galaxies with similar stellar mass. Since the slope of the QG SMR changes at a pivot mass of $\log M\sim10.4$, our sample consists exclusively of QGs above that mass (Section~\ref{sec:mass-complete}).

Following \PaperII{}, we model the SMR by fitting a linear relation (Eq.~\ref{eq:smr}) using the Bayesian regression tool \textsc{Linmix}\footnote{\url{https://linmix.readthedocs.io/en/latest/src/linmix.html}} \citep{kellyAspectsMeasurementError2007}. This package employs a Markov Chain Monte Carlo approach to estimate the posterior distributions of the best-fitting parameters $R_0$, $\alpha$ and $\sigma_{\log R_e}$. Two properties of \textsc{Linmix} matter here. First, it accounts for measurement uncertainties in both stellar mass and effective radius during the fitting process. Second, it carries an explicit intrinsic-scatter term as a free parameter. Furthermore, three choices specify the fit. The independent variable is $\log M - \log M_0$, which places $\log R_0$ at the fiducial mass. The per-galaxy size uncertainties of Appendix~\ref{app:uncertainty} are supplied in dex. We approximate the distribution of the independent variable with a mixture of $K=4$ Gaussian components, which allows the fit to accommodate the non-Gaussian mass distributions of our samples, and we run four chains per fit.

Figure~\ref{fig:bd-smr} and Table~\ref{tab:fitresults} present the best-fit SMRs of the bulge and disk components of SFGs and QGs. In both populations and at both rest-frame wavelengths, bulges are consistently more compact than their companion disks. At the fiducial mass, the disk-to-bulge size ratio spans $2.0-2.7$ for SFGs and $3.0-4.6$ for QGs across our redshift bins, and it is comparable at the two wavelengths. Moreover, the SMRs of both components shift between redshift bins, a clear sign of their evolution as the Universe ages. The rest-optical QG panels also show a sparse cloud of disks at implausibly large radii, a failure mode of the decomposition in strongly bulge-dominated galaxies that we quantify in Section~\ref{sec:caveats}.

Regardless of the wavelength, the sizes of bulges and disks are larger for SFGs than for QGs, and the contrast between the two populations is carried almost entirely by the bulges. At $5000$\AA, the bulges of $5\times10^{10}$~M$_\odot$ SFGs are $87-130\%$ larger than those of QGs with the same fiducial mass across our redshift bins, while their disks are only $20-26\%$ larger. At $3000$\AA\ the corresponding ranges are $78-138\%$ and $22-35\%$. \citet{langBulgeGrowthQuenching2014} also report that the bulges and disks in $\log M\sim10.5$ SFGs are more extended than those in similar QGs, although this offset is a factor of $\sim1.5$ in a much broader redshift interval ($0.5<z<2.5$).

\begin{figure*}
    \centering
    \includegraphics[width=0.49\linewidth]{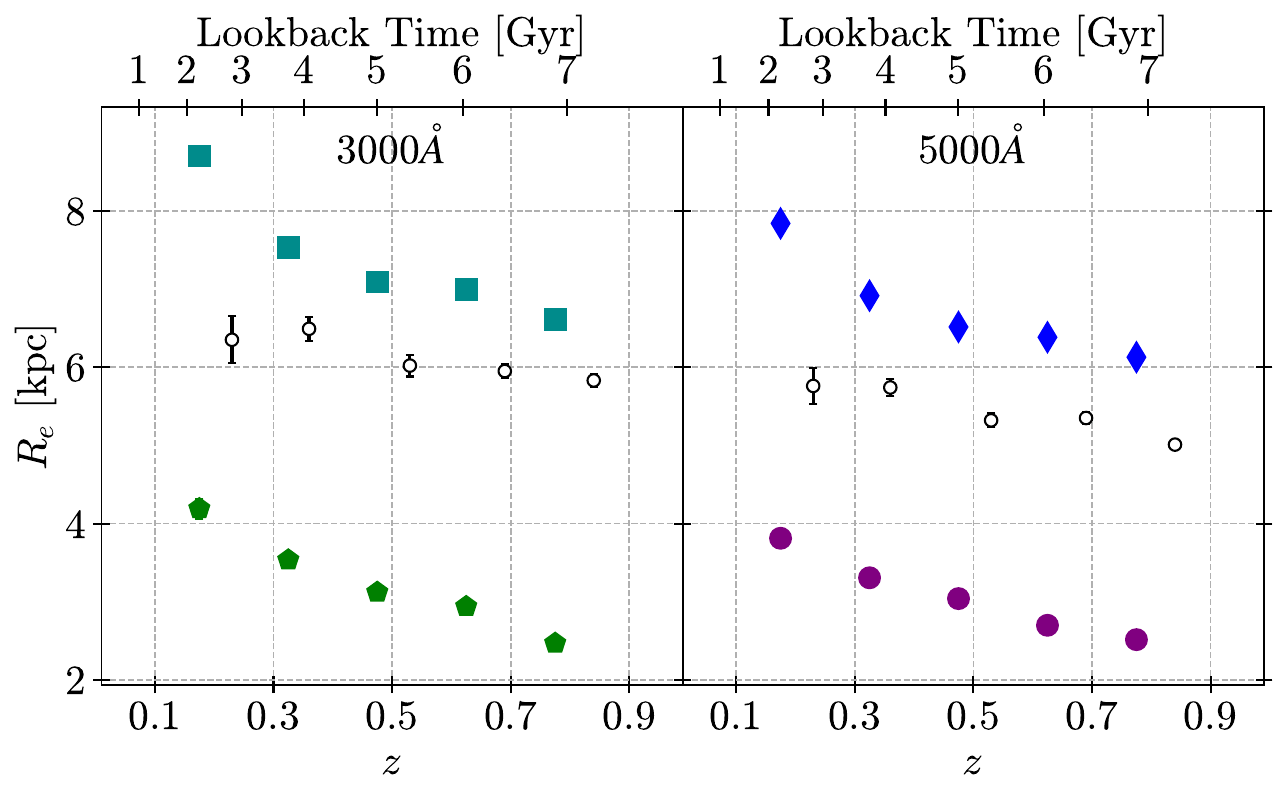}
    \includegraphics[width=0.49\linewidth]{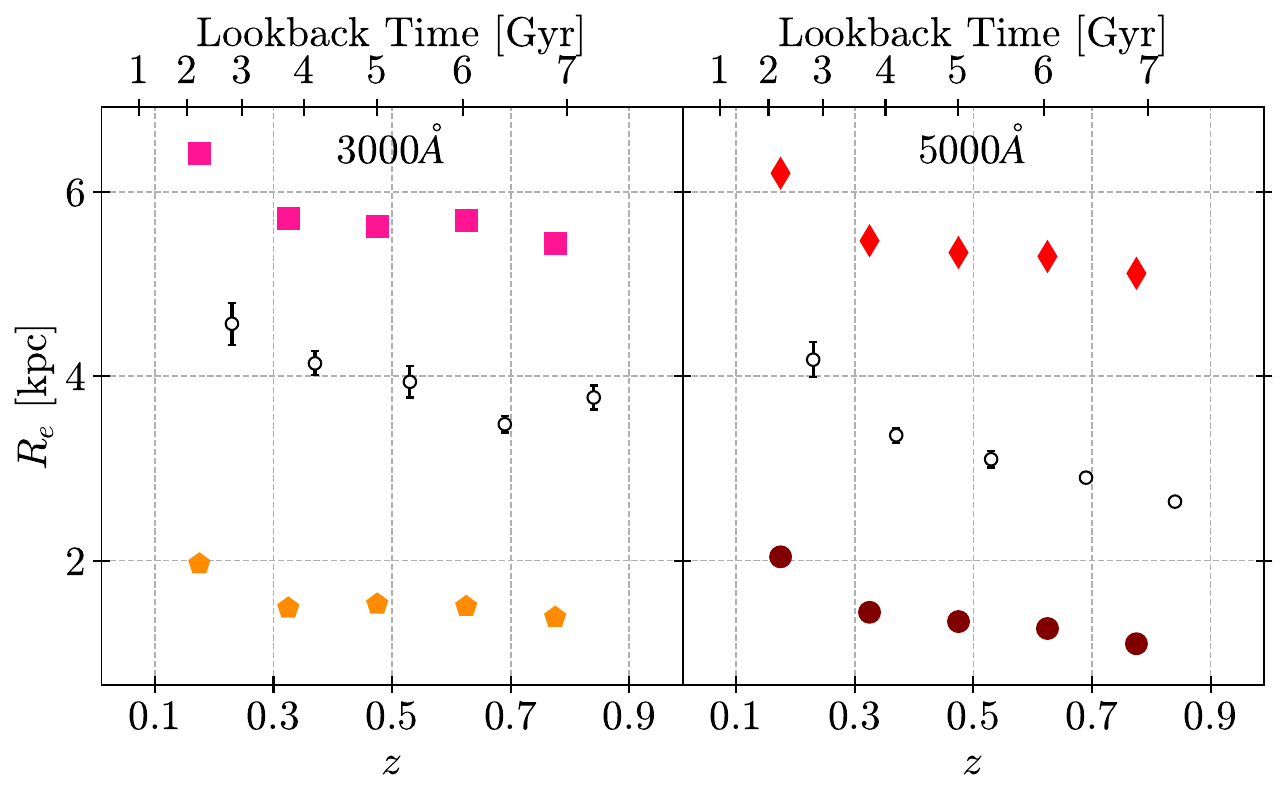}
    \includegraphics[width=0.49\linewidth]{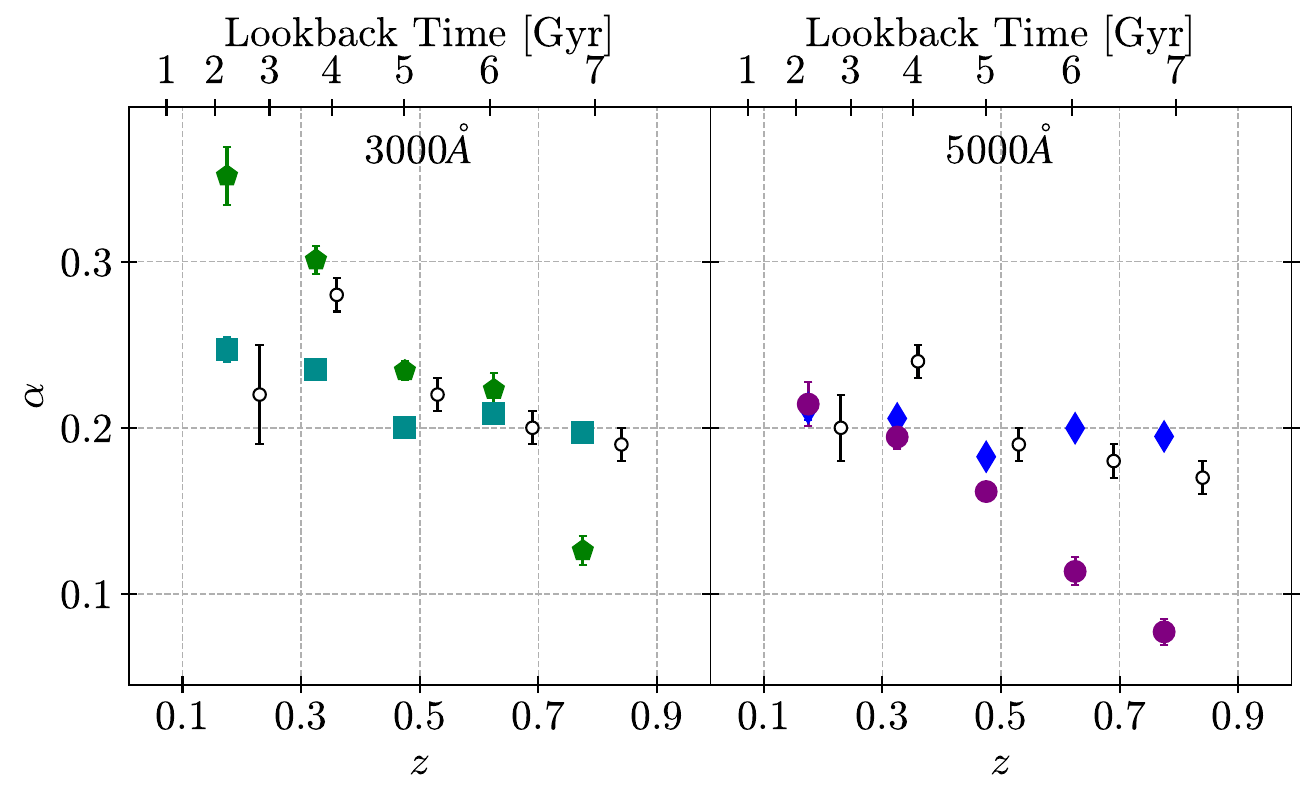}
    \includegraphics[width=0.49\linewidth]{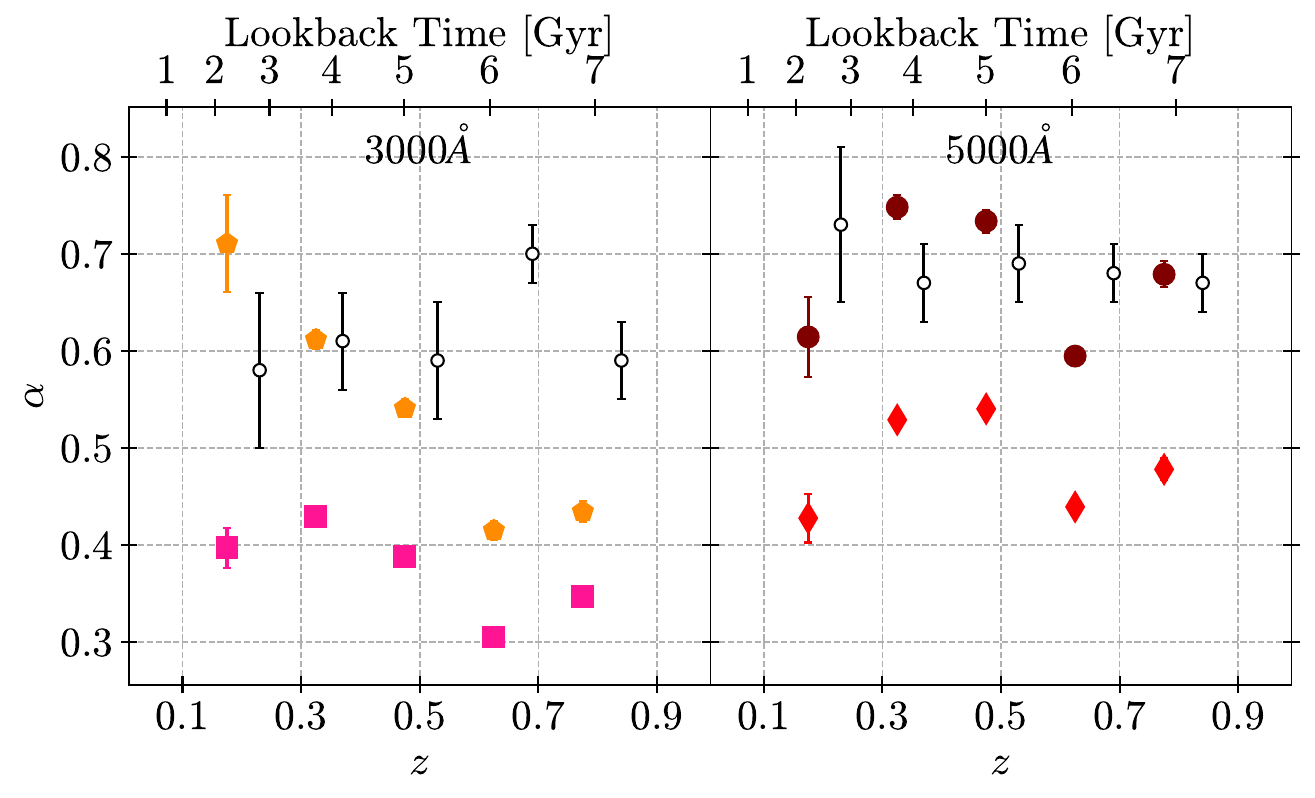}
    \includegraphics[width=0.49\linewidth]{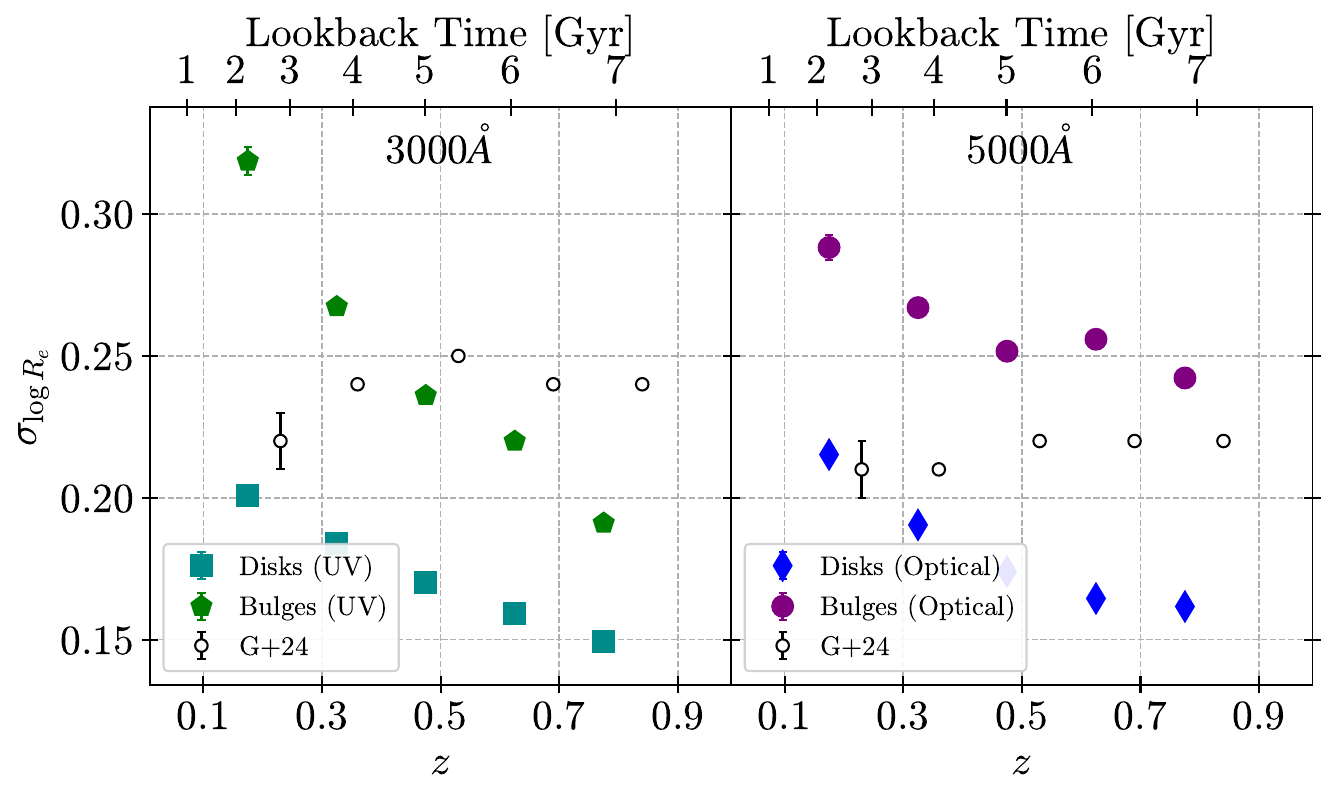}
    \includegraphics[width=0.49\linewidth]{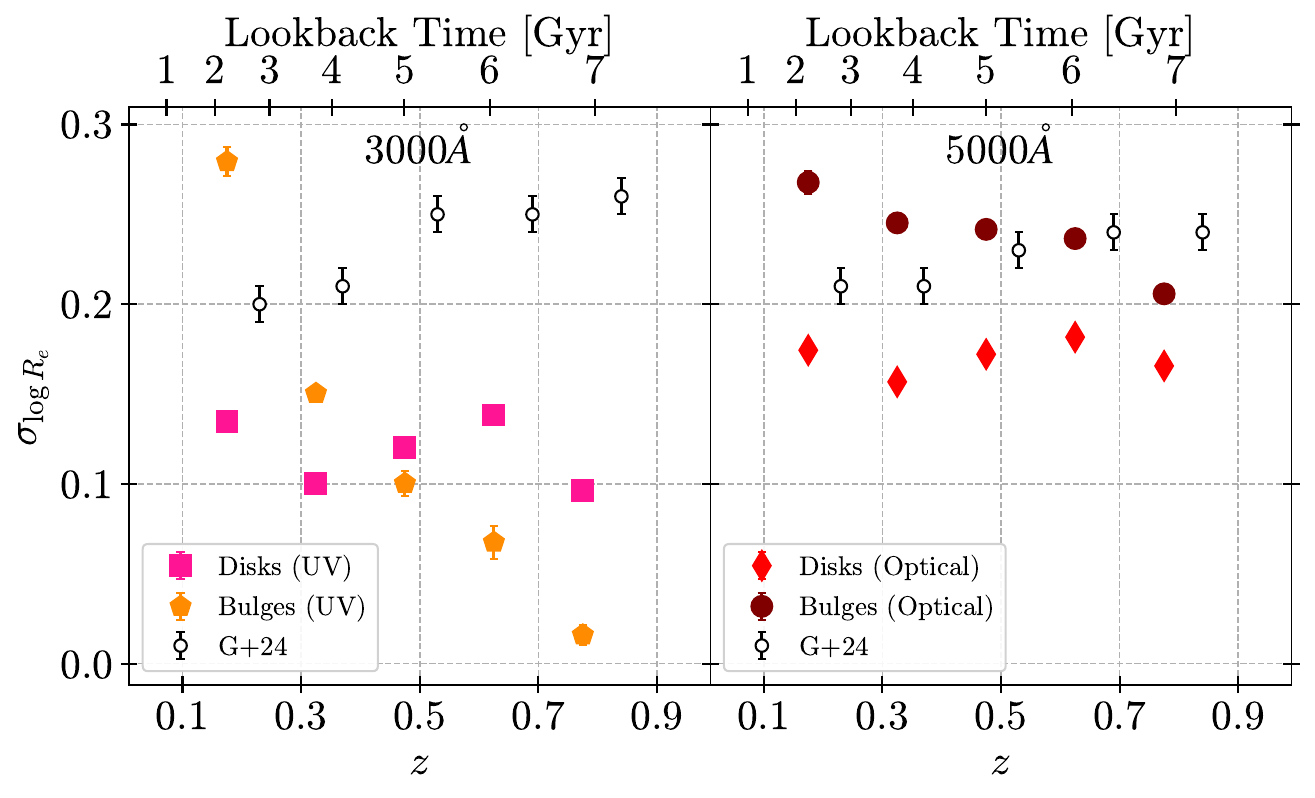}
    \caption{Redshift evolution of the best-fit SMR parameters for SFGs (left) and QGs (right). We plot the results in rest-UV and rest-optical for SFGs and QGs in separate sub-panels. Within each sub-panel, we show the SMR parameters for bulge and disk components separately. We also show the global SMR parameters based on the single S\'ersic profile fitting from \citet[][G+24]{georgeTwoRestframeWavelength2024} as open circles. Top row: Evolution of the SMR zero points ($\log R_0$). Middle row: Evolution of the SMR slopes ($\alpha=\dd\log R_e / \dd \log M$). Bottom row: Evolution of the intrinsic scatter in the SMR ($\sigma_{\log R_e}$).}
    \label{fig:smr-evol}
\end{figure*}

Figure~\ref{fig:smr-evol} tracks the component SMR parameters with redshift and compares them with single-S\'ersic fits (open circles; \PaperI{}). The zero points of the disks exceed the single-S\'ersic zero points (top row), whereas bulges are much more compact than their host galaxies, in line with the compact bulges of \citet{costantinDualityOriginBulges2021}. For SFGs, the global size lies within $20-35\%$ of the disk size, and the offset between them increases with cosmic time. For QGs, the global size lies between the two components in every bin, larger than the bulges by a factor of $2-2.5$ and smaller than the disks by a factor of $1.5-1.9$. The top row also shows clear evidence for evolution in the zero point of the SMR. Both bulges and disks grow over cosmic time, and bulges grow faster. We quantify the pace of that evolution in Section~\ref{sec:size-evolve}.

Two properties of the fitted SMR slopes require caution before any comparison with the literature. First, the component relations are not perfect power laws over the full mass range, and the fitted slope therefore depends on the mass range it is fitted over. For example, refitting the SFG disk relation at rest-frame $5000$\AA\ in our highest redshift bin above mass limits of $\log M>9.5$, $10.0$ and $10.6$ yields slopes of $0.14$, $0.19$ and $0.28$, respectively\footnote{The $\log M>10.0$ fit is the Table~\ref{tab:fitresults} configuration. The other two are re-runs of it with only the mass limit changed. The $\log M>9.5$ fit deliberately extends below the completeness limit of this bin in order to show the size of the effect, and it is not used anywhere else in this work.}. Comparisons of SMR slopes between samples with different mass limits (including comparisons with the single-S\'ersic slopes of \PaperI{}, whose completeness limits differ from ours) thus confound genuine slope differences with mass-dependent SMR curvature, and we do not interpret them further. 

Second, the SFG bulge relation at $z>0.55$ is not well described by a single power law. The running medians of the bulge sizes are  relatively flat and turn upward only at the massive end. In an SFG, the bulge is the faintest component we fit, and at every redshift we probe, a large fraction of the SFG bulges carries too little of the light to pass the $B/T$ threshold and never enter the relation (Section~\ref{sec:caveats}). Above $z=0.55$ the mass-completeness limit also rises, which narrows the fitted mass range and leaves the depleted sample with too little leverage to constrain a slope. Hence, we do not attach physical meaning to the SFG bulge slope values at $z>0.55$, and we treat the corresponding zero points (which are measured at a fiducial mass inside the fitted range) as the robust quantity.

Within these limits, the SMR slopes are steeper for QGs than for SFGs at both wavelengths (middle row of Figure~\ref{fig:smr-evol}). They are close to the slopes of \citet{dimauroStructuralPropertiesClassical2019} for SFG disks and QG bulges and to those of \citet{nedkovaBulge+discDecompositionHFF2024} for SFG disks, whereas the latter report steeper QG bulge and shallower QG disk slopes than we find. However, both works adopt the component mass rather than the total mass in the SMR analysis.

A slope trend we consider robust is that the bulge relations flatten toward higher redshift. Over the range where the SFG bulge relation is well described by a power law ($0.1<z<0.55$, at a fixed mass limit), the SFG bulge slope falls from $0.35$ to $0.24$ ($3000$\AA) and from $0.22$ to $0.16$ ($5000$\AA). Similarly, at the fixed QG mass limit ($0.1<z<0.7$), the QG bulge slope at $3000$\AA\ falls from $0.71$ to $0.41$. In contrast, the QG bulge slope at $5000$\AA\ and the disk slopes of both populations show no comparably monotonic trend.

The bottom row of Figure~\ref{fig:smr-evol} shows the intrinsic scatter $\sigma_{\log R_e}$ (Table~\ref{tab:fitresults}). A small $\sigma_{\log R_e}$ would indicate a tight correlation between component size and galaxy stellar mass. However, if the supplied per-galaxy errors are overestimated, $\sigma_{\log R_e}$ is biased low. The smallest values, especially at high redshift, should therefore not be read as evidence that the component relations are intrinsically tighter than the global ones. Within this caveat, two qualitative patterns persist. First, disk sizes correlate with stellar mass more tightly than bulge sizes, except for QGs in the rest-UV at $z>0.4$. Second, the scatter of the SFG components decreases with redshift.

In summary, our multi-wavelength analysis demonstrates that bulges and disks of SFGs and QGs follow distinct scaling relations that vary in slope, scatter, and wavelength-dependence. These systematic differences suggest that the internal components of both SFGs and QGs have been shaped by different physical assembly processes since $z\sim 0.85$. By establishing these robust relations at each epoch, we can now isolate the redshift evolution of component sizes at a fixed galaxy stellar mass to explore the physical mechanisms driving their growth.

\begin{figure*}
    \centering
    \includegraphics[width=0.9\linewidth]{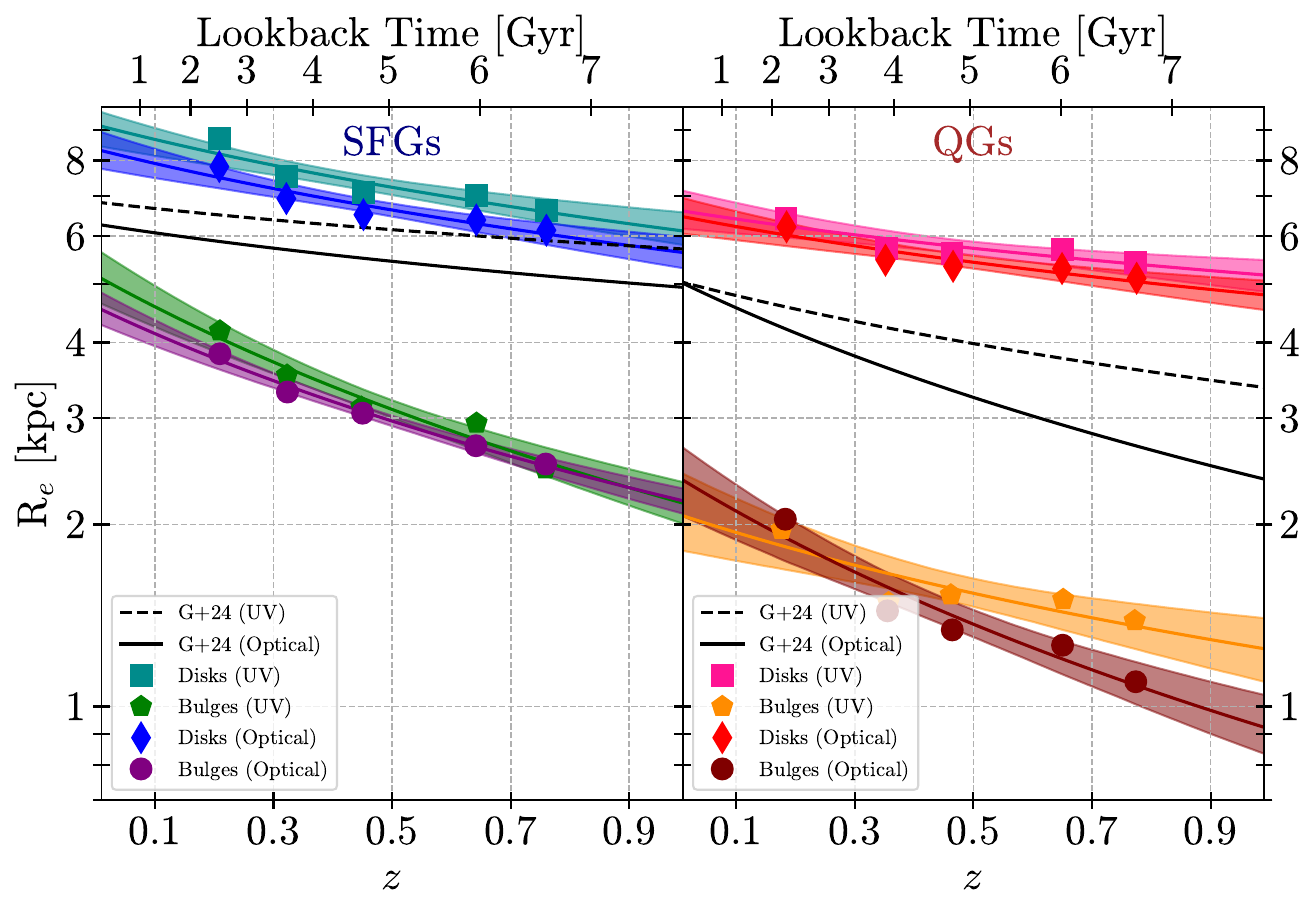}
    \caption{Left: Redshift evolution of characteristic sizes of SFG bulges and disks in the rest-frame UV (3000\AA) and optical (5000\AA) wavelengths. The global size evolution curves from \citet[][G+24]{georgeTwoRestframeWavelength2024} based on single S\'ersic profile fitting are shown in black.
    Right: Redshift evolution of characteristic sizes of QG bulges and disks in two rest-frame wavelengths. The shaded bands are drawn from the posterior samples of the fit to Eq.~\ref{eq:size-evolve}, because $R_e^0$ and $\beta$ are strongly anti-correlated and propagating their marginal uncertainties independently would misrepresent both the width and the shape of the allowed region.}
    \label{fig:size-evolve}
\end{figure*}

%%%%%%%%%%%%%%%%%%%#######+++#######%%%%%%%%%%%%%%%%%%%

\section{Size Evolution of Bulges and Disks} \label{sec:size-evolve}

We track the characteristic sizes of bulges and disks at a fiducial stellar mass of $5 \times 10^{10}$~M$_\odot$, derived from their respective SMRs, and model their redshift evolution at both rest-frame wavelengths ($3000$\AA\ and $5000$\AA) with a power law,
\begin{equation}\label{eq:size-evolve}
    R_e = R_e^{0} (1+z)^{\beta},
\end{equation}
where $R_e^{0}$ is the characteristic size of a structural component of galaxies at $z=0$, and $\beta$ is the evolution index, which we refer to hereafter as the growth rate. This parameterization is standard in the literature \citep[e.g.,][]{vanderwel3DHST+CANDELSEvolutionGalaxy2014, mowlaCOSMOSDASHEvolutionGalaxy2019, yuCOSMOSWebGalaxySize2026}. 

We fit Equation~\ref{eq:size-evolve} in logarithmic space using nested sampling \citep{speagleDYNESTYDynamicNested2020}, with an intrinsic-scatter term $\sigma_{\rm int}$ added in quadrature to the measurement errors. Each of the five data points is the SMR zero point $\log R_0$ of that redshift bin with its \textsc{Linmix} uncertainty, paired with the median redshift of the galaxies in that bin. 
We provide the best-fit parameters in Table~\ref{tab:fitresults} and display the main results in Figure~\ref{fig:size-evolve}. The five zero points of each set follow a power law in $(1+z)$ within their uncertainties, as their small intrinsic scatter indicates ($\sigma_{\rm int}=0.016-0.048$~dex, Table~\ref{tab:fitresults}).

The central result of this analysis is that the bulges of both populations grow substantially faster than their disks, roughly twice as fast for SFGs, and up to three times as fast for QGs in the rest-optical. For SFGs, the bulge growth rates are $\beta=-1.26\pm0.24$ ($3000$\AA) and $-1.07\pm0.15$ ($5000$\AA), against disk growth rates of $-0.59\pm0.17$ and $-0.57\pm0.18$. The bulge--disk $\beta$-contrast is significant at the $2.3\sigma$ ($2.2\sigma$) level in the UV (optical). Evaluated from the fitted power laws between $z=0.85$ and $z=0.1$, this corresponds to bulge growth of $93\%$ ($74\%$) against disk growth of $36\%$ ($35\%$). For QGs, the rest-optical contrast is stronger still, with the bulges evolving at $\beta=-1.39\pm0.32$ against $-0.44\pm0.17$ for the disks ($2.6\sigma$). In fact, QG bulge growth in the optical is the fastest rate we measure for any component, a doubling of the characteristic size over the sampled interval. In the rest-UV, the QG bulge and disk growth rates ($-0.75\pm0.36$ and $-0.36\pm0.18$) show the same ordering but are statistically indistinguishable ($1.0\sigma$). Furthermore, every component individually shows size growth at the $\ge2\sigma$ level, with the weakest case is the QG disks in the rest-UV at $2.0\sigma$.

The faster bulge growth is consistent with space-based imaging at higher resolution over a far smaller area: in CANDELS, the bulges of $\log M>11$ galaxies at $1<z<3$ are a factor of $3.09\pm0.20$ smaller than their local counterparts, whereas their disks are only a factor of $1.77\pm0.10$ smaller \citep{bruceDecomposedBulgeDisc2014}. A volume-limited sample over $0<z<1$ drawn from DEVILS and HST-COSMOS, closer to our redshift range but over a smaller area, fits the same $(1+z)^{\beta}$ parameterization to bulge and disk components and obtains $\beta=-1.51\pm0.22$ for bulges against $-0.37\pm0.05$ for disks in the $10\leq\log M<11$ component-mass bin, a bulge-to-disk contrast of the same sign and comparable magnitude to ours \citep{hashemizadehEvolutionStellarMasssize2022}. A decomposition of CANDELS and HFF imaging with GALFITM over $0.2\leq z\leq1.5$ instead finds that the SMR normalization of disks rises by $0.17$~dex between $1.0<z\leq1.5$ and $0.2\leq z\leq0.5$, while that of bulges rises by only $0.03$~dex \citep{nedkovaBulge+discDecompositionHFF2024}. That comparison is the least direct of the three, because their relations are anchored on component stellar masses from a mass-to-light--colour calibration rather than on the global masses we use, and their bulge sample is dominated by QGs.

The wavelength dependence of the observed growth rates is however weaker than the component dependence, and for most components it is not significant. The SFG disk, QG disk and SFG bulge growth rates agree between the two wavelengths within $0.1-0.7\sigma$. The one suggestive exception is the case of QG bulges, where the optical evolution curve is steeper than the UV curve by $\Delta\beta=0.64\pm0.49$ ($1.3\sigma$). Although not formally significant on its own, this faster growth in the longer wavelength is consistent with the global QG size trends of \PaperI{} and \PaperII{}, and it is also corroborated by the independent single-S\'ersic measurements of \citet{pizzardoStructuralEvolutionQuiescent2026}.

Comparison with the single-S\'ersic measurements of \PaperI{} places these numbers in context. For QGs at $5000$\AA, the global growth rate of \PaperI{}, $\beta=-1.10\pm0.26$, is indistinguishable from our QG bulge growth rate ($0.7\sigma$) and steeper than our QG disk growth rate ($2.1\sigma$). Hence, to the precision available, the global rest-optical size evolution of QGs tracks that of their bulges. For SFGs at $5000$\AA, the global growth rate of \PaperI{}, $\beta=-0.35\pm0.14$, is shallower than both of our component rates. This difference is not a contradiction. We return to this point in Section~\ref{sec:sfgs}.

The same comparison at $3000$\AA\ is consistent but less decisive, because our rest-UV component growth rates carry larger uncertainties. For SFGs, the \PaperI{} global growth rate, $\beta=-0.26\pm0.13$, is again shallower than both component rates, by $3.6\sigma$ for the bulge and $1.5\sigma$ for the disk. For QGs, in contrast, the global growth rate of $-0.59\pm0.28$ lies between our bulge and disk values and is consistent with each ($0.3\sigma$ and $0.7\sigma$). Hence, the statement that the global QG size evolution traces that of the bulges rests on the rest-optical measurement, with the rest-UV consistent with it.

We caution that the samples behind these comparisons are not identical. The galaxies contributing to the global curves (black) and the component curves (colored) in Figure~\ref{fig:size-evolve} differ in their selection criteria, survey area and fitting methodology. Additionally, the bulge and disk sub-samples differ from one another through the $B/T$ cuts (Section~\ref{sec:two-wave-BD} and Table~\ref{table:data_selection_summary}). Consequently, the global size evolution is not a simple superposition of the bulge and disk tracks, particularly for SFGs, where only $41-51\%$ of the galaxies host a bulge with $B/T\geq0.2$ whereas $97-99\%$ contribute a significant disk (Table~\ref{table:data_selection_summary}).

As an independent end-to-end cross-check, in Appendix~\ref{app:r50} we collapse each fitted bulge+disk model into a global half-light radius, $R_{50}$, which unlike either component radius is directly comparable to a single-S\'ersic effective radius, and we fit its evolution in the redshift bins of \PaperI{}. All four growth rates $\beta$ agree with \PaperI{} within the errors, and the normalizations agree to within $7\%$, despite the different fitting codes and methodology. However, this comparison uses the uncorrected fits and therefore validates the decomposition itself, not the size calibration.

%%%%%%%%%%%%%%%%%%%#######+++#######%%%%%%%%%%%%%%%%%%%

\section{Drivers of Bulge and Disk Size Evolution} \label{sec:discussion} \label{sec:drivers}

\begin{figure*}
    \centering
    \includegraphics[width=0.9\linewidth]{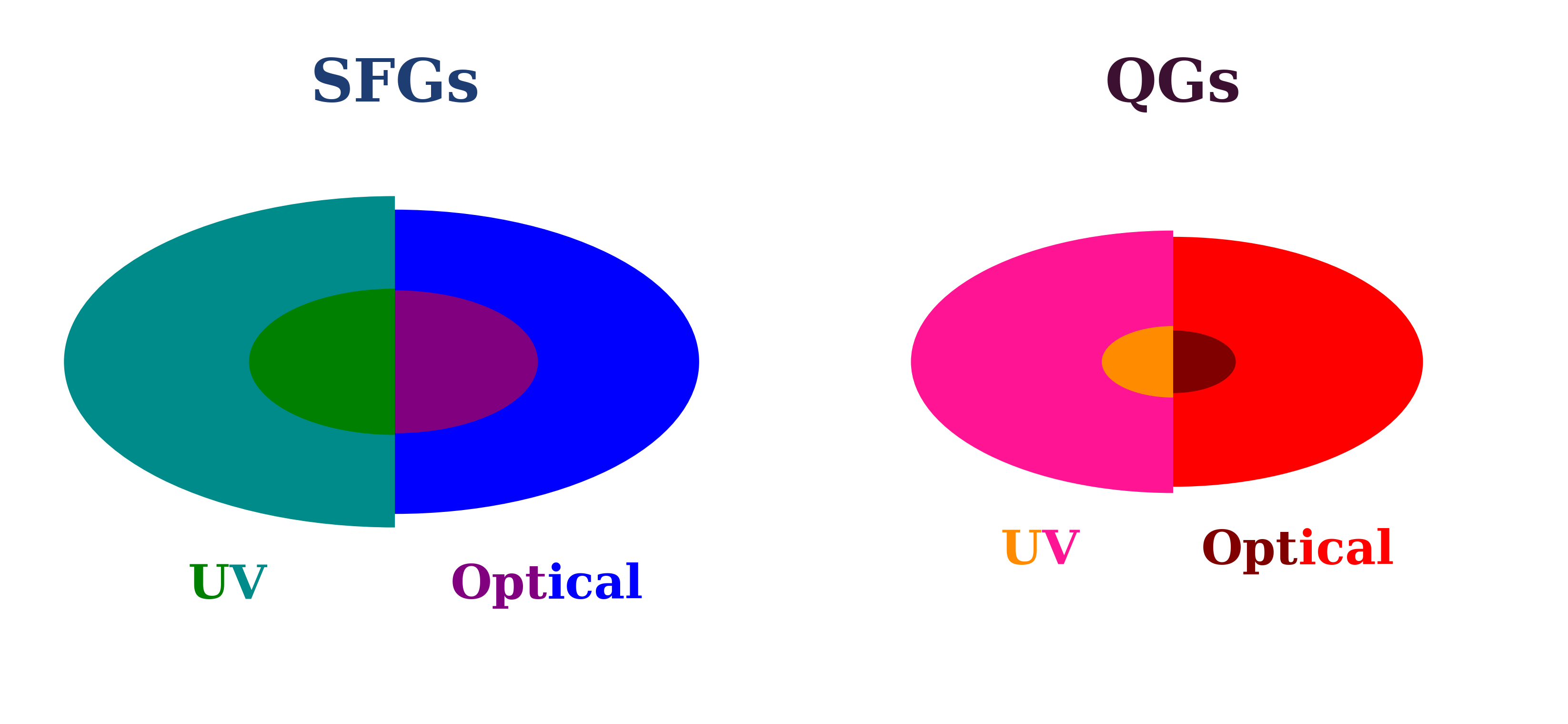}
    \caption{A schematic diagram of an average SFG (left) and QG (right) with a fiducial stellar mass $\log M \sim 10.7$ at $z \sim 0.5$. The left half of each galaxy shows the bulge and the disk measured in the rest-UV and the right half those measured in the rest-optical. All radii are drawn to scale as the characteristic sizes of Table~\ref{tab:fitresults} in the $0.40<z<0.55$ bin. Disks are more extended in the rest-UV than in the rest-optical in both populations. SFG bulge sizes are comparable between the two wavelengths at this epoch, whereas QG bulges are moderately larger in the UV (an ordering that reverses at $z\lesssim0.25$). Both bulges and disks are smaller in QGs than in SFGs, and the difference between the two populations is carried mainly by their bulges. A constant axis ratio ($q$) is adopted for both galaxy types for illustrative purposes.}
    \label{fig:sfg}
\end{figure*}

Figure~\ref{fig:sfg} summarizes our measurements as a schematic of an average two-component SFG (left) and QG (right) with a fiducial stellar mass $\log M \sim 10.7$ at $z \sim 0.5$. The disks of both populations are somewhat more extended in the rest-UV than in the rest-optical. SFG bulge sizes are comparable between the two wavelengths at this epoch, whereas QG bulges are moderately larger in the UV. Moreover, the size difference between bulges and disks is more pronounced in QGs than in SFGs, and the difference between the two populations is carried mainly by their bulges (Section~\ref{sec:smr}). These component-dependent sizes, together with the differences in their redshift evolution (Section~\ref{sec:size-evolve}), point to distinct physical processes governing the growth of bulges and disks, which we now examine separately for the two populations.

%%%%%%%%%%%####+####%%%%%%%%%%%

\subsection{Star-forming Galaxies} \label{sec:sfgs}

The component sizes of a fiducial-mass SFG (Figure~\ref{fig:sfg}) and the trends observed in the evolution of structural parameters (the left panel of Figure~\ref{fig:size-evolve}) support the evolutionary scenario proposed in \PaperI{}. There, we concluded that the observed global size evolution of the SFGs (from single-component S\'ersic fits at two rest-frame wavelengths) must be shaped by the growth of bulges within them. 

Bulges are centrally concentrated stellar distributions that become more prominent with decreasing redshift \citep{sachdevaMagnitudeSizeEvolution2013, langBulgeGrowthQuenching2014, sachdevaGrowthBulgesDisk2017, georgeTwoRestframeWavelength2024}. Classical bulges form through the dissipative collapse of protogalactic gas clouds \citep{eggenEvidenceMotionsOld1962} or the coalescence of giant clumps in primordial disks \citep[e.g.,][]{bournaudRapidFormationExponential2007, forsterschreiberStarFormingGalaxiesCosmic2020}, and subsequently grow through secular disk instabilities \citep{deluciaTimesEnvironmentsChannels2011} or mergers \citep{hopkinsMergersBulgeFormation2010, brooksBulgeFormationMergers2016}. Even though major mergers can form central bulges and rebuild disks around them from the surviving material \citep{barnesDynamicsInteractingGalaxies1992, barnesTransformationsGalaxiesII1996, springelFormationSpiralGalaxy2005, naabInfluenceGasStructure2006, hopkinsHowDisksSurvive2009}, they are rare since $z\sim1$ \citep{conseliceDirectMeasurementMajor2003, conseliceDirectMeasurementGalaxy2022, lopez-sanjuanGalaxyMajorMerger2009, lopez-sanjuanMinorRoleGasRich2010, lotzMajorMinorGalaxy2011, thibertEvolutionGalaxyMerger2021}, whereas minor mergers are significantly more frequent \citep{lotzMajorMinorGalaxy2011}. In a minor merger, the tidally disrupted satellite sinks toward the host center via dynamical friction \citep{walkerQuantifyingFragilityGalactic1996, steinmetzHierarchicalOriginGalaxy2002}, and the interaction heats the host disk and scatters its stars onto random, pressure-supported orbits of a bulge \citep{coxFormingBulgesGalaxy2008, hopkinsMergersBulgeFormation2010}. 

Unlike mergers, secular evolution acts more gradually. Bars and spiral arms redistribute angular momentum within the disk plane \citep{athanassoulaNatureBulgesGeneral2005, sellwoodSecularEvolutionDisk2014} and funnel gas and stars toward the center without destroying the rotational support of the disk \citep{kormendySecularEvolutionDisk2008}. The resulting pseudobulges retain disk-like kinematics and nearly exponential light profiles, which distinguishes them from the pressure-supported classical bulges built by external interactions \citep{kormendySecularEvolutionFormation2004, fisherDemographicsBulgeTypes2011, huPhotometricPropertiesClassical2024}. Both bulge types play vital roles in the structural evolution of SFGs.

Building on our earlier results from \PaperI{}, we propose two main scenarios for bulge growth in SFGs. In Scenario I, both the bulge and the disk grow concurrently as the SFG evolves. In Scenario II, the bulge alone grows, and this growth pushes the active star-forming regions farther out in the disk. We can now probe these two scenarios in more detail with the results from our multi-wavelength bulge+disk decomposition.

Our results show that SFG disks are consistently more extended in the rest-UV than in the optical, with both radii increasing over cosmic time (Figure~\ref{fig:size-evolve}). Although centrally concentrated dust could also produce the same sign of wavelength dependence in SFGs \citep{nedkovaUVCANDELSRoleDust2024, martoranoEvolutionMassDependence2026}, the larger rest-UV sizes are consistent with inside-out growth, with younger stellar populations preferentially located in the disk outskirts \citep[e.g.,][]{vulcaniGalaxyMassAssembly2014, nelsonWhereStarsForm2016}. The evolution measurements discriminate between the two scenarios from \PaperI{} directly. The disks of SFGs grow significantly ($\gtrsim3\sigma$ at both wavelengths), whereas their bulges grow roughly twice as fast. A second, independent indicator points the same way. At fixed stellar mass ($10.5<\log M<11$), the median rest-optical $B/T$ of SFGs varies only between $0.21$ and $0.24$ across our five redshift bins, with no monotonic trend. A bulge that grows in radius at roughly constant $B/T$ is the signature of the concurrent growth of Scenario I, with the bulge outpacing the disk, rather than of a bulge growing alone within a frozen disk. 

The growth rate of SFG disks agrees within $\sim1\sigma$ with the growth of SFG global sizes ($\beta\simeq-0.75$, and $-0.77$ for $10.6\leq\log M\leq10.8$) reported over wider redshift ranges by \citet{williamsEvolvingRelationsSize2010} and \citet{vanderwel3DHST+CANDELSEvolutionGalaxy2014}. \citet{buitragoStrongSizeEvolution2024} reach a similar qualitative conclusion, with an even faster growth rate for the edge radius of the stellar mass density profile of disk galaxies at $z<1$. Moreover, SFG disks grow nominally faster than the global (single S\'ersic) sizes of SFGs in both rest-frame wavelengths (by $1.0\sigma$ in the optical and $1.5\sigma$ in the UV, Section~\ref{sec:size-evolve}). The apparent deceleration of the global size growth of SFGs at $z<1$ reported in \PaperI{} is therefore not a slowing of the disks themselves. As the bulge becomes more centrally concentrated at lower redshifts, it raises the global S\'ersic index, sharpens the central light profile and anchors the global $R_{e}$ to smaller values, which partially masks the expansion of the disk in the single-S\'ersic fit.

The dark matter halos that host these galaxies provide a further benchmark. At fixed halo mass, the halo radius contracts as $R_{200c}\propto H(z)^{-2/3}$, where $R_{200c}$ is the radius within which the mean density is 200 times the critical density of the Universe \citep{moFormationGalacticDiscs1998, kravtsovSizeVirialRadiusRelation2013}. Over our redshift range, this corresponds to $\beta=-0.56$. This benchmark is approximate in two respects. Its value depends on how the halo boundary is defined, and reaches $\beta=-1.0$ for the mean matter density in place of the critical density. The relation between galaxy size and halo radius has also been calibrated only for whole galaxies near $z\sim0$ \citep{somervilleRelationshipGalaxyDark2018}. Hence, we read the halo rate as a reference point for our growth rates rather than as a test of how galaxy sizes couple to their halos. Against that reference, the disks of SFGs grow at the halo rate, whereas their bulges grow about twice as fast. The global single-S\'ersic sizes measured in \PaperI{} instead fall short of the halo rate by $1.5\sigma$ in the rest-optical and $2.3\sigma$ in the rest-UV. This shortfall therefore follows from the emerging bulge, and not from disks that lag their halos. The disk growth of SFGs is thus compatible with their halos contracting at fixed mass, whereas the bulge growth requires a separate channel.

The growth rate of SFG disks is also independent of wavelength, with no significant difference between rest-UV and the rest-optical growth rates. The data therefore do not require a gradual decline of star-formation activity in the disk outskirts over this interval, which would have manifested as slower growth in the rest-UV. Nonetheless, a decline small enough to hide within our uncertainties remains possible. Separating it would need the rest-UV and rest-optical disk growth rates measured more precisely than our present data allow. 

For SFG bulges, on the other hand, growth is nominally faster in the rest-UV than in the rest-optical, although the two growth rates are statistically consistent with each other ($0.7\sigma$). Hence, we do not claim a wavelength dependence for the bulge growth. If the UV excess is real, it would suggest an ongoing addition of UV-bright material to the non-disk light. Since we model bulges with a free S\'ersic index, the fits may include other non-disk components, such as stellar halos. Our bulge measurements may then include material accreted through minor mergers, which tends to settle in the outer regions and contributes to halo growth \citep{williamsGrowthGalaxyStellar2025}. Accreted \textit{ex-situ} stars are typically metal-poor and bluer, which makes them more prominent in the UV and may boost UV-measured sizes more than optical ones \citep{savianeLuminositymetallicityRelationDIrr2008, cooperGalacticStellarHaloes2010, hirschmannStellarAccretionOrigin2015}. Better constraints on this channel require the difference between the two growth rates to be measured more precisely, with the angular resolution to resolve bulges comparable in size to the seeing disk and the depth to recover them in the rest-UV, where our $U$-band imaging is the shallowest.  

\begin{figure}
    \centering
    \includegraphics[width=0.95\linewidth]{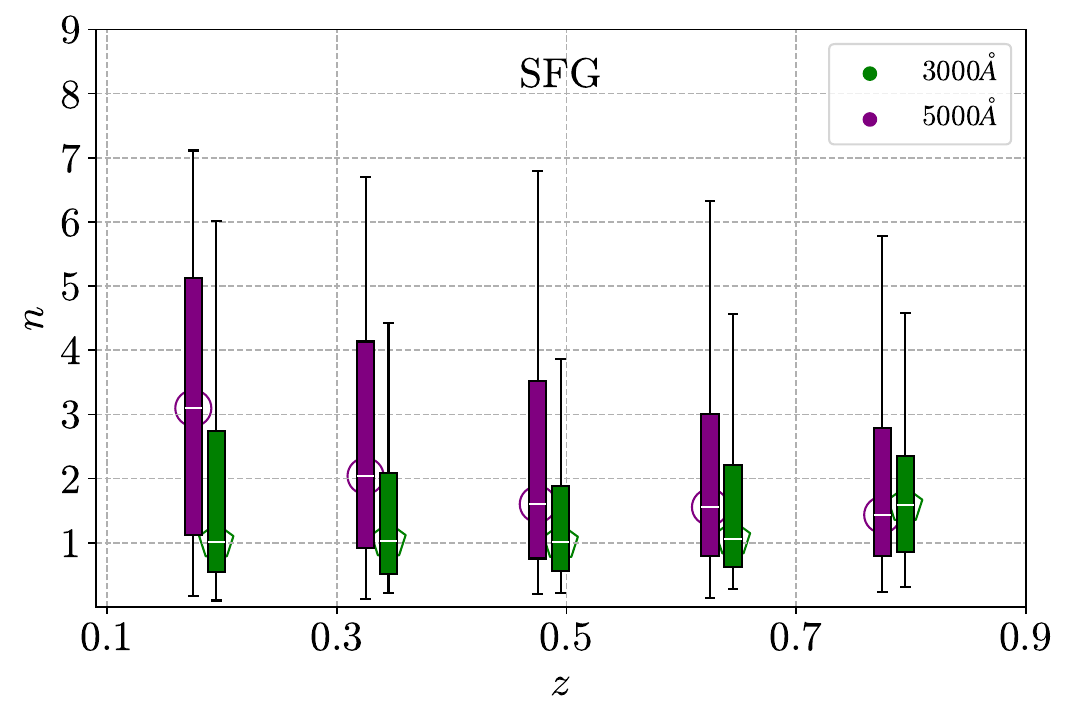}
    \includegraphics[width=0.95\linewidth]{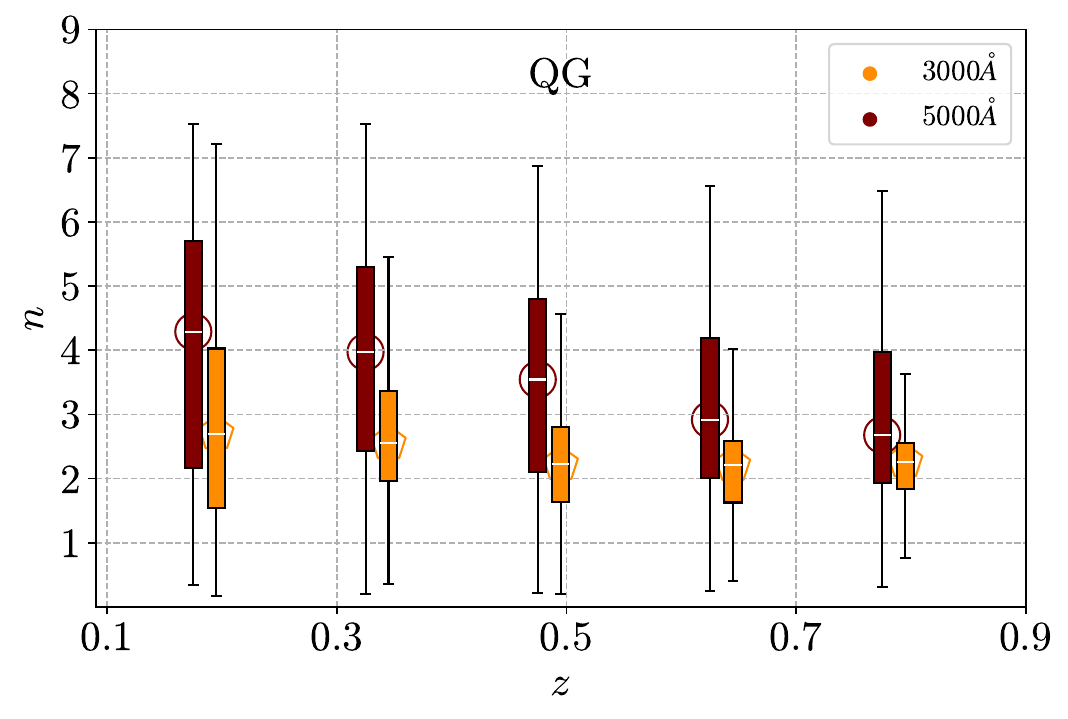}

    \caption{Top: Evolution of S\'ersic indices of SFG bulges with stellar mass $10.5 <\log M <11$ in the rest-UV and in the rest-optical. The colored boxes extend from the first quartile to the third quartile of the S\'ersic indices in different redshift bins, with a white horizontal line at the median value.
    Bottom: Evolution of S\'ersic indices of QG bulges with stellar mass $10.5 <\log M <11$  in the rest-UV and in the rest-optical. Rest of the details are same as in the top panel. While the SFG sample is complete over $10.5<\log M<11$ at all redshifts, the QG sample is incomplete in the highest redshift bin ($0.70<z<0.85$, limit $\log M>10.65$).} 
    \label{fig:sersic-evolve}
\end{figure}

The gradual increase in the central concentration of bulges is reflected in the distribution of bulge S\'ersic indices ($n_B$) in SFGs and their evolution with redshift (upper panel of Figure~\ref{fig:sersic-evolve}). The S\'ersic indices of SFG bulges in the optical light (purple) increase over cosmic time. Consistent with the trends reported by \citet{dimauroStructuralPropertiesClassical2019}, at fixed stellar mass ($10.5<\log M<11$) the median $n_B$ of the bulges that pass our $B/T$ threshold rises from $1.4$ at $0.7<z<0.85$ to $3.1$ at $0.1<z<0.25$, approaching a de Vaucouleurs profile ($n=4$). Hence, the rest-optical structure of present-day SFG bulges approaches that of QG bulges, a gradual morphological transformation toward early-type characteristics. In contrast, we find no comparable evolution in the UV light (green), where the median $n_B$ stays near $1.0-1.1$ out to $z\simeq0.7$, although the UV median rises to $1.6$ in the highest-redshift bin. Therefore, the distribution of star-forming regions and/or metal-poor stars within SFG bulges remains close to exponential below $z\simeq0.7$, whereas the older population that dominates the optical light becomes steadily more centrally concentrated.

Across our full redshift range, most SFG bulges lie in the range conventionally associated with pseudobulges. Over $10.5<\log M<11$, $58\%$ of star-forming bulges have $n_B<2$ in the rest-optical and $69\%$ in the rest-UV (vs. $24\%$ and $35\%$ for quiescent bulges). The near-exponential UV profiles are what an inner disk or a young star-forming pseudobulge would look like. Therefore, a natural reading of this wavelength contrast in $n_B$ is that secular inflow builds a disky, UV-bright central structure, while the older and more concentrated component grows more slowly \citep{athanassoulaNatureBulgesGeneral2005, kormendySecularEvolutionDisk2008, sellwoodSecularEvolutionDisk2014}. However, photometry alone cannot confirm this. A low S\'ersic index is a good but imperfect indicator of a pseudobulge \citep{fisherStructureClassicalBulges2008, fisherDemographicsBulgeTypes2011}. A secure classification requires disk-like kinematics or features such as bars and nuclear spirals \citep{kormendySecularEvolutionFormation2004}. Moreover, the S\'ersic index is among the least robustly recovered of our structural parameters from the ground (Section~\ref{sec:two-wave-BD}). Hence, we caution that these fractions characterize the population, not individual galaxies.

The fast growth of bulge components also shapes the evolutionary state of their host galaxies, as the decline in the specific star formation rate (sSFR) of SFGs with cosmic time is linked to the growth of their bulges more than to a fading of the disk outskirts (\PaperI{}). By kinematically stabilizing the surrounding gas disk, bulges suppress the star formation efficiency, a process known as morphological quenching \citep{martigMorphologicalQuenchingStar2009, martigATLAS3DProjectXXII2013, davisATLAS3DProjectXXVIII2014, gensiorHeartDarknessInfluence2020, gensiorElephantBathtubWhen2021}. Consistently, galaxy colors redden and the sSFR declines with increasing stellar mass surface density within the central 1~kpc \citep[$\Sigma_1$ in units of $M_\odot$/kpc$^2$;][]{cheungDependenceQuenchingInner2012, fangLinkStarFormation2013, barroStructuralStarformingRelations2017, whitakerPredictingQuiescenceDependence2017, suessDissectingSizeMassS1Mass2021, georgeTwoRestframeWavelength2024}. The sSFR of SFGs is roughly constant below a characteristic central density and decreases above it \citep{whitakerPredictingQuiescenceDependence2017}. In \PaperI{}, we locate this onset at $\log\Sigma_1\sim9$ and find all galaxies with $\log\Sigma_1\gtrsim9.7$ to be quiescent. We thus interpret the $\log\Sigma_1$ decline as the indicator of inside-out quenching driven by bulge growth. 

Though the size growth of bulges we measure at fixed host stellar mass by itself could lower $\Sigma_1$ with cosmic time, the measurements presented in this work are light-weighted. In addition, the S\'ersic index of the bulges increases with wavelength, and also with cosmic time in longer wavelength (upper panel of Figure~\ref{fig:sersic-evolve}). These trends suggest that mass is more centrally concentrated in these bulges than the light-profiles indicate. Taken together, the path towards the $\Sigma_1$ quenching threshold is therefore partly through the mass growth of galaxies along the $\Sigma_1$ versus $M$ relation, and partly through the increasing central concentration of bulges at fixed galaxy stellar mass. Both routes are inferred from the evolving distributions rather than followed in individual galaxies. 

In summary, the fast growth of centrally concentrated bulges shapes the evolution of SFGs since $z\sim0.85$ and supports the scenario of \PaperI{}. This growth of bulges may be driven by various processes (e.g., \textit{in-situ} star formation, disk instability, mergers). Whichever of them dominates, it rapidly builds up material in the galaxy center and promotes inside-out quenching.

%%%%%%%%%%%####+####%%%%%%%%%%%

\subsection{Quiescent Galaxies} \label{sec:qgs}

Although general trends in the size evolution of QGs (such as the relative sizes of the components and the faster growth of bulges at rest-optical wavelengths) are similar to those of SFGs, there are some notable differences. The sizes of the disks and bulges of QGs are smaller than those of SFGs (Sections~\ref{sec:smr} and \ref{sec:size-evolve}), and the difference is far larger for the bulges than for the disks. The rest-optical growth of QG bulges is the fastest we measure for any component, whereas their disks grow no faster than SFG disks (Section~\ref{sec:size-evolve}). 

Interestingly, a significant fraction of QGs retain a disk or a component that can be modeled with an exponential light profile. This agrees with other observational studies showing that disk structures exist in a substantial fraction of QGs \citep[e.g.,][]{bundyRiseFallPassive2010, vanderwelMajorityCompactMassive2011, bruceBulgeDiscDecomposed2014, dimauroStructuralPropertiesClassical2019, cuiMassiveQuiescentDisk2024, nedkovaBulge+discDecompositionHFF2024, rigamontiBANGMaNGACensusKinematic2024}. Survival of disks after quenching is also seen in cosmological simulations \citep{clauwensThreePhasesGalaxy2018, tacchellaMorphologyStarFormation2019}. For example, the kinematic decomposition of EAGLE galaxies by \citet{clauwensThreePhasesGalaxy2018} shows that, above $\log M\simeq10.5$, in-situ star formation slows down considerably and galaxies evolve toward a more spheroidal morphology while retaining a kinematic disk. In that work, the spheroidal component is built mainly by mergers and by the accretion of ex-situ stars at large radii, rather than by the destruction of the pre-existing disk. Hence, the disk survives quenching, and its light subsequently fades as the stellar population ages, most steeply in the rest-UV \citep{rigamontiBANGMaNGACensusKinematic2024}. By tracing the evolution of the SMR for QG disks at two rest-frame wavelengths, our analysis provides a unique observational probe of how these quenched disks evolve.

Compared to bulges, disks in QGs are not compact (the right panel of Figure~\ref{fig:size-evolve}), and their growth is the slowest of any component we measure. This combination indicates that disks form while galaxies are still active, are largely in place at quenching, and evolve only mildly thereafter. In \PaperI{}, we estimate that the newly quenched galaxies (newcomers) inflate the average size of QGs by up to $\sim20\%$ since $z\sim1$ without changing the pace of the size evolution \citep[see also][]{damjanovSizeSpectroscopicEvolution2023}. \citet{pizzardoStructuralEvolutionQuiescent2026} likewise find that newcomers are $\sim20\%$ larger than the aging quiescent population in both the rest-UV and the rest-optical. Even though \citet{clausenEvolutionHalfmassRadii2025} find that young and old QGs at $0.5<z<3$ share the same average size at $10<\log M<11$ within the uncertainties, they still attribute the size growth of the population to a combination of progenitor bias and minor mergers.  Some of this progenitor bias should be reflected in the disk profiles, because newcomers are larger and more disk-like in the UV than galaxies quenched at earlier epochs \citep{pizzardoStructuralEvolutionQuiescent2026}.

The measured growth rates point the same way. The growth rate of QG disks is statistically indistinguishable from that of SFG disks at both wavelengths, within $0.5\sigma$ in the rest-optical and $0.9\sigma$ in the rest-UV. A quiescent disk therefore resembles a star-forming disk of the same or previous epoch, in both its characteristic size and its rate of change. We do not read this as growth of the quiescent disks themselves. It is more naturally explained by a disk population that inherits its sizes from the star-forming population out of which it is continuously replenished. The $20-35\%$ offset between the two disk populations (Section~\ref{sec:smr}) is then expected, because the SFGs that quench first are the more compact and centrally dense ones (Section~\ref{sec:sfgs}), and because the disk outskirts fade after quenching \citep{carolloZENSIVSimilar2016, estrada-carpenterCLEARMorphologicalEvolution2023}. In contrast, the bulge keeps growing in size through minor mergers and accretion after quenching and is expected to become more concentrated \citep{zahidCoevolutionMassiveQuiescent2019}.

Although the disk fades eventually after a galaxy quenches \citep[e.g.,][]{hudsonColoursBulgesDiscs2010, carolloZENSIVSimilar2016, matharuHSTWFC3Grism2020, estrada-carpenterCLEARMorphologicalEvolution2023, cuiMassiveQuiescentDisk2024, rigamontiBANGMaNGACensusKinematic2024}, this fading takes several hundred million years. Our rest-frame $3000$~\AA\ sizes are therefore sensitive to the age of the stellar population. For a stellar population forming stars at a constant rate with solar metallicity, the flux-weighted mean age of the light at $3000$~\AA\ is $\sim 300$~Myr \citep{bruzualStellarPopulationSynthesis2003, martinGalaxyEvolutionExplorer2005}. Thus, the contribution from the newcomers should be more prominent for the disk sizes in the rest-UV than in the longer wavelength. Consistent with a quiescent disk population that is continuously refreshed at its blue end by recently quenched systems, the QG disks are $3-7\%$ larger in the rest-UV than in the rest-optical in every redshift bin (Table~\ref{tab:fitresults}).

The bulges of QGs are the most compact component across galaxy types (Figures~\ref{fig:re-dist}~and~\ref{fig:size-evolve}). At $z\lesssim0.25$ their sizes in the two rest-frames agree to $0.017$~dex, or about $4\%$, a $\sim1\sigma$ difference in a single redshift bin. At higher redshift the UV bulges are the larger of the two, because the faster optical growth has not yet caught up (the right panel of Figure~\ref{fig:size-evolve}).

Furthermore, the sizes of QG bulges grow rapidly with cosmic time, and nominally faster in the optical than in the UV ($1.3\sigma$, Section~\ref{sec:size-evolve}).  Minor mergers are the predominant driver of QG size evolution since $z\sim1$~\citep[][]{zahidCoevolutionMassiveQuiescent2019, georgeTwoRestframeWavelength2024}, depositing mass at large radii \citep[e.g.,][]{hilzHowMinorMergers2013, williamsGrowthGalaxyStellar2025}. Because the accreted material spans a range of ages and metallicities while the host stellar distribution is old, the na\"ive expectation is therefore a faster growth of bulges in the rest-UV.

Nevertheless, minor mergers can still drive the rapid growth of the rest-optical bulge size at fixed total stellar mass if the accreted material is predominantly old and/or metal rich. The minor mergers then add stellar mass and optical light to the outskirts without adding a comparable amount of UV light. Such an effect is possible at lower redshifts, where the satellites accreted onto massive quiescent hosts could themselves already be quenched~\citep[e.g.,][]{mcgeeAccretionGalaxiesGroups2009,greeneStellarHalosMassive2012,houPreprocessingSubhaloesSDSS2014,kawinwanichakijEffectLocalEnvironment2017}.

Our measurements also show that the central concentration of QG bulges keeps rising with cosmic time (Figure~\ref{fig:sersic-evolve}). In the rest-optical (maroon), the median $n_B$ of QG bulges at fixed stellar mass ($10.5<\log M<11$) rises from $2.7$ at $0.7<z<0.85$ to $4.3$ at $0.1<z<0.25$. The QG bulge population thus becomes progressively more centrally concentrated over cosmic time and reaches a de Vaucouleurs ($n=4$) profile only at the lowest redshifts we probe. In the rest-UV (orange), the same galaxies show a much weaker trend, with median $n_B\simeq2.2-2.7$ across the full interval.

Taken together, our results point to two-stage structural transformations in the QG populations. Firstly, galaxies undergo significant morphological transformations as they quench and move through the green valley. In the optical, these transitions are characterized by a decrease in \(R_{e}\) and an increase in \(n\), raising the stellar mass surface density at nearly fixed stellar mass \citep{estrada-carpenterCLEARMorphologicalEvolution2023}, and by bulge growth \citep{quilleyAgingGalaxiesMorphological2022}. However, our results also show that structural evolution continues beyond the initial quenching phase, because QGs keep accumulating stellar mass through minor mergers and accretion and become even more centrally concentrated over time \citep[e.g.,][]{hilzHowMinorMergers2013, zahidCoevolutionMassiveQuiescent2019}.

The relatively low S\'ersic indices of UV bulges in QGs (Figure~\ref{fig:sersic-evolve}) need further consideration. This indicates that the UV-emitting stars occupy a compact region and yet are less centrally concentrated than the bulk stellar population. This less centrally peaked UV distribution could arise for multiple reasons. It could reflect the low $n$ distribution of the star-forming regions prior to quenching, or the distribution of globular clusters with UV bright or low metallicity stars \citep[e.g.,][]{kavirajUVBrightGlobular2007, forbesLowmetallicityGlobularClusters2022}.

Another possibility is that the shallow UV profiles result from young or low-metallicity stars deposited in the outskirts by minor mergers and accretion \citep[halo growth;][]{williamsGrowthGalaxyStellar2025}. While minor mergers increase the global S\'ersic index in stellar mass by building extended wings \citep[e.g.,][]{hopkinsDiscriminatingPhysicalProcesses2010, zahidCoevolutionMassiveQuiescent2019}, they would have the opposite effect on the UV light profile if the accreted material was more UV-luminous than the central population, whether because the accreted satellites formed their stars later \citep[downsizing;][]{neisteinNaturalDownsizingHierarchical2006} or because they are more metal-poor. Since our bulge model captures all non-disk light (Section~\ref{sec:sfgs}), the combination of a central bulge and a UV-bright outer halo would yield a lower $n_B$ in the UV than in the optical. We regard the first two explanations as the more likely ones, because the nominally faster optical growth of the QG bulge sizes (Section~\ref{sec:size-evolve}) points to accreted material that is predominantly old. A direct test requires the UV light profile of the bulge outskirts, which our ground-based imaging does not resolve.

Our decomposition also identifies the structural component that carries the wavelength dependence of the global QG size growth. In \PaperI{}, the global size growth of QGs is faster in the rest-optical than in the rest-UV, and that difference persists when the supposed newcomers, the most extended $8-13\%$ of QGs above the pivot mass in each redshift bin, are removed in a toy model. We therefore attributed the stronger rest-optical growth to old ex-situ material added by minor mergers and accretion rather than to the progenitor bias, which only shifts the zero point of the evolution. The QG bulges show the same optical-minus-UV contrast in the growth rate as the global sizes of \PaperI{} ($\Delta\beta\simeq-0.6$ against $-0.5$), whereas the contrast of the QG disks is consistent with zero. Together with the agreement between our bulge and the global growth rates at both wavelengths (Section~\ref{sec:size-evolve}), this is consistent with a picture in which the merger-driven size growth of QGs is largely the growth of their bulges, whereas the disks reflect mainly the replenishment by newcomers.

It is also worth asking whether minor mergers alone can supply the observed fast QG bulge growth. If the accreted material settles at large radii, virial arguments and controlled simulations give $R_e\propto M^{\eta}$ with $\eta\simeq2$--$2.4$ \citep[e.g.,][]{naabMinorMergersSize2009, hilzHowMinorMergers2013}. A doubling of the QG bulge size since $z=0.85$ then requires an accreted mass of $\sim30\%$ of the final stellar mass, or about half of it for the shallower $\eta\simeq1.1$ of merger simulations \citep{nipotiCanDryMerging2009}, within only $\sim6$~Gyr. This budget is close to, and possibly in excess of, what the literature allows. \citet[][see also \citealt{nipotiDryMergersFormation2009, nipotiSizeVelocitydispersionEvolution2012}]{nipotiCanDryMerging2009} argue that early-type galaxies can have assembled at most $\sim45\%$ of their stellar mass through dry merging, and \citet{hopkinsDiscriminatingPhysicalProcesses2010} find that the merging required to explain the size evolution of spheroids exceeds that observed. \citet{nipotiEvolutionMassiveQuiescent2025} further finds that dry major and minor mergers at the rates inferred from pair counts account for only $\sim6\%$ of the size evolution of massive quiescent galaxies since $z\simeq3$. Moreover, the doubling we measure is a population-level change at fixed total mass rather than the growth of individual galaxies. Hence, we do not claim that minor mergers alone account for the measured growth.

A part of the observed growth in the QG bulge sizes may also result from the progenitor bias introduced by the newcomers (\PapersIII{}). At any given redshift, SFG bulges are about twice as large as QG bulges at the fiducial mass. The ongoing addition of newly quenched galaxies should therefore increase the average quiescent bulge size. 
Morphological quenching, in which the growth of a prominent bulge is itself what suppresses the star formation of its host \citep{langBulgeGrowthQuenching2014, dimauroCoincidenceMorphologyStar2022, quilleyAgingGalaxiesMorphological2022}, predicts that these newcomers are drawn from the bulge-dominated tail of the star-forming population rather than at random. At the fiducial mass the SFGs with $B/T>0.5$ carry bulges $1.9$ times larger than those of the QGs they join in the rest-optical, and only $1.4$ times larger in the rest-UV, against a factor of $2.0$ for the star-forming population as a whole in both wavelengths. Newcomers from this high-$B/T$ tail therefore raise the quiescent bulge size by less than random SFGs would, and they raise it mainly in the rest-optical, matching the faster optical growth we measure.  
Thus, both mechanisms (mergers/accretion and progenitor bias) push the optical bulge growth in the same direction. To summarize, as in the case of the global sizes of QGs, the size growth of their bulges is driven by mergers and accretion of predominantly old stellar material together with the progenitor bias from the newcomers (which is reinforced if the bulge itself drives the quenching), whereas the modest growth of their disks reflects mainly that progenitor bias.

%%%%%%%%%%%%%%%%%%%#######+++#######%%%%%%%%%%%%%%%%%%%

\section{Limitations}\label{sec:caveats}\label{sec:limitations}

We note that the limitations we discuss in our \PaperI{} are also valid for this work. Classification of galaxies into star-forming and quiescent depends on the methodologies used (color-color diagrams, specific star-formation rates, etc.) and could differ from other works in the literature. In addition, we cannot distinguish between contributions from young and low-metallicity stars in the UV light profiles using our data set \citep[due to the age-metallicity degeneracy;][]{wortheyComprehensiveStellarPopulation1994}.

The presence of dust can also affect measured sizes, particularly in the rest-UV band, where the dust obscuration is higher than that of the visible band. Dust alone can reproduce the larger rest-UV sizes of disk galaxies at $z\sim2$ \citep{nedkovaUVCANDELSRoleDust2024}. Since QGs are largely unaffected by dust \citep{martoranoEvolutionMassDependence2026}, this caveat applies mainly to our SFG sizes. Spatially resolved data at longer wavelengths (far-infrared to radio) are required for accurate dust mapping. Currently, our dataset cannot trace the radial distribution of dust in our targets. 

In addition, there are limitations to the fitting methodology adopted in this work. While we use an exponential profile for the disk and a free S\'ersic profile for the bulge, many massive galaxies may require a third `halo' component to fully capture their outer stellar envelopes. Although our deep ground-based data theoretically reach the surface brightness levels required to detect such halos, robustly decomposing three separate components at these redshifts remains challenging. The primary obstacle is model degeneracy. The spatial resolution of ground-based imaging often cannot distinguish between a concentrated bulge and an extended halo component, particularly when they overlap in the central regions. Some studies attempt to manage these degeneracies by fixing the bulge to a de Vaucouleurs profile ($n=4$), though not all bulges can be described by such a profile.

Our analysis can also be affected by the sample selection. Specifically, the $B/T$ cuts of Section~\ref{sec:two-wave-BD} require a component to carry at least $20\%$ of the light before we use its size, and they fall far more heavily on the bulges of SFGs than on any other component. They remove $59\%$ ($49\%$) of the SFG bulges in the rest-UV (rest-optical), against $1\%$ ($3\%$) of the SFG disks, and they remove $20\%$ ($8\%$) of the QG bulges and $16\%$ of the QG disks in the rest-optical. Our SFG bulge results therefore describe the SFGs that host a photometrically distinct bulge, and they are not a census of bulges in the star-forming population. The excluded bulges have median stellar masses within $0.07$~dex and median redshifts within $0.03$ of the ones we keep, which rules out a gross bias in mass or in epoch. We cannot say whether they are predominantly pseudobulges. Their sizes and S\'ersic indices are measured and released, but below the threshold the component carries too little of the light for either to be reliable, which is what the threshold is there to enforce. Among the bulges we do measure, neither quantity varies with $B/T$ in a way that survives the degeneracy between $B/T$ and the bulge parameters. The exclusion would bias the measured evolution only if the removed fraction itself varied with redshift, and for SFGs it varies by no more than six percentage points across our five bins. 

The component sizes measured are sensitive to the light pollution from neighboring sources in the imaging. Although we mitigate this by fitting the targets with their bright neighbors simultaneously, light from faint, unmodeled neighbors could still inflate the measured disk sizes (Section~\ref{sec:deblend}, Appendix~\ref{app:neighbors}). We further address this through the size correction of Appendix~\ref{app:bias correction}, which is calibrated on galaxies planted into the real images and thus absorbs the part of this bias that is typical of the imaging. Though the correction itself carries no measure of the local source density, the residual, which is largest for the faintest and most crowded galaxies, is propagated into the systematic uncertainties and quantified in Appendix~\ref{app:neighbors}.  

Another specific failure mode of the decomposition acts preferentially on the QG disks. When a galaxy is strongly bulge-dominated, the exponential component is weakly constrained, and the fit can place it at a very large radius. These solutions form a visible cloud of oversized disks in the rest-optical size--mass plane of QGs (Figure~\ref{fig:bd-smr}), which pile up at a fitted radius ratio of $R_{e,B}/R_{e,D}\simeq0.15$. They are bulge-dominated galaxies whose disks come out about $60\%$ larger than the remaining QG disks. They make up $2\%$ of the QG rest-optical disk sample in our lowest redshift bin and $6\%$ in the highest. Because their frequency rises with redshift, they inflate the disk sizes preferentially at early times and therefore flatten the fitted evolution. Removing them steepens the QG rest-optical disk growth rate by $\sim0.08$, which is less than half of its uncertainty. Hence, this artifact does not affect any of our conclusions. We also note that correcting for it would move the QG disk growth rate closer to the SFG disk value rather than further from it.

The measured growth rates also depend on the size calibration. We derive the correction of Appendix~\ref{app:bias correction} from galaxies planted into the real images, and the planted galaxies may not necessarily follow the same size--magnitude distribution as the real ones in our data. Hence, a correction binned in magnitude would carry the sizes of the planted population into the corrected sizes of the real one. The regression-based correction we adopt is less sensitive to this, because it predicts the correction from the measured parameters of each galaxy rather than from the average of a bin. Nevertheless, a residual imprint on the corrected sizes and the quoted values of $\beta$ cannot be excluded entirely without re-planting the simulations to match the observed population in our data. Yet, the qualitative conclusions of this work (faster bulge growth, the population contrast carried by bulges) are correction-independent.

Finally, the disk SMR depends strongly on whether galaxy or component mass is used \citep{mendez-abreuOriginBulgesDiscs2021}. Several works in the literature adopt the stellar mass of the components to study their scaling relation \citep[e.g.,][]{dimauroStructuralPropertiesClassical2019, robothamProFusePhysicalMultiband2022, nedkovaBulge+discDecompositionHFF2024}. However, estimating the stellar masses of individual components is far more challenging than measuring the total stellar mass. Component masses require the flux of each component in every band, and at our resolution the bulge and disk fluxes are degenerate enough that the component colors, which set the mass-to-light ratio of each component, are poorly constrained \citep{pacificiArtMeasuringPhysical2023}. Therefore, we adopt the total stellar mass while analyzing the SMR for bulges and disks (Section~\ref{sec:smr}).

The SMR fits propagate the uncertainties in stellar mass and size but not those in the photometric redshifts. For the survey-wide precision of $\sigma_{z}\lesssim0.04(1+z)$ \citep{desprezCombiningCLAUDSHSCSSP2023}, an upper limit for our bright sample, the distance-related size error is below $0.03$~dex at $z>0.4$ and $0.08$~dex in our lowest redshift bin, smaller than the per-galaxy size uncertainties of $0.11-0.18$~dex. The corresponding mass error of $0.1-0.24$~dex is additional to the mass uncertainties the fit already propagates. It is fully correlated with the size error, and the two displace a galaxy along a line of slope $0.15-0.35$ in the size--mass plane, close to the slopes of the SFG relations. Hence, photometric-redshift errors add scatter to the relations but do not bias their zero points at the fiducial mass to first order.

The stellar masses also depend on the assumed star formation history. Fits with non-parametric histories return masses larger by $0.1-0.3$~dex than fits with exponentially declining histories such as the one adopted here, mainly because they infer older stellar populations \citep{lejaHowMeasureGalaxy2019, lejaOlderMoreQuiescent2019}. A mass offset common to the whole sample shifts the SMR zero points by $\alpha\,\Delta\log M$, at most $0.23$~dex for our steepest relation, but leaves the slopes and the growth rates unchanged. Only a mass- or redshift-dependent offset would affect our conclusions.

Taken together, these limitations bear on the measured values more than on the comparisons we draw from them. The quantities most exposed are the zero points, which depend on the stellar masses and on the size calibration, and the individual growth rates, which shift by a fraction of their uncertainty when the oversized disks are removed or the correction is changed. However, our conclusions are based on relative differences between identical measurements we perform on SFGs and QGs in our sample. Bulges and disks of the same galaxies are fitted simultaneously in the same images with the same code, and the two populations and the two rest-frames are treated identically throughout. A systematic that acts on sizes in a common way thus cancels in the bulge-to-disk contrast, in the population contrast and in the difference between the two wavelengths. Even as the numerical values of $\beta$ and $R_e^0$ carry the uncertainties listed above, the faster growth of bulges than disks, the ordering of the two populations and the agreement of our global half-light radii with \PaperI{} persist under the variations we have tested.

%%%%%%%%%%%%%%%%%%%#######+++#######%%%%%%%%%%%%%%%%%%%

\section{Conclusions} \label{sec:conclusions}

Using the  bulge+disk decompositions of deep CFHT CLAUDS and Subaru HSC-SSP imaging performed with \textsc{SourceXtractor}++, we characterize the structural evolution of a mass-complete sample of 115,840 SFGs and 46,507 QGs at \(0.1<z<0.85\) in both the rest-frame UV ($3000$\AA) and optical ($5000$\AA). From the SMR of each component, we determine the characteristic bulge and disk sizes of Milky Way-mass galaxies (at a fiducial total stellar mass of $5\times 10^{10}M_{\odot }$) and track their evolution with cosmic time (Figure~\ref{fig:size-evolve}).

\begin{enumerate}
    \item \textit{Relative component scales}: The characteristic sizes of disks are consistently larger than those of bulges for both SFGs and QGs across both wavelengths, by factors of $2-3$ for SFGs and $3-5$ for QGs. Both components are larger in SFGs than in QGs, but the difference is carried almost entirely by the bulges, which are about twice as large in SFGs, whereas the disks are larger by only $\sim25\%$.
    \item \textit{Wavelength-dependent sizes}: The disk sizes of the SFGs and QGs are somewhat more extended in the UV than in the optical. For QG bulges, the UV size is slightly smaller at $z\lesssim0.25$ and larger at higher redshift, whereas the SFG bulge sizes differ little between the two wavelengths.
    \item \textit{Differential growth rates}: The pace of size evolution, $R_e\propto(1+z)^\beta$, differs primarily by the structural component. Bulges grow two to three times as fast as disks at the $2-3\sigma$ level for SFGs at both wavelengths and for QGs in the rest-optical, where the bulges show the fastest growth we measure ($\beta=-1.39\pm0.32$). However, the two QG components evolve at statistically comparable rates in the rest-UV. We find no significant wavelength dependence of the growth rates for disks or for SFG bulges, whereas QG bulges grow nominally faster in the optical than in the UV ($1.3\sigma$).
    \item \textit{An independent cross-check}: The global half-light radii ($R_{50}$) recovered from the decomposition models reproduce the single-S\'ersic size evolution of \PaperI{} in all four population--wavelength combinations (Appendix~\ref{app:r50}). This validates the bulge+disk decompositions presented in this work.
\end{enumerate}

These results confirm and sharpen our finding from single-S\'ersic fitting (\PaperI{}) that bulge growth is a major driving mechanism in SFGs. The global size evolution of SFGs is significantly slower than that of their bulges and nominally slower than that of their disks, because the increasingly concentrated bulge anchors the single-S\'ersic radius. The case is stronger for QGs, whose global optical size evolution in \PaperI{} is statistically indistinguishable from the bulge growth rate measured here ($0.7\sigma$) and steeper than the disk rate ($2.1\sigma$). Hence, within our precision, the global size growth of QGs tracks the size growth of their bulges. We interpret the rapid rest-optical size growth of QG bulges as driven by minor mergers and accretion depositing material at large radii, combined with the progenitor bias from newly quenched `newcomers'. Moreover, this growth is faster in the optical than in the UV, which is what we expect if the accreted material is dominated by stars that are already old and/or metal rich, or if the quiescent population is being joined preferentially by newcomers whose bulges drove their quenching (morphological quenching). 

Testing these interpretations any further  requires spatially resolved spectroscopy and dust maps. Integral field spectrographs such as the Very Large Telescope's MUSE \citep{urrutiaMUSEWideSurveySurvey2019, fosterMAGPISurveyScience2021,  emsellemPHANGSMUSESurveyProbing2022} and adaptive optics (AO) assisted ERIS \citep{daviesERISRevitalisingAdaptive2018, daviesEnhancedResolutionImager2023}, the James Webb Space Telescope's NIRSpec IFU \citep{bokerNearInfraredSpectrographNIRSpec2022, jakobsenNearInfraredSpectrographNIRSpec2022} and Gemini's AO assisted GIRMOS \citep{conodAdaptiveOpticsSystem2023} can break the age-metallicity degeneracy through spatially resolved spectral fitting. In addition, MUSE, the Atacama Large Millimeter/submillimeter Array and MIRI on the James Webb Space Telescope can map the dust distribution \citep[e.g.,][]{emsellemPHANGSMUSESurveyProbing2022, magnelliCEERSMIRIDeciphers2023, tadakiSpatialExtentMolecular2023, liALMACRISTALSurveySpatially2024, lind-thomsenPowerSpectralStudy2025}.

Collectively, these multi-wavelength and spatially resolved perspectives will allow us to move beyond photometric decomposition and directly test the evolutionary pathways proposed in this work. For the quiescent population in particular, these data will be instrumental in distinguishing between `newcomer' galaxies, whose structures are still influenced by their recent star-formation history, and aging QGs shaped by interactions that follow quenching. By tracing age and metallicity gradients into the stellar halos and reconstructing galaxy kinematic properties to large radii, we can quantify the role of ex-situ growth in driving the wavelength-dependent structural evolution of both galaxy bulges and disks.

%%%%%%%%%%%%%%%%%%%#######+++#######%%%%%%%%%%%%%%%%%%%

\begin{acknowledgments}

We acknowledge the support of the Canada Research Chair Program and of the Natural Sciences and Engineering Research Council of Canada (NSERC) through grants RGPIN-2018-05425, DDG-2024-00004, RGPIN-2020-06023, and RGPAS-2020-00065. This work is also supported by the National Science and Technology Council of Taiwan under the grant NSTC 114-2811-M-001-151. We utilize computational resources from ACENET, the Digital Research Alliance of Canada and CANFAR. We thank members of the extragalactic research group at Saint Mary's University, Canada, in particular, Gaia Gaspar and Rosi M\'erida, for their valuable insights and suggestions. We also acknowledge valuable inputs from the Euclid collaboration regarding the usage of SE++. Specifically, we thank Louis Quilley, who helped us during the initial stages of the pipeline development. We also thank the anonymous referee for their thoughtful suggestions that helped us improve the clarity and completeness of the manuscript and the quality of our bulge+disk decompositions.

This work is based on data obtained and processed as part of the CFHT Large Area U-band Deep Survey (CLAUDS), which is a collaboration between astronomers from Canada, France, and China described in \cite{sawickiCFHTLargeArea2019}. CLAUDS data products can be accessed from \url{https://www.clauds.net}. CLAUDS is based on observations obtained with MegaPrime/ MegaCam, a joint project of CFHT and CEA/DAPNIA, at the CFHT which is operated by the National Research Council (NRC) of Canada, the Institut National des Science de l'Univers of the Centre National de la Recherche Scientifique (CNRS) of France, and the University of Hawaii. CLAUDS uses data obtained in part through the Telescope Access Program (TAP), which has been funded by the National Astronomical Observatories, the Chinese Academy of Sciences, and the Special Fund for Astronomy from the Ministry of Finance of China. CLAUDS uses data products from TERAPIX and the Canadian Astronomy Data Centre (CADC) and was carried out using resources from Compute Canada and the Canadian Advanced Network For Astrophysical Research (CANFAR).

This paper is also based on data collected at the Subaru Telescope and retrieved from the HSC data archive system, which is operated by the Subaru Telescope and Astronomy Data Center (ADC) at the National Astronomical Observatory of Japan. Data analysis was in part carried out with the cooperation of the Center for Computational Astrophysics (CfCA), National Astronomical Observatory of Japan. The Hyper Suprime-Cam (HSC) collaboration includes the astronomical communities of Japan and Taiwan, and Princeton University, USA. The HSC instrumentation and software were developed by the National Astronomical Observatory of Japan (NAOJ), the Kavli Institute for the Physics and Mathematics of the Universe (Kavli IPMU), the University of Tokyo, the High Energy Accelerator Research Organization (KEK), the Academia Sinica Institute for Astronomy and Astrophysics in Taiwan (ASIAA), and Princeton University.

\end{acknowledgments}

%%%%%%%%%%%%%%%%%%%#######+++#######%%%%%%%%%%%%%%%%%%%

\begin{contribution}

AG was responsible for profile fitting, analysis, writing and submitting the manuscript. ID and MS were actively involved in the data analysis and interpretation. They also obtained the funding and edited the manuscript. GD produced the photometric catalog used in this work, while LC measured the stellar masses of galaxies. The other authors contributed to the dataset used in this work.

\end{contribution}

%%%%%%%%%%%%%%%%%%%#######+++#######%%%%%%%%%%%%%%%%%%%

\facilities{Subaru Telescope (HSC), CFHT (MegaCam)}

\software{\textsc{NumPy} \citep{vanderwaltNumPyArrayStructure2011, harrisArrayProgrammingNumPy2020}, \textsc{SciPy} \citep{virtanenSciPy10Fundamental2020}, \textsc{Astropy} \citep{astropycollaborationAstropyCommunityPython2013, astropycollaborationAstropyProjectBuilding2018, astropycollaborationAstropyProjectSustaining2022}, \textsc{Photutils} \citep{bradleyAstropyPhotutils1602022},  \textsc{Scikit-learn} \citep{pedregosaScikitlearnMachineLearning2011}, \textsc{Matplotlib} \citep{hunterMatplotlib2DGraphics2007}, \textsc{SExtractor} \citep{bertinSExtractorSoftwareSource1996},  \textsc{Sourcextractor++} \citep{bertinSourceXtractorSoftware2020}, \textsc{PSFEx} \citep{bertinAutomatedMorphometrySExtractor2011}, \textsc{Dynesty} \citep{speagleDYNESTYDynamicNested2020}, \textsc{Linmix}\footnote{\url{https://linmix.readthedocs.io/en/latest/src/linmix.html}} \citep{kellyAspectsMeasurementError2007}, \textsc{GalSim} \citep{roweGalSimModularGalaxy2015}}

%%%%%%%%%%%%%%%%%%%#######+++#######%%%%%%%%%%%%%%%%%%%
%%%%%%%%%%%%%%%%%%%#######+++#######%%%%%%%%%%%%%%%%%%%
%%%%%%%%%%%%%%%%%%%#######+++#######%%%%%%%%%%%%%%%%%%%

\appendix

%%%%%%%%%%%%%%%%%%%#######+++#######%%%%%%%%%%%%%%%%%%%
\section{Image Simulations, Size Calibration and Uncertainties} \label{app:sim}

This appendix describes the image simulations that calibrate our SE++ sizes and uncertainties. Mock bulge+disk galaxies are planted into the real CLAUDS+HSC images and recovered with the same SE++ configuration as the science fits, including the simultaneous fitting of blended neighbors (Section~\ref{sec:deblend}). Because the planted galaxies pass through the same detection, deblending, grouping and fitting pipeline on the same sky background, the comparison of input and recovered parameters isolates the response of our pipeline to noise, seeing and depth. However, the planted galaxies occupy random regions of the image, whereas real galaxies cluster. Hence, only $2-3\%$ of the planted galaxies enter a joint fit with a neighbor, against $8-15\%$ of the science sample. The calibration therefore characterizes the pipeline for isolated galaxies, and we address the residual bias for crowded regions in Appendix~\ref{app:neighbors}.

\subsection{Design of the Simulation Campaign} \label{app:sim-design}

For each of the five bands and each of the four survey fields we select five image patches, chosen to span the range of PSF widths present in that band--field combination (over the survey, $0.66-0.89\arcsec$ in $i$ and $0.98-1.16\arcsec$ in $u$ between the 5th and 95th percentiles). Each patch receives 100 rendering iterations of 50 galaxies each, giving $\geq$100,000 planted galaxies per band and $\sim$500,000 over the campaign. We plant only 50 galaxies at a time into a $4200\times4200$-pixel image and impose a minimum separation of 50 pixels ($8\farcs4$) between them. Hence, artificial galaxy--galaxy blends are negligible, and the recovery is tested under the real noise, depth and seeing of the survey. 

To ensure that the explored parameter space is realistic, we draw the structural parameters jointly, galaxy by galaxy, from the $H_{160}$ bulge+disk decompositions of CANDELS galaxies by \citet{dimauroCatalogPolychromaticBulgedisc2018}, which preserves the real covariances between $B/T$, $n_B$, $R_{e,B}$ and $R_{e,D}$. We draw per-galaxy colors as complete vectors from real COSMOS galaxies, so that the same simulated galaxy appears in all five bands with a physically self-consistent SED. In addition, we set the faint planting limits separately per band ($27.0$, $25.5$, $25.0$, $24.0$ and $24.0$~mag in $u$, $g$, $r$, $i$ and $z$) because a red galaxy at the $i\leq23$ limit is far fainter in the blue. We model these artificial galaxies with \textsc{GalSim} \citep{roweGalSimModularGalaxy2015}, convolved with the local PSF model for the center of each patch. Meanwhile, the SE++ fits use the position-dependent PSFEx model. Thus, the recovery test includes the PSF mismatch expected within a patch. Of the planted galaxies, $61\%$ ($U$), $88\%$ ($g$), $89\%$ ($r$), $94\%$ ($i$) and $92\%$ ($z$) are detected and matched back to their input. The ordering follows the depth of each band relative to the magnitude limit at which we plant in it. The low $U$-band recovery mirrors the real data, where only $71\%$ of the galaxies have a $U$-band fit (Section~\ref{sec:two-wave-BD}), and it is therefore a property of the imaging rather than of the simulation.

\subsection{The Size Correction} \label{app:bias correction}

The size measurements exhibit systematic offsets from the true sizes that depend on the galaxy properties. We adopt a correction that predicts the size residual of each galaxy from its full set of measured properties. The correction is a gradient-boosted regression \citep[GBR; implemented in \textsc{Scikit-learn};][]{pedregosaScikitlearnMachineLearning2011} on eight measured features, namely the two component sizes, the bulge S\'ersic index, $B/T$, the two axis ratios, the total magnitude and the local PSF FWHM. We train it per band and per component on the matched simulations. Because a regression that minimizes the mean-squared error necessarily compresses its predictions toward the conditional mean, which would bias fitted relations, the predicted sizes are quantile-mapped onto the true size distribution of the simulation. This quantile-mapping restores the spread of the recovered size distribution, at the cost of individual size errors that are $\sim25\%$ larger. The resulting correction is robust to the assumed PSF width (varying the PSF-FWHM feature from $0\farcs60$ to $0\farcs90$ moves the recovered GBR slopes only by $\leq0.001$). 

\begin{figure*}
    \centering
    \includegraphics[width=0.92\linewidth]{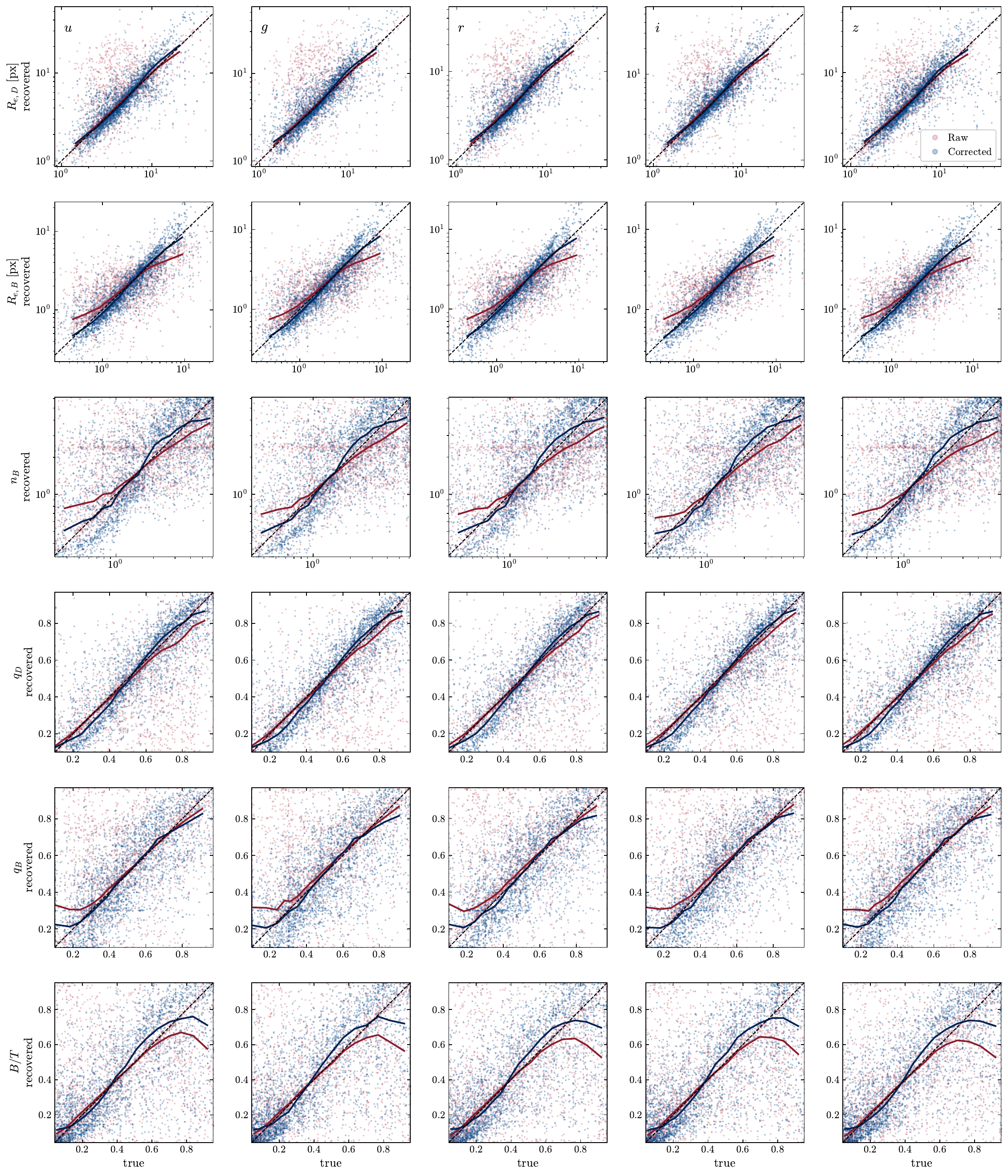}
    \caption{Recovered against true parameter values, per galaxy, before (red) and after (blue) the correction. From top to bottom, the panels show disk size, bulge size, bulge S\'ersic index, disk axis ratio, bulge axis ratio and $B/T$, for the five bands (columns), on the simulations. The solid lines are running medians and the dashed line is the one-to-one relation. The raw bulge-size medians (second row) flatten progressively away from the one-to-one relation, where small bulges are measured too large and large bulges too small, and the quantile-mapped correction removes most of that flattening. In the S\'ersic-index panels, $8-11\%$ of the uncorrected fits pile up at the prior mean of $n_B=2.5$ across the full range of true $n_B$, the signature of bulges whose index the data do not constrain.}
    \label{fig:inout-scatter}
\end{figure*}

Figure~\ref{fig:inout-scatter} shows the per-galaxy recovery before and after correction. Across the magnitude range, the correction reduces the bulge size bias, which reaches $-0.14$ to $-0.22$~dex at the faint end in the raw fits, to within $0.03$~dex in every magnitude bin of every band. It also removes most of the flattening of the relation between recovered and true bulge sizes seen in the raw fits. The disk sizes are nearly unbiased to begin with and remain so over the bulk of the sample, with a residual of $\leq0.04$~dex in the faintest bin. As a function of the true size relative to the PSF, the corrected bulge sizes are unbiased to within $0.05$~dex between $0.1$ and $2$ PSF FWHM ($92-93\%$ of the planted bulges) and the corrected disk sizes to within $0.03$~dex between $0.35$ and $2$ PSF FWHM ($74-80\%$ of the planted disks). Beyond these ranges the correction overestimates the smallest bulges and underestimates the widest components. Although Figure~\ref{fig:inout-scatter} also shows the other fitted parameters, we correct only the component sizes and use $n_B$, the axis ratios and $B/T$ as measured, because the sizes are the only quantity entering the fitted relations of this work. Over the galaxies in the SMR fits the median correction is a factor of $1.10$ ($0.91$) on the bulge sizes in the rest-UV (rest-optical) and $0.97$ ($0.99$) on the disk sizes, and we release both the raw and the corrected values.

\subsection{Per-galaxy Uncertainty Estimation} \label{app:uncertainty}

We assign every size measurement the residual scatter of the correction applied to it, tabulated on a fixed three-dimensional grid of total magnitude (7 bins), $B/T$ (5 bins) and bulge S\'ersic index (4 bins). Within each cell we measure the robust scatter of $\log_{10}(R_e^{\rm corrected}/R_e^{\rm true})$ on the matched simulations and every real galaxy in that cell inherits that value as its size uncertainty. The predicted uncertainties span $0.06-0.27$~dex from the bright, well-resolved corner of the grid to the faint, bulge-dominated one. The median fractional size errors in the science catalog are $0.40$ ($0.48$) for bulges and $0.30$ ($0.32$) for disks at rest-frame $5000$\AA\ ($3000$\AA).

%%%%%%%%%%%%%%%%%%%#######+++#######%%%%%%%%%%%%%%%%%%%

\section{Contamination from Faint Neighbors} \label{app:neighbors}

The SE++ methodology adopted in this work models every companion within $3.4\arcsec$ that lies within 2 magnitudes of the faintest target of its group (Section~\ref{sec:deblend}). Light from companions below that threshold, from companions beyond that radius, and from the halos of the modeled companions themselves all remain in the fitting region. We measure the size bias they leave behind on the matched simulations of Appendix~\ref{app:sim}.

We quantify the contaminating light from the imaging so that every photon in the neighborhood enters regardless of whether its source was detected or modeled. For each simulated galaxy we take the mean of the pixels of the \emph{real} patch image, before the model is inserted, inside a circular aperture of radius $15\arcsec$ centered on the insertion position, and express it as a surface brightness,
\begin{equation}
    \langle\mu\rangle_{\rm local} \;=\; {\rm ZP} \;-\; 2.5\log\!\left(\frac{1}{N_{\rm pix}} \sum_{k}^{N_{\rm pix}} f_k \Big/ a_{\rm pix}\right),
    \label{eq:mulocal}
\end{equation}
where $f_k$ are the pixel values in ADU, $a_{\rm pix}=0.168^2$~arcsec$^2$ is the pixel solid angle and ${\rm ZP}=27$ for the HSC bands and 30 for the $U$ band. The planted galaxy contributes nothing to it by construction. Because the coadds are background subtracted, $\langle\mu\rangle_{\rm local}$ in the emptiest fields scatters about zero. The aperture is larger than the adopted $3.4\arcsec$ association radius deliberately, to sample the neighborhood rather than only the immediate surroundings. 

\begin{figure*}
    \centering
    \includegraphics[width=0.92\linewidth]{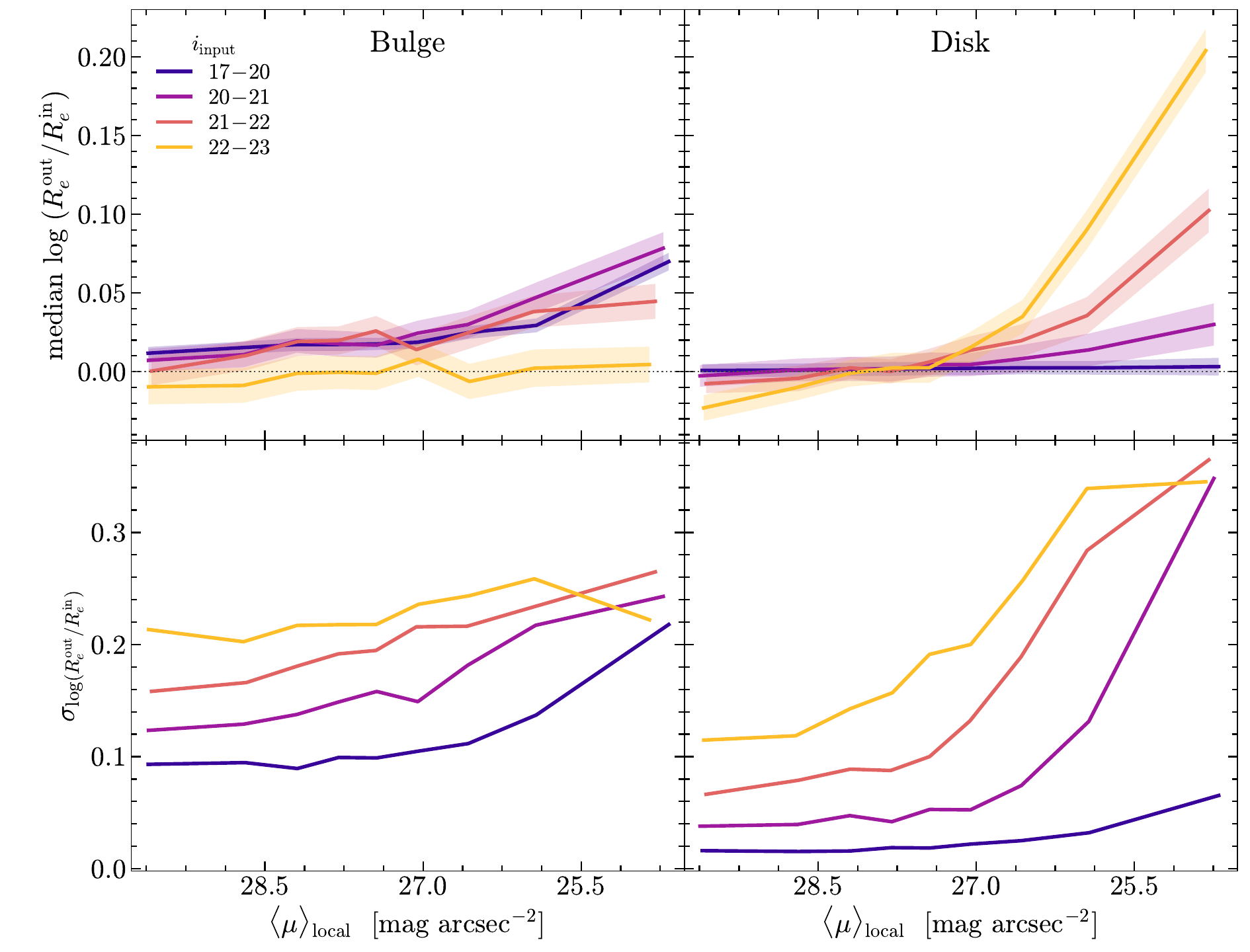}
    \caption{Recovery of component sizes as a function of the local surface brightness of the field into which the galaxy was planted, for bulges (left) and disks (right), in the $i$~band. $\langle\mu\rangle_{\rm local}$ is defined by Eq.~\ref{eq:mulocal} on the real image before insertion, in a $15\arcsec$ aperture. The brighter, more contaminated neighborhoods lie to the right. Colors denote the input total magnitude, over the range of the science catalog, $i<23$. The top panels show the median $\log(R_e^{\rm out}/R_e^{\rm in})$ with bootstrapped uncertainties on the median, the bottom panels the $16$--$84\%$ dispersion about it. Bulges use $B/T>0.2$ and disks $B/T<0.8$ on the measured ratio, matching the samples of Section~\ref{sec:two-wave-BD}. The bias is confined to the brightest neighborhoods and to galaxies fainter than $i\simeq21$, whereas the dispersion responds across the full range and grows by a factor of four and a half for the faintest disks.}
    \label{fig:lsb}
\end{figure*}

Figure~\ref{fig:lsb} shows the recovered-to-true size ratio against $\langle\mu\rangle_{\rm local}$. The bias is negligible in the faintest neighborhoods and rises steeply below $\langle\mu\rangle_{\rm local}\simeq27$~mag~arcsec$^{-2}$, where its size depends on the component and on the brightness of the target. Disks brighter than $i=21$ are unaffected even in the brightest neighborhoods, whereas disks at $21<i<22$ are inflated by $+0.069$~dex and those at $22<i<23$ by $+0.145$~dex. The bulges behave in the opposite way. Their excess is $+0.053$~dex at $21<i<22$, peaks at brighter magnitudes, and falls below $0.01$~dex at $22<i<23$. This is because a bulge faint enough to reach that bin and still pass $B/T>0.2$ is one whose fit is driven by a compact core that the surrounding light does not reach. 

The correction of Appendix~\ref{app:bias correction} absorbs most of what remains where the bias is largest, reducing the faint-disk excess from $+0.145$ to $+0.034$~dex at $22<i<23$ and from $+0.069$ to $+0.042$~dex at $21<i<22$, and the bulge excess at $21<i<22$ from $+0.053$ to $+0.001$~dex. However, it does not remove the dependence on environment itself. For bulges the difference between the brightest and faintest quintiles of $\langle\mu\rangle_{\rm local}$ is $+0.039$~dex before the correction and $+0.031$~dex after, and for disks, where both ends are within $0.02$~dex of zero, the correction leaves a residual gradient of comparable size. This is expected, because the correction is trained on the galaxy's own fitted parameters and the seeing of its patch, with no measure of its surroundings.

The scatter depends on $\langle\mu\rangle_{\rm local}$ more strongly than the median does.  Between the faintest and brightest quintiles of $\langle\mu\rangle_{\rm local}$ the dispersion of $\log(R_e^{\rm out}/R_e^{\rm in})$ grows from $0.047$ to $0.212$~dex for disks and from $0.127$ to $0.216$~dex for bulges. Neighbor contamination therefore degrades the precision of an individual size far more than it biases the population median, and it is through the scatter that it principally enters our error budget. The per-galaxy uncertainties of Appendix~\ref{app:uncertainty} are measured on these same simulations and so already carry it. We note that the planted galaxies are placed without regard to environment, whereas real galaxies cluster. Hence, the simulations under-represent the fraction of contaminated objects even though the severity of the contamination among them is reproduced. Since we have not folded in a crowding term, the per-object uncertainties we release are accurate for the typical galaxy and optimistic for the most crowded ones. Any analysis that selects on environment, or that compares dense with sparse regions, should add one.

%%%%%%%%%%%%%%%%%%%#######+++#######%%%%%%%%%%%%%%%%%%%

%%%%%%%%%%%%%%%%%%%#######+++#######%%%%%%%%%%%%%%%%%%%

\section{Global Sizes: an Independent Cross-check Against Paper I} \label{app:r50}

This work measures bulge and disk sizes, whereas almost every published size-evolution measurement at these redshifts (including \PaperI{}) measures a single-S\'ersic size for the whole galaxy. To close that gap, we compute for every galaxy the global half-light radius $R_{50}$, the semi-major-axis radius enclosing half of the combined bulge+disk light, obtained from the curve of growth of the fitted two-component model. Unlike either component radius, $R_{50}$ is the quantity a single-S\'ersic effective radius approximates.

We compute $R_{50}$ deliberately from the uncorrected component fits. The size corrections of Appendix~\ref{app:bias correction} are calibrated per component, and the bulge/disk split is the degenerate part of the fit. In the simulations, the component errors are anti-correlated (a bulge fitted too large is compensated by a disk fitted too small), and they largely cancel in a total-light quantity. Measured on the matched simulations, the raw $R_{50}$ is unbiased at the $+0.005$~dex level with $0.022$~dex scatter, against $0.157$~dex scatter for the bulge radius (a factor of seven tighter). Moreover, substituting the true $B/T$ for the measured one while keeping the measured component sizes degrades the $R_{50}$ scatter to $0.054$~dex. The measured triplet ($R_{e,B}$, $R_{e,D}$, $B/T$) is thus self-consistent, and correcting any one of its members breaks the cancellation.

For a direct comparison of the evolution rates, we fit the $R_{50}$ SMRs in the redshift bins of \PaperI{}, $z=[0.10, 0.30, 0.45, 0.60, 0.75, 0.90]$, and the same power-law evolution fit (Eq.~\ref{eq:size-evolve}). Because in \PaperI{} we fitted every galaxy with a single profile, no $B/T$ cut is applied to the $R_{50}$ sample. However, our mass limits differ from the single limit of $\log M>9.5$ adopted in \PaperI{}. In the same $z$-bins we require $\log M>10.40$, $10.40$, $10.40$, $10.65$ and $10.65$ for QGs and $\log M>9.50$, $9.50$, $10.00$, $10.00$ and $10.00$ for SFGs. Because these limits step upward with redshift while the component SMRs are curved (Section~\ref{sec:smr}), the fitted intercepts can absorb part of this change.

\begin{figure*}
    \centering
    \includegraphics[width=0.95\linewidth]{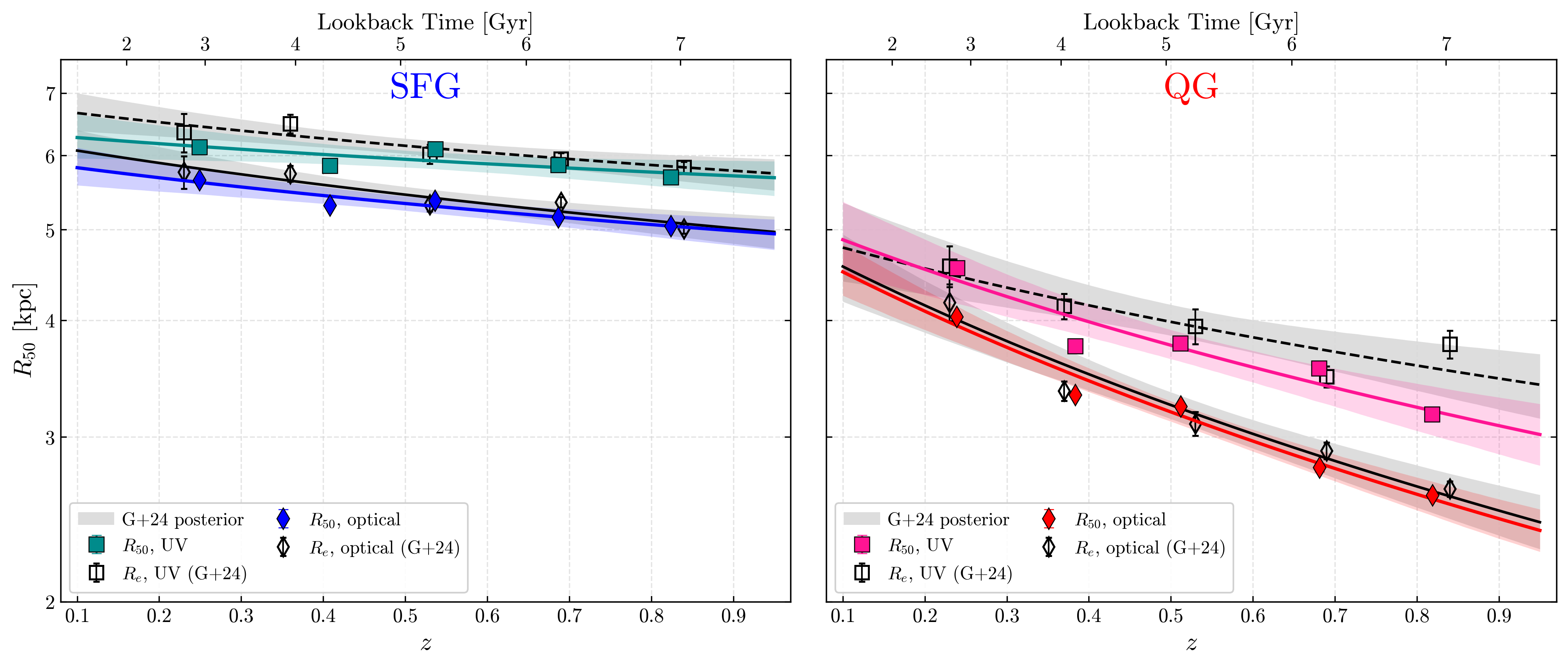}
    \caption{Redshift evolution of the global half-light radius $R_{50}$ at the fiducial mass, computed from our uncorrected bulge+disk models, for SFGs (left) and QGs (right). Filled squares (diamonds) show our rest-frame $3000$\AA\ ($5000$\AA) measurements with their power-law fits and posterior-sampled uncertainty bands. Open squares (diamonds) show the single-S\'ersic rest-frame $3000$\AA\ ($5000$\AA) measurements of \citet[][G+24]{georgeTwoRestframeWavelength2024}, with the dashed (solid) black curves their published UV (optical) evolution fits. The grey bands represent the $16$--$84\%$ range of the G+24 posterior, reproduced by refitting their published per-bin sizes with the likelihood and priors of \PaperI{}. The two measurements come from different fitting codes (SE++ versus GALFIT), different calibration chains and different model families, yet their evolution agrees in all four population--wavelength combinations.}
    \label{fig:r50}
\end{figure*}

Figure~\ref{fig:r50} and Table~\ref{tab:r50} present the results. Because we did not retain the posterior samples from \PaperI{}, we reproduce them by refitting the published per-bin characteristic sizes of \PaperI{} with the same likelihood, priors and nested sampler. The refit recovers all four published pairs of $(R_e^0,\beta)$ to within $0.1\sigma$, and the grey bands in Figure~\ref{fig:r50} show its $16$--$84\%$ range. All four growth rates agree with \PaperI{} within the uncertainties, and the QG optical pair agrees to $1\%$ in normalization ($5.01\pm0.39$ versus $5.07\pm0.58$~kpc) and to $0.01$ in $\beta$ ($-1.11\pm0.18$ versus $-1.10\pm0.26$). In $\beta$, the difference is most prominent for the QG rest-UV pair, whose growth rates differ by $0.7\sigma$. In normalization, our $R^0_{50}$ values fall $5-7\%$ below \PaperI{} for SFGs, and for QGs they agree to $1\%$ in the rest-optical and to $4\%$ in the rest-UV, in every case within $1\sigma$. Because the two pipelines share only the survey imaging, this agreement is an end-to-end cross-check of our bulge+disk decompositions. A difference in how the two codes define and convolve the light profile would scale all sizes by a common factor, which shifts $R^0_{50}$ but cancels in $\beta$. Hence, we regard $\beta$ as the more meaningful comparison here. In addition, the comparison shows that the single-S\'ersic effective radius and the global half-light radius of a two-component model trace the same size evolution at these redshifts.

\begin{table}[t]
\centering
\footnotesize
\caption{Global $R_{50}$ size evolution (Eq.~\ref{eq:size-evolve}) at $\log M_0 = 10.699$, fitted in the redshift bins of \PaperI{}, compared with the single-S\'ersic measurements of \citet[][G+24]{georgeTwoRestframeWavelength2024}. Our $R_{50}$ values are computed from the uncorrected bulge+disk fits.}
\label{tab:r50}
\begin{tabular}{cccccc}
\hline
Type & $\lambda$ [\AA] & $R_{50}^0$ [kpc] & $\beta$ & $R_e^0$ (G+24) & $\beta$ (G+24) \\
\hline
SFG & 3000 & $6.38 \pm 0.43$ & $-0.17 \pm 0.15$ & $6.83 \pm 0.40$ & $-0.26 \pm 0.13$ \\
SFG & 5000 & $5.98 \pm 0.36$ & $-0.29 \pm 0.13$ & $6.28 \pm 0.38$ & $-0.35 \pm 0.14$ \\
QG & 3000 & $5.28 \pm 0.59$ & $-0.84 \pm 0.26$ & $5.06 \pm 0.64$ & $-0.59 \pm 0.28$ \\
QG & 5000 & $5.01 \pm 0.39$ & $-1.11 \pm 0.18$ & $5.07 \pm 0.58$ & $-1.10 \pm 0.26$ \\
\hline
\end{tabular}
\end{table}

%%%%%%%%%%%%%%%%%%%#######+++#######%%%%%%%%%%%%%%%%%%%

\section{The Public Structural Catalog} \label{app:catalog}

We release the structural catalog on which this paper is based. The main table contains all 540,444 galaxies with $i\leq23$~mag, a redshift in $0.1<z<1$ and a usable stellar mass in the four CLAUDS+HSC fields E-COSMOS, DEEP2-3, ELAIS-N1 and XMM-LSS (Section~\ref{sec:selection}). We do not restrict the release to the mass-complete sample. Instead, three flag columns reproduce the samples of this paper. The column \texttt{flag\_science\_sel} marks the 493,752 galaxies that satisfy Eqs.~\ref{eq:sel1} and \ref{eq:sel2}. The column \texttt{flag\_z\_analysis} marks the analysis range $0.1<z<0.85$, and the two flags together select 438,232 galaxies. The column \texttt{flag\_mass\_complete} marks the mass-complete samples of Table~\ref{table:data_selection_summary}, namely 115,840 SFGs (value 1) and 46,507 QGs (value 2). It requires both preceding flags, a classification from Eq.~\ref{eq:qg-selection}, and a stellar mass above the limit of its redshift bin (Table~\ref{tab:fitresults}, column $\log M_l$). The bulge and disk samples of the SMR fits follow from the additional cuts $B/T\geq0.2$ and $B/T\leq0.8$ on the rest-frame bulge-to-total flux ratio $B/T$ (Section~\ref{sec:two-wave-BD}). Four terms of Eqs.~\ref{eq:sel1} and \ref{eq:sel2} are constant for every released galaxy, because the SE++ input list pre-applied them (\texttt{inside\_hsc}$=1$, \texttt{isCompact}$=0$, \texttt{i\_compact\_flag}$=0$ and \texttt{isOutsideMask}$=1$). Therefore, we do not provide these columns. The 64,827 galaxies at $0.85<z<1$ are retained with \texttt{flag\_z\_analysis}$=0$, because their rest-frame $5000$~\AA\ quantities lie beyond the reddest band.

Each galaxy carries the rest-frame $3000$~\AA\ (UV) and $5000$~\AA\ (optical) quantities of Section~\ref{sec:two-wave-BD}. These are the semi-major-axis effective radii of the bulge and of the disk, $R_{e,B}$ and $R_{e,D}$, the bulge S\'ersic index $n_B$, the bulge and disk axis ratios $q_B$ and $q_D$, and $B/T$. The disk is an exponential profile with $n\equiv1$. Sizes are given in arcsec and in proper kpc, and the column \texttt{kpc\_per\_arcsec} converts between the two for a flat $\Lambda$CDM cosmology with $H_0=70$~km~s$^{-1}$~Mpc$^{-1}$ and $\Omega_m=0.3$. We provide each component size twice in the catalog. The corrected sizes (\texttt{Re\_B\_*} and \texttt{Re\_D\_*}) carry the GBR correction and the quantile mapping of Appendix~\ref{app:bias correction}, and their uncertainties (\texttt{*\_err}) are the per-galaxy $1\sigma$ values of Appendix~\ref{app:uncertainty}. The uncorrected sizes (\texttt{Re\_B\_raw\_*} and \texttt{Re\_D\_raw\_*}) are the same rest-frame quantities obtained from the SE++ fits without the size correction. They ship without an uncertainty, because we have calibrated only the scatter of the corrected sizes.  This paper analyzes the corrected sizes, whereas the uncorrected sizes are the inputs to $R_{50}$ (Appendix~\ref{app:r50}). The quantile mapping ties the smallest corrected sizes to a common floor (for example, 152 bulges share $R_{e,B}=0.019$~arcsec at $3000$~\AA), and we apply no upper cut to the disk sizes. A rest-frame measurement exists for 466,800 galaxies at $3000$~\AA\ and for 473,411 galaxies at $5000$~\AA, and the corresponding entries of the other galaxies are NaN.

Four groups of columns describe the reliability of the rest-frame quantities. First, \texttt{nband\_B\_$\lambda$} and \texttt{nband\_D\_$\lambda$} give, for the bulge and for the disk, the number of observed bands that contribute to the measurement at $\lambda=3000$ or $5000$~\AA. A value of 2 denotes an interpolation between the two bracketing bands, a value of 1 the single-band fallback of Section~\ref{sec:two-wave-BD}, and 0 that no measurement exists. Second, \texttt{flag\_extrap\_$\lambda$} is set where $\lambda(1+z)$ lies beyond the effective wavelength of the $u$ or the $z$ band, so that no bracketing pair exists. This occurs at $z<0.18$ for $3000$~\AA\ (22,000 galaxies) and at $z>0.78$ for $5000$~\AA\ (95,820 galaxies). The sizes are then extrapolated in $\ln\lambda$ from the two nearest bands with the weights of Eq.~\ref{eq:restframe-weights}, whereas $n_B$, $q_B$, $q_D$ and $B/T$ take the values of the nearest band. Third, two diagnostic disk flags are provided. The flag \texttt{flag\_disk\_floor\_$\lambda$} is set when the corrected disk radius exceeds $1$~kpc, and \texttt{flag\_disk\_bt\_$\lambda$} is set when every contributing band has $B/T<0.8$. The paper applies neither flag and cuts only on the rest-frame $B/T$. We provide them for users who require a stricter disk sample. Finally, \texttt{psf\_nstars} is the smallest number of PSFEx stars among the PSF models of the contributing bands, and \texttt{psf\_reliable} marks the $88\%$ of galaxies for which this number is at least 16. The paper, however, applies no PSF cut. In addition, the global half-light radius $R_{50}$ of Appendix~\ref{app:r50} is given at both wavelengths. It is computed from the uncorrected components and carries no per-galaxy uncertainty. Table~\ref{tab:catalog} lists every column of the main table. The parent identifier \texttt{ID} exceeds $2^{53}$ and must be read as a 64-bit integer, and missing values are stored as NaN. \\

\startlongtable
\begin{deluxetable*}{lll}
\tablewidth{0pt}
\tabletypesize{\scriptsize}
\tablecaption{Columns of the main table of the public structural catalog. \label{tab:catalog}}
\tablehead{\colhead{Column} & \colhead{Unit} & \colhead{Description}}
\startdata
\cutinhead{Identification and redshift}
\texttt{ID} & \nodata & Object identifier in the parent CLAUDS+HSC catalog of \citet{desprezCombiningCLAUDSHSCSSP2023}, 64-bit integer \\
\texttt{row\_id} & \nodata & Row index (0 to 540,443) and join key to the supplementary table \\
\texttt{field} & \nodata & Survey field (COSMOS, DEEP, ELAIS or XMM for E-COSMOS, DEEP2-3, ELAIS-N1 and XMM-LSS) \\
\texttt{RA} & deg & Right ascension of the parent object (J2000) \\
\texttt{DEC} & deg & Declination of the parent object (J2000) \\
\texttt{z} & \nodata & Redshift, spectroscopic where available and otherwise the photometric redshift of the parent catalog \\
\texttt{logM} & $\log_{10}(M_\odot)$ & Stellar mass $\log M$, median of the posterior (Chabrier IMF) \\
\texttt{logM\_lo} & $\log_{10}(M_\odot)$ & Lower $1\sigma$ bound of $\log M$ \\
\texttt{logM\_hi} & $\log_{10}(M_\odot)$ & Upper $1\sigma$ bound of $\log M$ \\
\texttt{class\_sfq} & \nodata & NUVrK classification of Eq.~\ref{eq:qg-selection} (0 = QG, 1 = SFG, 99 = unclassified) \\
\texttt{mag\_i\_parent} & AB mag & Parent-catalog $i$-band magnitude used for the $i\leq23$ limit \\
\texttt{kpc\_per\_arcsec} & kpc arcsec$^{-1}$ & Proper angular scale at $z$ ($H_0=70$~km~s$^{-1}$~Mpc$^{-1}$, $\Omega_m=0.3$) \\
\cutinhead{Selection flags}
\texttt{inside\_u} & \nodata & 1 if inside the CLAUDS $U$-band footprint (Eq.~\ref{eq:sel1}) \\
\texttt{inside\_uS} & \nodata & 1 if inside the MegaCam $u^{*}$-band footprint (Eq.~\ref{eq:sel1}) \\
\texttt{HIGH\_MASS\_FLAG} & \nodata & Parent-catalog flag for a suspect high-mass solution, 0 required by Eq.~\ref{eq:sel1} \\
\texttt{cmodel\_fail\_flag} & \nodata & Parent-catalog cModel failure flag (0, 1 or 2), 0 required by Eq.~\ref{eq:sel1} \\
\texttt{i\_cmodel} & AB mag & HSC $i$-band cModel magnitude $i_{\rm cmod}$ of Eq.~\ref{eq:sel2} \\
\texttt{i\_psf} & AB mag & HSC $i$-band PSF magnitude $i_{\rm psf}$ of Eq.~\ref{eq:sel2} \\
\texttt{flag\_science\_sel} & \nodata & 1 if Eqs.~\ref{eq:sel1} and \ref{eq:sel2} are satisfied (493,752 galaxies) \\
\texttt{flag\_z\_analysis} & \nodata & 1 if $0.1<z<0.85$, the redshift range analyzed in this paper \\
\texttt{flag\_mass\_complete} & \nodata & Mass-complete sample of Table~\ref{table:data_selection_summary} (0 = none, 1 = SFG, 2 = QG) \\
\cutinhead{Rest-frame 3000~\AA}
\texttt{Re\_B\_3000\_arcsec} & arcsec & Corrected bulge semi-major effective radius $R_{e,B}$ \\
\texttt{Re\_B\_3000\_arcsec\_err} & arcsec & $1\sigma$ uncertainty of \texttt{Re\_B\_3000\_arcsec} (Appendix~\ref{app:uncertainty}) \\
\texttt{Re\_B\_3000\_kpc} & kpc & Corrected $R_{e,B}$ in proper kpc \\
\texttt{Re\_B\_3000\_kpc\_err} & kpc & $1\sigma$ uncertainty of \texttt{Re\_B\_3000\_kpc} \\
\texttt{Re\_B\_raw\_3000\_arcsec} & arcsec & Uncorrected $R_{e,B}$ from the interpolated SE++ fits \\
\texttt{Re\_B\_raw\_3000\_kpc} & kpc & Uncorrected $R_{e,B}$ in proper kpc \\
\texttt{Re\_D\_3000\_arcsec} & arcsec & Corrected disk semi-major effective radius $R_{e,D}$ \\
\texttt{Re\_D\_3000\_arcsec\_err} & arcsec & $1\sigma$ uncertainty of \texttt{Re\_D\_3000\_arcsec} \\
\texttt{Re\_D\_3000\_kpc} & kpc & Corrected $R_{e,D}$ in proper kpc \\
\texttt{Re\_D\_3000\_kpc\_err} & kpc & $1\sigma$ uncertainty of \texttt{Re\_D\_3000\_kpc} \\
\texttt{Re\_D\_raw\_3000\_arcsec} & arcsec & Uncorrected $R_{e,D}$ from the interpolated SE++ fits \\
\texttt{Re\_D\_raw\_3000\_kpc} & kpc & Uncorrected $R_{e,D}$ in proper kpc \\
\texttt{n\_B\_3000} & \nodata & Bulge S\'ersic index $n_B$ \\
\texttt{q\_B\_3000} & \nodata & Bulge axis ratio $q_B=b/a$ \\
\texttt{q\_D\_3000} & \nodata & Disk axis ratio $q_D=b/a$ \\
\texttt{BT\_3000} & \nodata & Bulge-to-total flux ratio $B/T$ \\
\texttt{nband\_B\_3000} & \nodata & Bands contributing to the bulge measurement (2 = interpolation, 1 = single-band fallback, 0 = none) \\
\texttt{nband\_D\_3000} & \nodata & Bands contributing to the disk measurement (2 = interpolation, 1 = single-band fallback, 0 = none) \\
\texttt{flag\_extrap\_3000} & \nodata & 1 if $3000(1+z)$~\AA\ lies blueward of the $u$-band effective wavelength ($z<0.18$, values extrapolated from $U$ and $g$) \\
\texttt{flag\_disk\_floor\_3000} & \nodata & 1 if the corrected $R_{e,D}$ exceeds 1~kpc (diagnostic, not applied) \\
\texttt{flag\_disk\_bt\_3000} & \nodata & 1 if $B/T<0.8$ in every contributing band (diagnostic, not applied) \\
\cutinhead{Rest-frame 5000~\AA}
\texttt{Re\_B\_5000\_arcsec} & arcsec & Corrected $R_{e,B}$ \\
\texttt{Re\_B\_5000\_arcsec\_err} & arcsec & $1\sigma$ uncertainty of \texttt{Re\_B\_5000\_arcsec} \\
\texttt{Re\_B\_5000\_kpc} & kpc & Corrected $R_{e,B}$ in proper kpc \\
\texttt{Re\_B\_5000\_kpc\_err} & kpc & $1\sigma$ uncertainty of \texttt{Re\_B\_5000\_kpc} \\
\texttt{Re\_B\_raw\_5000\_arcsec} & arcsec & Uncorrected $R_{e,B}$ \\
\texttt{Re\_B\_raw\_5000\_kpc} & kpc & Uncorrected $R_{e,B}$ in proper kpc \\
\texttt{Re\_D\_5000\_arcsec} & arcsec & Corrected $R_{e,D}$ \\
\texttt{Re\_D\_5000\_arcsec\_err} & arcsec & $1\sigma$ uncertainty of \texttt{Re\_D\_5000\_arcsec} \\
\texttt{Re\_D\_5000\_kpc} & kpc & Corrected $R_{e,D}$ in proper kpc \\
\texttt{Re\_D\_5000\_kpc\_err} & kpc & $1\sigma$ uncertainty of \texttt{Re\_D\_5000\_kpc} \\
\texttt{Re\_D\_raw\_5000\_arcsec} & arcsec & Uncorrected $R_{e,D}$ \\
\texttt{Re\_D\_raw\_5000\_kpc} & kpc & Uncorrected $R_{e,D}$ in proper kpc \\
\texttt{n\_B\_5000} & \nodata & Bulge S\'ersic index $n_B$ \\
\texttt{q\_B\_5000} & \nodata & Bulge axis ratio $q_B$ \\
\texttt{q\_D\_5000} & \nodata & Disk axis ratio $q_D$ \\
\texttt{BT\_5000} & \nodata & Bulge-to-total flux ratio $B/T$ \\
\texttt{nband\_B\_5000} & \nodata & Bands contributing to the bulge measurement (2 = interpolation, 1 = single-band fallback, 0 = none) \\
\texttt{nband\_D\_5000} & \nodata & Bands contributing to the disk measurement (2 = interpolation, 1 = single-band fallback, 0 = none) \\
\texttt{flag\_extrap\_5000} & \nodata & 1 if $5000(1+z)$~\AA\ lies redward of the $z$-band effective wavelength ($z>0.78$, values extrapolated from $i$ and $z$) \\
\texttt{flag\_disk\_floor\_5000} & \nodata & 1 if the corrected $R_{e,D}$ exceeds 1~kpc (diagnostic, not applied) \\
\texttt{flag\_disk\_bt\_5000} & \nodata & 1 if $B/T<0.8$ in every contributing band (diagnostic, not applied) \\
\cutinhead{Global size}
\texttt{R50\_3000\_kpc} & kpc & Semi-major-axis half-light radius $R_{50}$ of the bulge+disk model from the uncorrected components (Appendix~\ref{app:r50}) \\
\texttt{R50\_5000\_kpc} & kpc & As \texttt{R50\_3000\_kpc} at rest-frame $5000$~\AA \\
\cutinhead{PSF quality}
\texttt{psf\_nstars} & \nodata & Minimum number of PSFEx stars over the PSF models of the contributing bands ($-1$ if unknown) \\
\texttt{psf\_reliable} & \nodata & 1 if \texttt{psf\_nstars}$\geq16$ (diagnostic, not applied) \\
\enddata
\tablecomments{Tables~\ref{tab:catalog} and \ref{tab:perband} are published in their entirety in machine-readable format. The printed versions list the columns and their units for guidance regarding form and content. All radii are semi-major-axis radii. The corrected sizes carry the GBR correction and quantile mapping of Appendix~\ref{app:bias correction}, whereas the uncorrected sizes are the SE++ measurements interpolated to the rest-frame wavelength. Rest-frame columns are NaN where no measurement exists at that wavelength.}
\end{deluxetable*}

A supplementary catalog provides the raw SE++ measurements of the production fits (Table~\ref{tab:sepp-setup}) in each observed band. We release every object of the $i\leq23$~mag SE++ input list that the fits recovered, not only those of the main table: 2,682,583 rows for 593,019 of the 923,419 input objects ($64.2\%$), keyed on \texttt{row\_id} and \texttt{band}, in the $u$ (or $u^{*}$ in XMM-LSS), $g$, $r$, $i$ and $z$ bands where a fit exists (450,475, 539,821, 561,313, 567,093 and 563,881 galaxies respectively; 426,771 in all five). Of these, 500,539 belong to the 540,444 galaxies of the main table and carry \texttt{flag\_in\_main}$=1$; the other 92,480 fall outside its redshift and mass selection and carry \texttt{flag\_in\_main}$=0$ with \texttt{row\_id}$=-1$. Fits are matched to the input list by a one-to-one nearest-neighbor match within $0.5$~arcsec. The column \texttt{dmag\_parent} gives the total-magnitude difference between the fit and the parent catalog. A user can therefore re-impose the stricter $|\Delta m|\leq0.5$~mag criterion used in the main catalog construction. That criterion is met by $93.2\%$ of the rows, and the rest-frame quantities of the main table are interpolated from those rows alone. No size correction is applied to any of the per-band values. They allow a user to repeat the interpolation with other weights, or to study the wavelength dependence of the structural parameters directly. The formal SE++ uncertainties are not released, because our simulations show that they do not describe the true errors (Appendix~\ref{app:sim}). Instead, we provide the reduced modified $\chi^2$ of the fit, the SE++ source flags, the solver stop reason and the number of sources fitted jointly in the SPLIT group of Section~\ref{sec:deblend}. The PSF full width at half maximum and the number of PSFEx stars of the PSF model of each fit are also given, because both enter the size correction. Table~\ref{tab:perband} lists the columns.

The main and supplementary tables described in this appendix are available in FITS format from the CLAUDS data portal\footnote{\url{https://www.clauds.net}} under a CC-BY 4.0 license, and as machine-readable tables in the online journal. A permanent archival copy with a citable DOI will be deposited on Zenodo upon acceptance. 
% also Zenodo

\begin{deluxetable*}{lll}
\tablewidth{0pt}
\tabletypesize{\scriptsize}
\tablecaption{Columns of the supplementary per-band table. \label{tab:perband}}
\tablehead{\colhead{Column} & \colhead{Unit} & \colhead{Description}}
\startdata
\texttt{row\_id} & \nodata & Row index of the galaxy in Table~\ref{tab:catalog} ($-1$ if the galaxy is not in the main table) \\
\texttt{ID} & \nodata & Parent identifier, as in Table~\ref{tab:catalog} \\
\texttt{band} & \nodata & Observed band ($u$, $g$, $r$, $i$ or $z$, where $u$ denotes $u^{*}$ in XMM-LSS) \\
\texttt{field} & \nodata & Survey field, as in Table~\ref{tab:catalog} \\
\texttt{patch} & \nodata & HSC tract and patch of the image and of the PSF model \\
\texttt{RA\_fit} & deg & Right ascension of the SE++ detection centroid (J2000) \\
\texttt{DEC\_fit} & deg & Declination of the SE++ detection centroid (J2000) \\
\texttt{mag} & AB mag & Total model magnitude of the bulge+disk fit \\
\texttt{Re\_B\_arcsec} & arcsec & Bulge semi-major effective radius $R_{e,B}$ (uncorrected) \\
\texttt{Re\_D\_arcsec} & arcsec & Disk semi-major effective radius $R_{e,D}$ (uncorrected) \\
\texttt{n\_B} & \nodata & Bulge S\'ersic index $n_B$ (the disk has $n\equiv1$) \\
\texttt{BT} & \nodata & Bulge-to-total flux ratio $B/T$ \\
\texttt{q\_B} & \nodata & Bulge axis ratio $q_B$ \\
\texttt{q\_D} & \nodata & Disk axis ratio $q_D$ \\
\texttt{PA\_B} & deg & Bulge major-axis position angle, counter-clockwise from the $x$-axis of the HSC patch image, wrapped to $[-90,90)$ \\
\texttt{PA\_D} & deg & Disk major-axis position angle, same convention \\
\texttt{n\_group} & \nodata & Number of sources fitted jointly with this galaxy (1 = fitted alone) \\
\texttt{source\_flags} & \nodata & SE++ source flag bitmask (2 = blended, 4 = saturated, 8 = image boundary) \\
\texttt{fit\_stop\_reason} & \nodata & Solver stop code (1 = small gradient, 2 = small step, 3 = iteration limit) \\
\texttt{chi2\_red} & \nodata & Modified $\chi^2$ per degree of freedom (Section~\ref{sec:methodology}) \\
\texttt{psf\_fwhm} & arcsec & Full width at half maximum of the PSF model used in the fit \\
\texttt{psf\_nstars} & \nodata & Number of PSFEx stars of the PSF model \\
\texttt{dmag\_parent} & mag & Total-magnitude difference between the fit and the parent catalog \\
\texttt{flag\_in\_main} & \nodata & 1 if the galaxy is in the main table (Table~\ref{tab:catalog}), 0 otherwise \\
\enddata
\tablecomments{All quantities are raw SE++ outputs of the production fits of Table~\ref{tab:sepp-setup} without any correction. Formal SE++ uncertainties are not released. One row is given per galaxy and band, and bands without a fit are absent. The table is not limited to the main table. Galaxies with \texttt{flag\_in\_main}$=0$ were fitted but fall outside its redshift and mass selection. Since the HSC patches are north-up and east-left, the position angle east of north is $\mathrm{PA}-90^{\circ}$. }
\end{deluxetable*}

\bibliography{main}{}
\bibliographystyle{aasjournalv7}

\end{CJK*}

\end{document}